\documentclass[11pt]{article}
\usepackage[margin=1in]{geometry}
\usepackage[T1]{fontenc}
\usepackage[utf8]{inputenc}
\usepackage{amsmath,amssymb,amsthm,mathtools}
\usepackage{booktabs}
\usepackage{array}
\newcolumntype{L}[1]{>{\raggedright\arraybackslash}p{#1}}
\usepackage{algorithm}
\usepackage[noend]{algpseudocode}
\usepackage{microtype}
\usepackage{xcolor}
\usepackage{tikz}
\usetikzlibrary{arrows.meta,calc,positioning,fit,backgrounds,shapes.geometric,shapes.misc}
\usepackage{pgfplots}
\pgfplotsset{compat=1.17}
\usepgfplotslibrary{groupplots}
\usepackage{fancyvrb}
\usepackage{upquote}
\usepackage{newunicodechar}
\usepackage[numbers,sort&compress]{natbib}

\definecolor{ink}{HTML}{1B1F3B}
\definecolor{cEmerald}{HTML}{00A878}
\definecolor{cOrange}{HTML}{FF7A00}
\definecolor{cBlue}{HTML}{2F6BFF}
\definecolor{cRose}{HTML}{FF4F9A}
\definecolor{cLemon}{HTML}{F9D423}
\colorlet{tEmerald}{cEmerald!14}
\colorlet{tOrange}{cOrange!16}
\colorlet{tBlue}{cBlue!12}
\colorlet{tRose}{cRose!13}
\colorlet{tLemon}{cLemon!38}

\usepackage[colorlinks=true,linkcolor=cBlue!70!ink,citecolor=cBlue!70!ink,urlcolor=cBlue!70!ink]{hyperref}

\newtheorem{theorem}{Theorem}[section]
\newtheorem{lemma}[theorem]{Lemma}
\newtheorem{corollary}[theorem]{Corollary}
\newtheorem{proposition}[theorem]{Proposition}
\theoremstyle{definition}
\newtheorem{definition}[theorem]{Definition}

\newtheorem{example}[theorem]{Example}
\newtheorem*{claim}{Claim}

\newcommand{\eps}{\varepsilon}
\newcommand{\E}{\mathbb{E}}

\newcommand{\ind}[1]{\mathbf{1}[#1]}
\newcommand{\mult}{\operatorname{mult}}
\newcommand{\sm}{\setminus}
\newcommand{\Ot}{\widetilde{O}}
\newcommand{\CFG}{\#\mathrm{CFG}}
\newcommand{\DNNF}{\#\mathrm{DNNF}}
\newcommand{\NFA}{\#\mathrm{NFA}}
\newcommand{\Zh}{\widehat{Z}}
\newcommand{\proc}[1]{\textup{\textsc{#1}}}

\newcommand{\w}[1]{\mathit{#1}}
\newcommand{\rt}{\mathrm{root}}
\newcommand{\Tm}{T^{-}}

\tikzset{
  every picture/.style={line cap=round,line join=round},
  figtext/.style={text=ink,font=\small},
  gate/.style={draw=ink,line width=0.7pt,rounded corners=5pt,fill=white,text=ink,align=center,inner sep=5pt,font=\small},
  pieceA/.style={draw=cBlue,line width=1pt,circle,fill=tBlue,text=ink,inner sep=2pt,font=\small},
  pieceB/.style={draw=cRose,line width=1pt,densely dashed,circle,fill=tRose,text=ink,inner sep=2pt,font=\small},
  chip/.style={draw=ink,line width=0.6pt,rounded corners=4pt,fill=white,text=ink,minimum height=5.6mm,minimum width=8.8mm,inner sep=2pt,font=\small},
  chipA/.style={chip,draw=cBlue,line width=0.9pt,fill=tBlue},
  chipB/.style={chip,draw=cRose,line width=0.9pt,densely dashed,fill=tRose},
  chipShared/.style={chip,draw=cOrange,line width=1.1pt,double,double distance=0.8pt,fill=tOrange},
  chipOut/.style={chip,draw=cEmerald,line width=1.1pt,fill=tEmerald},
  chipPlant/.style={chip,draw=ink,line width=0.9pt,fill=cLemon},
  panel/.style={draw=ink!18,line width=0.6pt,rounded corners=7pt,fill=ink!2},
  flow/.style={-{Stealth[length=2.2mm,width=1.8mm]},draw=ink,line width=0.7pt},
  stepno/.style={circle,fill=ink,text=white,font=\footnotesize\bfseries,inner sep=1.2pt,minimum size=4.4mm},
}

\usetikzlibrary{patterns}
\usepackage[font=small,labelfont=bf]{caption}

\newunicodechar{⁻}{\ensuremath{^{-}}}
\newunicodechar{Λ}{\ensuremath{\Lambda}}
\newunicodechar{ι}{\ensuremath{\iota}}
\newunicodechar{π}{\ensuremath{\pi}}
\newunicodechar{σ}{\ensuremath{\sigma}}
\newunicodechar{₁}{\ensuremath{_1}}
\newunicodechar{₂}{\ensuremath{_2}}
\newunicodechar{ₘ}{\ensuremath{_m}}
\newunicodechar{ℕ}{\ensuremath{\mathbb{N}}}
\newunicodechar{ℚ}{\ensuremath{\mathbb{Q}}}
\newunicodechar{∀}{\ensuremath{\forall}}
\newunicodechar{∈}{\ensuremath{\in}}
\newunicodechar{∉}{\ensuremath{\notin}}
\newunicodechar{∧}{\ensuremath{\wedge}}
\newunicodechar{∪}{\ensuremath{\cup}}
\newunicodechar{≤}{\ensuremath{\le}}
\newunicodechar{≥}{\ensuremath{\ge}}

\title{A Simple Unbiased Estimator for \#CFG and \#DNNF}
\author{Adarsh Vatsa\\ Stevens Institute of Technology \and William Eiers\\ Stevens Institute of Technology}
\date{}

\begin{document}
\maketitle

\begin{abstract}
A context-free grammar can derive one word in many ways, so the number of words of length $n$ that it generates ($\CFG$) cannot be read off from its number of derivations. The same holds for the satisfying assignments of a circuit in decomposable negation normal form ($\DNNF$). Meel and de Colnet (SODA 2026) gave the first fully polynomial-time randomized approximation scheme (FPRAS) for both problems. We present a simple unbiased estimator for both problems. For every part of the input it keeps a list of sampled words with weights. Where several parts are united, it draws $K$ words from each part and divides the weight of a drawn word by the number of parts that contain it, so a word that several parts share is counted once. The estimate is unbiased, and its second moment is bounded by writing it as an average of expected outputs of modified runs. No intermediate estimate has to be accurate. For a grammar in Chomsky normal form, the resulting FPRAS makes a number of arithmetic operations of degree $7$ in $n$ and $2$ in the number of rules, and a number of bit operations of degree $11$ in $n$ and $4$ in the number of rules. The running time of the earlier scheme has degree $15$ in $n$ and $14$ in the size of the representation of the input that it works on. For a smooth circuit, the number of operations is linear in the number of variables and quadratic in the size of the circuit. The two bounds on the estimator and the approximation guarantee are checked in Lean~4.
\end{abstract}

\section{Introduction}\label{sec-intro}

The statement \texttt{if c then if c then s else s} can be read in two ways, because the \texttt{else} can belong to either \texttt{if}. A grammar that gives some word two parse trees is called ambiguous. Ambiguity makes a basic question about a grammar hard to answer, namely how many words of a given length the grammar generates. The number of parse trees of each length is easy to compute by dynamic programming, but a word with several parse trees is then counted several times. For a grammar of nested conditionals of this kind there are $3.16\cdot10^{19}$ parse trees of length $61$ and only $9.74\cdot10^{11}$ words (Section~\ref{sec-experiments}).

We study two counting problems with this difficulty. The first, $\CFG$, takes a context-free grammar $G$ in Chomsky normal form with a set $R$ of rules, and a number $n$ written in unary. It asks for the size of $L_n(G)$, the set of words of length $n$ that $G$ generates. The second, $\DNNF$, takes a Boolean circuit $\varphi$ in decomposable negation normal form (DNNF) over $n$ variables, and it asks for the number of assignments that satisfy $\varphi$. In a circuit the overlap arises at an $\vee$ gate, where one assignment can satisfy several inputs of the gate. DNNF circuits were introduced by Darwiche~\cite{Dar01}, and Meel and de Colnet~\cite{MdC26} list their uses in planning, diagnosis, databases and design automation. The problem $\CFG$ contains $\NFA$, the problem of counting the words of length $n$ that a nondeterministic finite automaton accepts, for which Meel, Chakraborty and Mathur~\cite{MCM24} describe applications in probabilistic query evaluation and in counting the answers to regular path queries.

Both problems are $\#\mathrm{P}$-hard, since each of them contains the problem of counting the satisfying assignments of a formula in disjunctive normal form. The goal is therefore an approximation. A \emph{fully polynomial-time randomized approximation scheme} (FPRAS) takes, besides the input, an error bound $\eps$ and a failure probability $\delta$. It returns a number that is within a factor $1\pm\eps$ of the exact count with probability at least $1-\delta$, and its running time is polynomial in the size of the input, in $1/\eps$ and in $\log(1/\delta)$.

Meel and de Colnet~\cite{MdC26} recently gave the first FPRAS for $\CFG$ and $\DNNF$. Such schemes are also known for $\NFA$~\cite{ACJR21,MCM24,MdC25}, for tree automata~\cite{ACJR21b} and for nondeterministic read-once branching programs~\cite{MdC25b}. The earlier scheme of Gore, Jerrum, Kannan, Sweedyk and Mahaney~\cite{GJKSM97} for context-free languages runs in quasi-polynomial time. The scheme of Meel and de Colnet works on a \emph{program} $P$, which represents the input by unions and products of sets of words. It takes time $O(n^{15}|P|^{14}\eps^{-4}\log(1/\delta))$, where $|P|$ is the size of the program. Their paper does not state this bound in terms of the grammar. By our count the program of a grammar in Chomsky normal form has size of order $|R|\,n^3$, which turns the bound into one of order $n^{57}|R|^{14}\eps^{-4}\log(1/\delta)$. The authors name the simplification of their analysis as a direction for future work. They also quote Gore et al., who wrote that they had not been successful in ``finding unbiased estimators with small standard deviations''.

This paper gives such an estimator. The \emph{list estimator} (Algorithm~\ref{alg-list}) is unbiased, its second moment has a bound that holds on every input, and it yields an FPRAS for $\CFG$ that makes $O(n^{7}|R|^{2}\eps^{-2}\log(1/\delta))$ arithmetic operations. Section~\ref{sec-overview} explains the estimator on an example, Section~\ref{sec-results} states the results, and Section~\ref{sec-compare} compares the estimator with the scheme of Meel and de Colnet.

\subsection{The List Estimator on an Example}\label{sec-overview}

\begin{figure}[t]
\centering
\begin{tikzpicture}[x=1cm,y=1cm]
\node[panel,minimum width=4.0cm,minimum height=5.0cm,anchor=south west] at (0,0) {};
\node[panel,minimum width=3.0cm,minimum height=5.0cm,anchor=south west] at (4.4,0) {};
\node[panel,minimum width=5.1cm,minimum height=5.0cm,anchor=south west] at (7.8,0) {};
\node[panel,minimum width=3.0cm,minimum height=5.0cm,anchor=south west] at (13.3,0) {};
\node[stepno] at (0.45,4.55) {1};
\node[figtext,anchor=west] at (0.75,4.55) {two pieces overlap};
\node[stepno] at (4.85,4.55) {2};
\node[figtext,anchor=west] at (5.15,4.55) {$K=2$ draws};
\node[stepno] at (8.25,4.55) {3};
\node[figtext,anchor=west] at (8.55,4.55) {divide by the multiplicity};
\node[stepno] at (13.75,4.55) {4};
\node[figtext,anchor=west] at (14.05,4.55) {add up};
\fill[tBlue] (1.4,2.5) ellipse [x radius=1.2,y radius=0.8];
\fill[tRose] (2.6,2.5) ellipse [x radius=1.2,y radius=0.8];
\begin{scope}
  \clip (1.4,2.5) ellipse [x radius=1.2,y radius=0.8];
  \fill[cOrange!38] (2.6,2.5) ellipse [x radius=1.2,y radius=0.8];
\end{scope}
\draw[cBlue,line width=1pt] (1.4,2.5) ellipse [x radius=1.2,y radius=0.8];
\draw[cRose,line width=1pt,densely dashed] (2.6,2.5) ellipse [x radius=1.2,y radius=0.8];
\node[figtext] at (0.72,2.5) {$\w{ab}$};
\node[figtext] at (2.0,2.5) {$\boldsymbol{\w{aa}}$};
\node[figtext] at (3.28,2.5) {$\w{ba}$};
\node[figtext,text=cBlue!75!ink] at (1.05,3.62) {piece $\pi_1$};
\node[figtext,text=cRose!75!ink] at (2.95,3.62) {piece $\pi_2$};
\node[figtext,align=center] at (2.0,0.85) {the sizes add up to $4$,\\ the union has $3$ words};
\node[figtext,text=cBlue!75!ink,anchor=west] at (4.65,3.72) {for $\pi_1$};
\node[chipA] (d1) at (5.3,3.15) {$\w{aa}$};
\node[chipA] (d2) at (6.5,3.15) {$\w{ab}$};
\node[figtext,text=cRose!75!ink,anchor=west] at (4.65,2.42) {for $\pi_2$};
\node[chipB] (d3) at (5.3,1.85) {$\w{ba}$};
\node[chipB] (d4) at (6.5,1.85) {$\w{aa}$};
\node[figtext,align=center] at (5.9,0.85) {every draw starts\\ with mass $1$};
\node[figtext,anchor=west] at (8.0,3.85) {word};
\node[figtext,anchor=west] at (9.25,3.85) {lies in};
\node[figtext,anchor=west] at (10.8,3.85) {mass};
\draw[ink!35,line width=0.5pt] (8.0,3.63) -- (12.7,3.63);
\node[chipShared] (e1) at (8.5,3.2) {$\w{aa}$};
\node[figtext,anchor=west] at (9.25,3.2) {$2$ pieces};
\node[figtext,anchor=west] at (10.8,3.2) {$1\div2=1/2$};
\node[chipA] (e2) at (8.5,2.52) {$\w{ab}$};
\node[figtext,anchor=west] at (9.25,2.52) {$1$ piece};
\node[figtext,anchor=west] at (10.8,2.52) {$1\div1=1$};
\node[chipB] (e3) at (8.5,1.84) {$\w{ba}$};
\node[figtext,anchor=west] at (9.25,1.84) {$1$ piece};
\node[figtext,anchor=west] at (10.8,1.84) {$1\div1=1$};
\node[chipShared] (e4) at (8.5,1.16) {$\w{aa}$};
\node[figtext,anchor=west] at (9.25,1.16) {$2$ pieces};
\node[figtext,anchor=west] at (10.8,1.16) {$1\div2=1/2$};
\node[figtext] at (10.35,0.42) {the list of the root gate};
\node[chipOut,minimum width=2.3cm,minimum height=1.1cm,align=center] (out) at (14.8,2.5) {$\Zh=3$};
\node[figtext,align=center] at (14.8,3.55) {$1/2+1+1+1/2$};
\node[figtext,align=center] at (14.8,0.85) {the total mass is\\ the estimate};
\draw[flow] (4.03,2.5) -- (4.37,2.5);
\draw[flow] (7.43,2.5) -- (7.77,2.5);
\draw[flow] (12.93,2.5) -- (13.27,2.5);
\end{tikzpicture}
\caption{The list estimator on the worked example, with $K=2$ draws per piece. The pieces $\pi_1$ (blue, solid) and $\pi_2$ (rose, dashed) stand for the rules $S\to AB$ and $S\to BA$, and both generate the word $\w{aa}$ (orange, double border). Every draw starts with the mass $W/K=1$, which is then divided by the number of pieces that contain the drawn word. The two copies of $\w{aa}$ get mass $1/2$ each, so $\w{aa}$ is counted once. The total mass $\Zh$ (emerald) is the output. In this run it equals the number of words.}\label{fig-idea}
\end{figure}
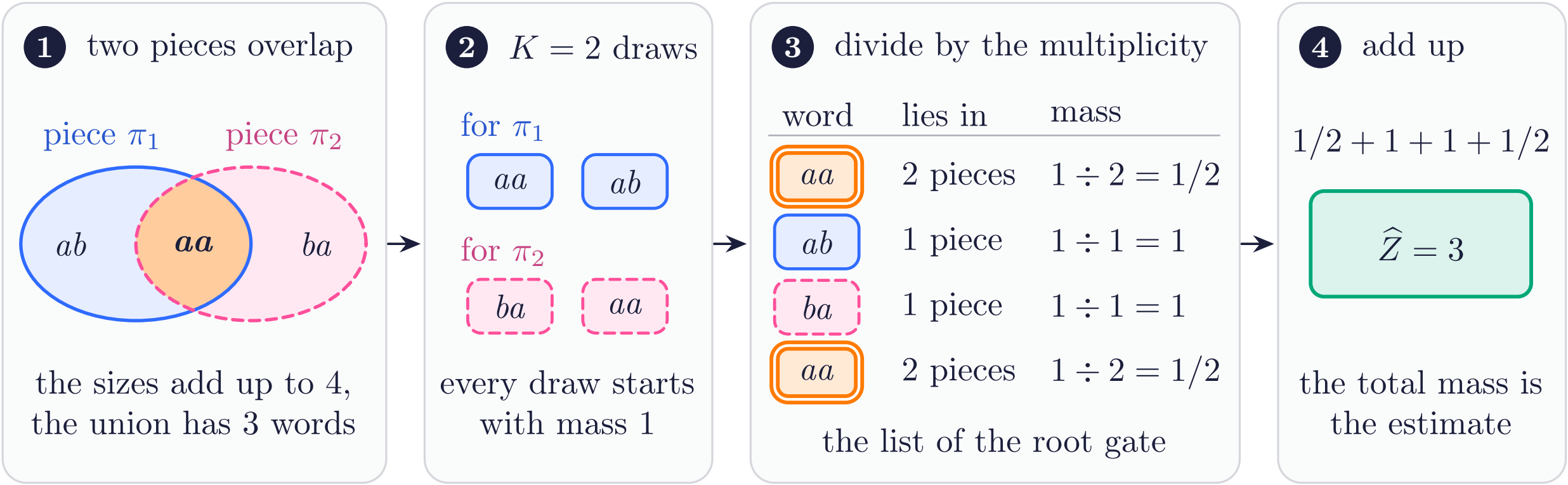

Take the grammar with the five rules $S\to AB$, $S\to BA$, $A\to\w{a}$, $B\to\w{a}$ and $B\to\w{b}$, and words of length $2$. The rule $S\to AB$ generates the words $\w{aa}$ and $\w{ab}$, and the rule $S\to BA$ generates $\w{aa}$ and $\w{ba}$. The grammar therefore generates three words, and the word $\w{aa}$ has two derivations (Figure~\ref{fig-idea}, step~1). This grammar is our worked example throughout the paper.

The estimator works from the letters up to the whole word. For every nonterminal and every interval of positions it keeps a \emph{list} of sampled words, and every entry of a list carries a positive number, its \emph{mass}. We call such a pair of a nonterminal and an interval a \emph{gate}, and we call each way to build the words of a gate from smaller gates a \emph{piece} of the gate. In the example the gate of $S$ on both positions has two pieces, $\pi_1$ for the rule $S\to AB$ and $\pi_2$ for the rule $S\to BA$. Section~\ref{sec-prelim} defines gates and pieces in general, so that circuits are covered as well.

To fill the list of a gate, the estimator makes $K$ \emph{draws} for each piece. A draw for $\pi_1$ picks one word from the list of $A$ and one word from the list of $B$, each with probability proportional to its mass, and concatenates them. The new entry gets the mass
\[
  \frac{W}{K\cdot\mult},
\]
where $W$ is the product of the total masses of the two lists, and the \emph{multiplicity} $\mult$ is the number of pieces of the gate that generate the drawn word. The output $\Zh$ of the estimator is the total mass of the list of the last gate, here the gate of $S$.

Figure~\ref{fig-idea} shows one run with $K=2$. The list of $A$ has total mass $1$ and the list of $B$ has total mass $2$, so $W=2$ for both pieces, and every draw starts with the mass $W/K=1$. The word $\w{aa}$ is generated by both pieces and has multiplicity $2$, so each of its two copies gets the mass $1/2$. The words $\w{ab}$ and $\w{ba}$ have multiplicity $1$ and keep the mass $1$. The output is $3$.

The two factors of a mass have separate tasks. The number $W$ estimates how many words the piece generates, and the factor $W/K$ lets the $K$ entries stand for all of them. The division by the multiplicity shares a word equally among the pieces that generate it. Without this division the word $\w{aa}$ would be counted once for $\pi_1$ and once for $\pi_2$. The division is the correction of Karp, Luby and Madras for a union of sets~\cite{KLM89}.

Other runs give other outputs. If all four draws return $\w{aa}$ the output is $2$, and if none of them does the output is $4$. On average the output is exact. For every gate and every word that the gate generates, the expected total mass of this word in the list of the gate is exactly $1$ (Lemma~\ref{lem-unbiased}). Summed over the words of the last gate, this invariant says that $\Zh$ has expectation $|L_n(G)|$.

\subsection{Results}\label{sec-results}

We write $Z$ for the number that is to be estimated. All our results follow from one statement about the output $\Zh$ of the list estimator with $K$ draws per piece (Theorem~\ref{thm-list}). On every program,
\[
  \E[\Zh]=Z\qquad\text{and}\qquad\E[\Zh^2]\le\Bigl(1+\frac1K\Bigr)^{s}Z^2 .
\]
The number $s$ depends only on the input. It counts the places at which the estimator makes draws along one derivation of a word, and it is the largest such count over all derivations (Section~\ref{sec-prelim}). It is $n-1$ for a grammar and words of length $n$, one for each inner node of a parse tree, and at most $3n$ for a circuit on $n$ variables. In the worked example $s=1$, the exact second moment is $9+\frac{1}{2K}$, and the bound is $9\,(1+\frac1K)$. With $K$ of order $s/\eps^2$ the standard deviation of $\Zh$ is at most $\eps Z/4$, and the median of $O(\log(1/\delta))$ runs is within a factor $1\pm\eps$ of $Z$ with probability at least $1-\delta$. This gives the following bounds.
\begin{itemize}
\item For $\CFG$ the scheme makes $O(n^{7}|R|^{2}\eps^{-2}\log(1/\delta))$ arithmetic operations (Corollary~\ref{cor-cfg}).
\item For $\DNNF$ it makes $O(n\,|\varphi|^{2}\eps^{-2}\log(1/\delta))$ arithmetic operations on a smooth circuit with $|\varphi|$ wires (Corollary~\ref{cor-dnnf}).
\item For $\NFA$ it makes $O(n^{2}m^{3}|\Sigma|\,\eps^{-2}\log(1/\delta))$ arithmetic operations on an automaton with $m$ states over an alphabet $\Sigma$ (Corollary~\ref{cor-nfa}). For a fixed alphabet this is the bound $O(n^2m^3\log(nm)\,\eps^{-2}\log(1/\delta))$ of Meel and de Colnet~\cite{MdC25} without its factor $\log(nm)$. To our knowledge their bound is the lowest published one for $\NFA$.
\end{itemize}
These bounds count arithmetic operations, in which an operation on two masses counts as one step whatever the lengths of their numerators and denominators. The masses of a run are integer multiples of one fixed unit, with polynomially many bits, and the draws can be made with fair coins (Section~\ref{sec-bits}). The schemes are therefore FPRAS, and the corollaries also state their numbers of bit operations. For $\CFG$ this number has degree $11$ in $n$ and $4$ in $|R|$. The bounds of Meel and de Colnet count a step on a number as one step, so we compare them with our numbers of arithmetic operations.

The same lists give an almost uniform sampler. One word drawn from the list of the last gate is within total variation distance $s/K$ of a uniformly random word of the language (Theorem~\ref{thm-sampler}). On unambiguous grammars and deterministic circuits the estimator is exact (Proposition~\ref{prop-exact}), and it extends to weighted counting (Proposition~\ref{prop-weights}).

\subsection{Comparison with the Scheme of Meel and de Colnet}\label{sec-compare}

Both algorithms work from the letters up to the whole word, and both keep samples of words for every node of the input. The scheme of Meel and de Colnet needs, at every node, an estimate of the number of its words that is accurate with high probability. The error allowed for this estimate grows with the height of the node. The scheme therefore first reduces the depth of its input, and this step is the source of the exponent $14$ in its bound (Section~\ref{sec-related-mdc} gives the details). The invariant of the list estimator is an exact statement about expectations. It contains no error parameter, so no gate has to be estimated accurately, one list per gate suffices, and the depth of the input plays no role.

The analyses also differ. In the scheme of Meel and de Colnet the sets of samples of a node are built from those of its children, so they are not independent, and the analysis replaces them by the variables of a separately defined random process. For weighted lists we compute the second moment of the output directly, in two steps. The first step shows that $\E[\Zh^2]$ is an average, over the words $x$ of the language and their derivations, of the expected output of a modified run in which the draws along the derivation are fixed to the parts of $x$ (Lemma~\ref{lem-plant}). We say that $x$ is \emph{planted}. The second step shows that every planted draw raises the expected output by at most the factor $1+1/K$ (Lemma~\ref{lem-first}). A derivation has at most $s$ such draws, which gives $(1+1/K)^s$.

The second step uses one property of programs, which is due to Meel and de Colnet~\cite{MdC26} and which we call the injection lemma. It bounds the number of words of a node that contain a given word at a given part of a derivation. We use their framework of programs and this lemma. The estimator and the proof of its guarantee are new.

\subsection{Contributions and Organization}

\begin{itemize}
\item[(1)] \emph{An unbiased estimator.} The list estimator has expectation $Z$ and second moment at most $(1+1/K)^sZ^2$ on every program (Theorem~\ref{thm-list}). The proof writes the second moment as an average of first moments of planted runs.
\item[(2)] \emph{Approximation schemes.} For $\CFG$ and $\DNNF$ the estimator gives FPRAS whose numbers of arithmetic operations have a far lower degree than the running time of the scheme of Meel and de Colnet, which counts operations in the same way (Corollaries~\ref{cor-cfg} and~\ref{cor-dnnf}). Every mass has polynomially many bits, and for $\CFG$ the number of bit operations is $O(n^9|R|^2(|R|^2n^2+\log^2(n/\eps))\,\eps^{-2}\log(1/\delta))$ (Section~\ref{sec-bits}). For $\NFA$ it gives a bound that, compared with the lowest published one that we know of, has no factor $\log(nm)$ and has an added factor $|\Sigma|$ (Corollary~\ref{cor-nfa}). The same lists give an almost uniform sampler (Theorem~\ref{thm-sampler}).
\item[(3)] \emph{A machine-checked proof.} Lean~4 checks Theorem~\ref{thm-list}, the step from its two bounds to the approximation guarantee, Theorem~\ref{thm-sampler}, Propositions~\ref{prop-exact} (for multiplicity $1$), \ref{prop-weights} and~\ref{prop-draws}, and the properties of the three programs that the corollaries use. It does not check numbers of operations, the bit length of the masses, or the translation of a circuit into a program. Section~\ref{sec-formal} gives the scope result by result.
\end{itemize}

Section~\ref{sec-prelim} defines programs and fixes the notation. Section~\ref{sec-estimator} gives the list estimator, its guarantee and what follows from it, and Section~\ref{sec-analysis} proves the guarantee. The worked example returns at every step of both sections. Section~\ref{sec-formal} describes the formal verification, Section~\ref{sec-experiments} reports experiments, Section~\ref{sec-related} discusses related work, and Section~\ref{sec-conclusion} concludes.

\section{Preliminaries}\label{sec-prelim}

Throughout, $\Sigma$ is a finite alphabet. A word of length $n$ has the positions $1,\dots,n$. Our algorithm handles parts of words, so we define words over arbitrary sets of positions. For a finite nonempty set $V$ of \emph{positions}, a \emph{word over $V$} assigns a letter of $\Sigma$ to every position in $V$, and $\Sigma^V$ is the set of these words. If $V_1$ and $V_2$ are disjoint, $u\in\Sigma^{V_1}$ and $v\in\Sigma^{V_2}$, then $uv$ denotes the word over $V_1\cup V_2$ that agrees with $u$ on $V_1$ and with $v$ on $V_2$. We call it the \emph{combination} of $u$ and $v$. For $x\in\Sigma^V$ and $V'\subseteq V$, the word $x|_{V'}$ is the restriction of $x$ to the positions in $V'$. We write $\ind{\mathcal{P}}$ for the number that is $1$ if the statement $\mathcal{P}$ holds and $0$ otherwise.

\subsection{Programs}

The list estimator works on a \emph{program}, which builds sets of words from single words by unions and products. Grammars, circuits and automata all translate into programs. Our programs are a normal form of the $(\cup,\cdot)$ programs that Gore et al.~\cite{GJKSM97} introduced and that Meel and de Colnet~\cite{MdC26} use.

\begin{definition}\label{def-program}
A \emph{program} is a finite set of \emph{gates} with one distinguished gate, the \emph{root}. Every gate $g$ has a nonempty set $V_g$ of positions and a nonempty list of \emph{pieces}. Every piece has a \emph{language}, which is a set of words over $V_g$. A piece of $g$ is of one of three kinds.
\begin{itemize}
\item A \emph{leaf piece} is a single word over $V_g$. Its language consists of this word.
\item A piece can be a gate $c$ with $V_c=V_g$. Its language is $L_c$.
\item A piece can be a pair of gates $(c_1,c_2)$ such that $V_g$ is the disjoint union of $V_{c_1}$ and $V_{c_2}$. Its language is $\{uv \mid u\in L_{c_1},\,v\in L_{c_2}\}$.
\end{itemize}
The \emph{language} $L_g\subseteq\Sigma^{V_g}$ of a gate $g$ is the union of the languages of its pieces. The gates that occur in the pieces of $g$ are the \emph{children} of $g$, and the program is acyclic, that is, no gate can be reached from itself by going to children.
\end{definition}

\begin{figure}[t]
\centering
\begin{tikzpicture}[x=1cm,y=1cm]
\node[gate,line width=1pt] (root) at (0,0) {root gate $(S,0,2)$\\ $\{\textcolor{cOrange!85!ink}{\boldsymbol{\w{aa}}},\,\w{ab},\,\w{ba}\}$};
\node[pieceA] (p1) at (-3.1,-1.55) {$\pi_1$};
\node[pieceB] (p2) at (3.1,-1.55) {$\pi_2$};
\node[gate] (a01) at (-4.9,-3.25) {$(A,0,1)$\\ $\{\w{a}\}$};
\node[gate] (b12) at (-1.6,-3.25) {$(B,1,2)$\\ $\{\w{a},\w{b}\}$};
\node[gate] (b01) at (1.6,-3.25) {$(B,0,1)$\\ $\{\w{a},\w{b}\}$};
\node[gate] (a12) at (4.9,-3.25) {$(A,1,2)$\\ $\{\w{a}\}$};
\draw[cBlue,line width=1pt] (root) -- (p1);
\draw[cRose,line width=1pt,densely dashed] (root) -- (p2);
\draw[flow,draw=cBlue] (p1) -- (a01);
\draw[flow,draw=cBlue] (p1) -- (b12);
\draw[flow,draw=cRose,densely dashed] (p2) -- (b01);
\draw[flow,draw=cRose,densely dashed] (p2) -- (a12);
\node[figtext,anchor=east,text=cBlue!75!ink] at (-3.55,-1.55) {$\{\textcolor{cOrange!85!ink}{\boldsymbol{\w{aa}}},\,\w{ab}\}$};
\node[figtext,anchor=west,text=cRose!75!ink] at (3.55,-1.55) {$\{\textcolor{cOrange!85!ink}{\boldsymbol{\w{aa}}},\,\w{ba}\}$};
\node[figtext,text=ink!70] at (-4.9,-4.05) {position $1$};
\node[figtext,text=ink!70] at (-1.6,-4.05) {position $2$};
\node[figtext,text=ink!70] at (1.6,-4.05) {position $1$};
\node[figtext,text=ink!70] at (4.9,-4.05) {position $2$};
\end{tikzpicture}
\caption{The program of the worked example, the grammar with the rules $S\to AB$, $S\to BA$, $A\to\w{a}$, $B\to\w{a}$ and $B\to\w{b}$ at length $2$. Every gate is shown with its language. The root has the two pieces $\pi_1$ (blue, solid) and $\pi_2$ (rose, dashed). Each of them is a pair of gates, and their languages share the word $\w{aa}$ (orange). The four gates at the bottom have leaf pieces only.}\label{fig-example}
\end{figure}
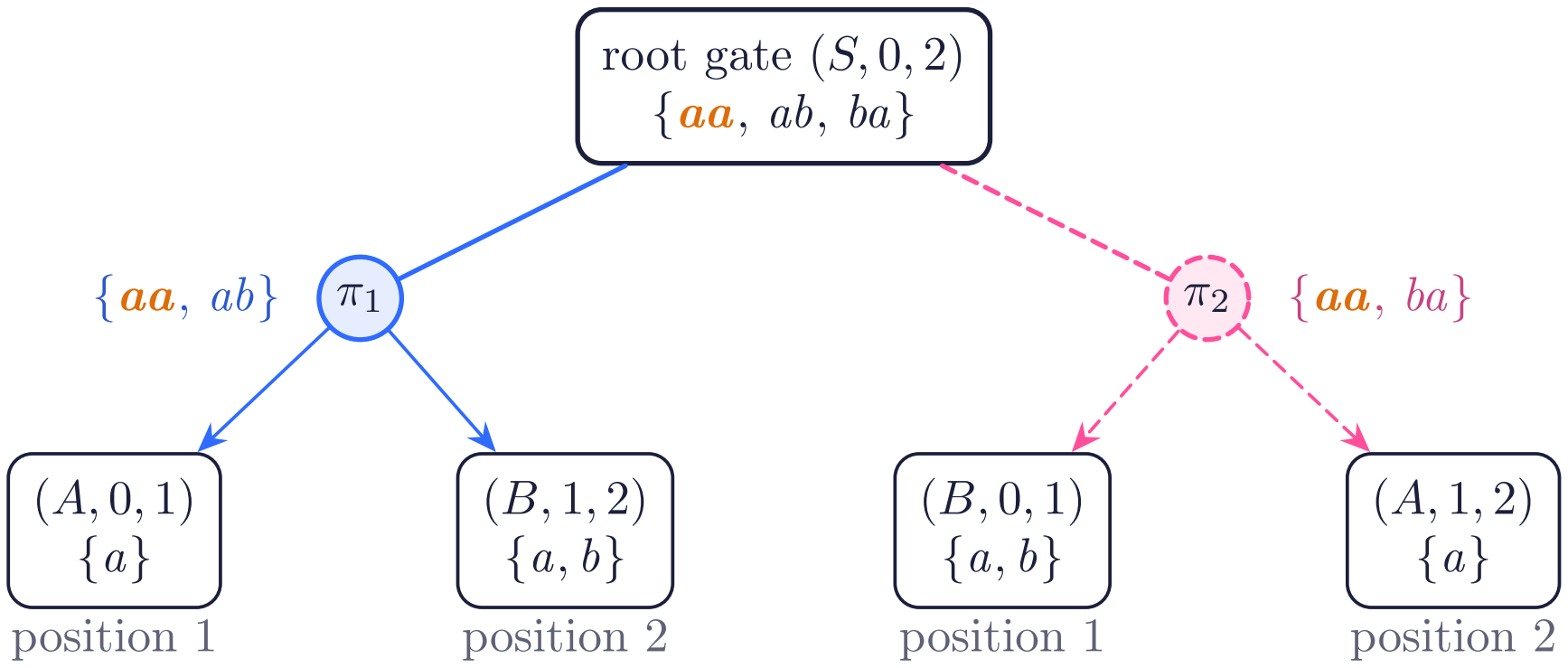

A piece that is a pair forms a product of two languages, and a gate with several pieces forms a union. Figure~\ref{fig-example} shows the program of the worked example. Its root is the gate $(S,0,2)$ with the positions $1$ and $2$. The root has the two pieces $\pi_1=((A,0,1),(B,1,2))$ and $\pi_2=((B,0,1),(A,1,2))$, and each of the four other gates has only leaf pieces.

We write $n_g=|L_g|$ for the number of words of a gate $g$ and $n_\pi$ for the number of words in the language of a piece $\pi$. The number that the estimator approximates is $Z=n_{\rt}$, the number of words of the root. Every gate has at least one piece, and by induction from the leaf pieces every piece has a nonempty language. Hence no language of a program is empty. The \emph{size} $|P|$ of a program $P$ is its number of pieces.

\paragraph{Multiplicity.} For a gate $g$ and a word $x\in\Sigma^{V_g}$, the \emph{multiplicity} $\mult_g(x)$ is the number of pieces of $g$ whose language contains $x$. A word of $L_g$ has multiplicity at least $1$. In the example, $\mult_{\rt}(\w{aa})=2$ and $\mult_{\rt}(\w{ab})=\mult_{\rt}(\w{ba})=1$. The sizes of the two pieces add up to $\sum_{x}\mult_{\rt}(x)=4$, while $Z=3$. We assume that $\mult_g(x)$ can be computed in polynomial time, which holds in all our applications.

\paragraph{Derivation trees.} A \emph{derivation tree} of a word $x\in L_g$ at a gate $g$ records one way in which the program produces $x$. It chooses a piece $\pi$ of $g$ whose language contains $x$. If $\pi$ is a leaf piece the tree ends there. Otherwise it continues, for every gate $c$ of $\pi$, with a derivation tree of $x|_{V_c}$ at $c$. In the example the word $\w{aa}$ has two derivation trees at the root, one that chooses $\pi_1$ and one that chooses $\pi_2$, and the words $\w{ab}$ and $\w{ba}$ have one each.

Two gates of a derivation tree are either related as ancestor and descendant, or their sets of positions are disjoint. This holds because the two gates of a pair have disjoint sets of positions and every gate below them stays inside these sets. Moreover the gates of a derivation tree are distinct. Two gates with disjoint nonempty sets of positions are different, and a gate cannot occur below itself in an acyclic program.

\paragraph{Sampled gates.} We call a gate of a derivation tree \emph{sampled} if the piece that the tree chooses at this gate is not a leaf piece. The sampled gates are the gates at which the algorithm of Section~\ref{sec-estimator} makes draws. We write $s$ for the largest number of sampled gates on a derivation tree at the root, over all words of $L_{\rt}$ and all their derivation trees. In the example the root is the only sampled gate of each of the four derivation trees, so $s=1$. The number $s$ is the exponent in the bound of Theorem~\ref{thm-list}.

\subsection{The Programs of Grammars and Circuits}

\paragraph{Grammars.} Let $G$ be a context-free grammar in Chomsky normal form with the set $R$ of rules and the start symbol $S$, and let $n\ge1$. Every rule has the form $A\to BC$ or $A\to a$, for nonterminals $A$, $B$, $C$ and a letter $a$. The \emph{program of $G$ at length $n$} has a gate $(A,i,j)$ for every nonterminal $A$ and all $0\le i<j\le n$ such that $A$ derives some word of length $j-i$. The positions of this gate are $i+1,\dots,j$.
\begin{itemize}
\item The gate $(A,i,i+1)$ has one leaf piece for every rule $A\to a$, namely the letter $a$ at position $i+1$.
\item For $j>i+1$ the gate $(A,i,j)$ has the piece $((B,i,k),(C,k,j))$ for every rule $A\to BC$ and every $k$ with $i<k<j$ for which both gates exist.
\end{itemize}
The language of the gate $(A,i,j)$ is the set of words of length $j-i$ that $A$ derives, placed at the positions $i+1,\dots,j$. The root is $(S,0,n)$, so $Z=|L_n(G)|$. The program has $O(|R|\,n^3)$ pieces. A derivation tree at the root is a parse tree of a word of length $n$. It has $n-1$ sampled gates, one for each inner node of the parse tree, so $s=n-1$.

The multiplicity $\mult_{(A,i,j)}(y)$ of a word $y$ of length $j-i>1$ is the number of pairs of a rule $A\to BC$ and a split point $k$ such that $B$ derives the first $k-i$ letters of $y$ and $C$ derives the rest. The Cocke--Younger--Kasami algorithm computes with $O(|R|\,n^3)$ operations which nonterminals derive which factors of $y$. After that, the multiplicity is obtained with $O(|R|\,n)$ operations.

\paragraph{Circuits.} A circuit in negation normal form has input gates labelled by literals, $\wedge$ gates and $\vee$ gates. It is \emph{decomposable} (a DNNF circuit) if the inputs of every $\wedge$ gate depend on pairwise disjoint sets of variables, and \emph{smooth} if all inputs of every $\vee$ gate depend on the same set of variables~\cite{Dar01}. Every DNNF circuit can be made smooth in polynomial time~\cite{Dar01}, which can increase its size. We consider smooth DNNF circuits in which every $\wedge$ gate has two inputs and no $\vee$ gate is an input of an $\vee$ gate. Such a circuit is a program over the alphabet $\{0,1\}$ whose positions are the variables.
\begin{itemize}
\item An input gate with a literal of the variable $v$ becomes a gate with the position $v$ and one leaf piece, the value that satisfies the literal.
\item An $\wedge$ gate becomes a gate with one piece, the pair of its two inputs.
\item An $\vee$ gate becomes a gate with one piece for each of its inputs, and each of these pieces is a single gate.
\end{itemize}
The language of a gate is the set of assignments to its variables that satisfy it, so $Z$ is the number of satisfying assignments of the root on its variables. A derivation tree chooses one input at every $\vee$ gate and keeps both inputs at every $\wedge$ gate. It has at most $n$ input gates, since their variables are distinct, and so at most $n-1$ gates that come from $\wedge$ gates. Every $\vee$ gate of the tree is followed by an input gate or an $\wedge$ gate, so there are at most $2n-1$ of them. All gates of the last two kinds are sampled, which gives $s\le3n$. The multiplicity of an assignment at an $\vee$ gate is the number of inputs of the gate that the assignment satisfies, and one evaluation of the circuit computes it. We write $|\varphi|$ for the number of wires of the circuit, which is the size of the program up to a constant factor.

\subsection{Approximation Schemes and Cost Models}\label{sec-cost}

\paragraph{The median argument.} A \emph{randomized approximation scheme} for a quantity $Z$ is a randomized algorithm that takes the input and rationals $\eps\in(0,1]$ and $\delta\in(0,1)$ and returns a number $\Zh$ with
\[
  \Pr\bigl[(1-\eps)Z\le\Zh\le(1+\eps)Z\bigr]\ge1-\delta .
\]
It is a \emph{fully polynomial-time randomized approximation scheme} (FPRAS) if, in addition, it runs in time polynomial in the size of the input, $1/\eps$ and $\log(1/\delta)$.
An unbiased estimator with a bounded second moment gives such a scheme in a standard way. Suppose that $\E[\Zh]=Z$ and $\E[\Zh^2]\le(1+\eps^2/16)\,Z^2$. Then the variance of $\Zh$ is at most $\eps^2Z^2/16$, and by Chebyshev's inequality $|\Zh-Z|>\eps Z$ has probability at most $1/16$. Take the median of $J=\lceil3\ln(1/\delta)\rceil$ independent copies of $\Zh$. The median deviates from $Z$ by more than $\eps Z$ only if at least $J/2$ of the copies do. There are at most $2^J$ sets of copies, and all copies of a fixed set of size at least $J/2$ deviate with probability at most $(1/16)^{J/2}=4^{-J}$. The median therefore fails with probability at most $2^{-J}\le\delta$. We refer to this as the \emph{median argument}.

\paragraph{Cost models.} A mass in the list estimator is a positive rational number. We state the cost of our schemes in two models. The first counts \emph{arithmetic operations}. An addition, multiplication, division or comparison of two rational numbers counts as one operation, and so does every other elementary step, such as reading a letter or following a reference. In this model an operation on two masses counts as one operation whatever the lengths of their numerators and denominators. The second model counts \emph{bit operations}, and its only source of randomness is a sequence of fair coin flips. With the school methods, an addition or comparison of two integers takes a number of bit operations linear in their length, and a multiplication or a division with remainder takes a number quadratic in their length. A coin flip counts as one bit operation. The running time in the definition of an FPRAS is a number of bit operations. Section~\ref{sec-bits} shows that the masses of a run have polynomially many bits and that the draws can be made with fair coins, so that every bound on arithmetic operations in this paper also gives a bound on bit operations. A \emph{draw} picks an entry of a list with probability proportional to its mass. With the alias method~\cite{Wal77,Vos91}, a list of $N$ entries is prepared in $O(N)$ operations, and after that each draw takes a constant number of operations and one uniformly random number.

\section{The List Estimator}\label{sec-estimator}

This section gives the algorithm and its guarantee (Section~\ref{sec-alg}), the bit length of its masses (Section~\ref{sec-bits}), the approximation schemes for $\CFG$, $\DNNF$ and $\NFA$ (Section~\ref{sec-schemes}), the sampler and the cases in which the estimate is exact (Section~\ref{sec-sampling}), and two extensions (Section~\ref{sec-ext}).

\subsection{The Algorithm and its Guarantee}\label{sec-alg}

The estimator computes one list for every gate of a program. A \emph{list} for a gate $g$ is a finite collection of \emph{entries} $(x,\mu)$, in which $x\in L_g$ is a word and $\mu>0$ is a rational number, the \emph{mass} of the entry. The same word can occur in several entries. For a list $\Lambda$ and a word $x$, we write $\Lambda\{x\}$ for the total mass of the entries with the word $x$, and $|\Lambda|$ for the total mass of all entries. A \emph{draw} from $\Lambda$ returns the word of an entry that is chosen with probability proportional to its mass. A draw therefore returns $x$ with probability $\Lambda\{x\}/|\Lambda|$.

Algorithm~\ref{alg-list} computes a list $\Lambda_g$ for every gate $g$, children before parents, and returns the total mass of the list of the root. Its parameter $K$ is the number of draws per piece. All draws are independent of each other, given the lists that they draw from.

\begin{algorithm}[t]
\caption{$\proc{ListEstimator}(P,K)$}\label{alg-list}
\begin{algorithmic}[1]
\Require a program $P$ and an integer $K\ge1$
\Ensure a rational number $\Zh$, the estimate of the number $Z$ of words of the root of $P$
\ForAll{gates $g$ of $P$, children before parents}
  \State $\Lambda_g\gets$ the empty list
  \ForAll{pieces $\pi$ of $g$}
    \If{$\pi$ is a leaf piece with the word $x$}
      \State add the entry $(x,\,1/\mult_g(x))$ to $\Lambda_g$\label{line-leaf}
    \Else
      \State $W_\pi\gets$ the product of the total masses $|\Lambda_{c}|$ of the gates $c$ of $\pi$\label{line-W}
      \For{$j=1,\dots,K$}\label{line-loop}
        \State draw a word from $\Lambda_{c}$ for every gate $c$ of $\pi$
        \State $x\gets$ the combination of the drawn words
        \State add the entry $(x,\,W_\pi/(K\,\mult_g(x)))$ to $\Lambda_g$\label{line-mass}
      \EndFor
    \EndIf
  \EndFor
\EndFor
\State \Return $\Zh=|\Lambda_{\rt}|$\label{line-out}
\end{algorithmic}
\end{algorithm}

A leaf piece puts its word into the list (line~\ref{line-leaf}). Every other piece makes $K$ draws (lines~\ref{line-loop} to~\ref{line-mass}). For a piece that is a single gate $c$, a draw takes one word from $\Lambda_c$, and $W_\pi=|\Lambda_c|$. For a piece that is a pair $(c_1,c_2)$, a draw takes a word from each of the two lists and combines them, and $W_\pi=|\Lambda_{c_1}|\cdot|\Lambda_{c_2}|$. In both cases $W_\pi$ is the estimate that the lists give for the number $n_\pi$ of words of the piece. The mass in line~\ref{line-mass} has the two factors that Section~\ref{sec-overview} described. The factor $W_\pi/K$ gives the $K$ entries of the piece the total mass $W_\pi$ before the division. The division by $\mult_g(x)$ shares the word $x$ equally among the pieces of $g$ that contain it.

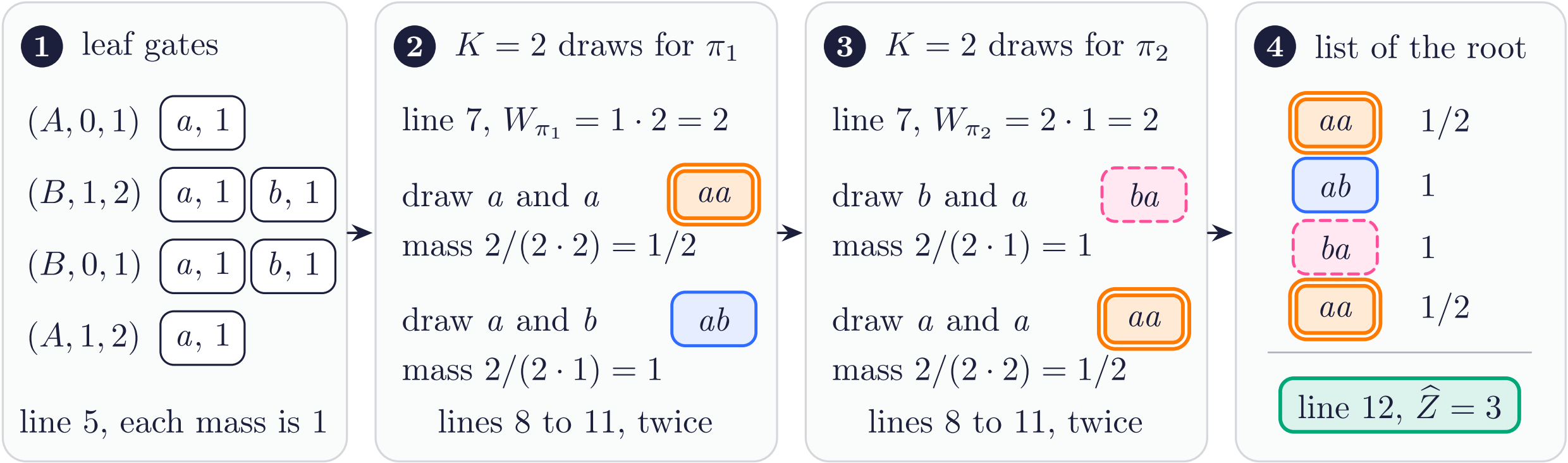
\begin{figure}[t]
\centering
\begin{tikzpicture}[x=1cm,y=1cm]
\begin{scope}[shift={(0,3.85)}]
  \node[panel,minimum width=3.6cm,minimum height=4.8cm,anchor=south west] at (0,0) {};
  \node[stepno] at (0.42,4.35) {1};
  \node[figtext,anchor=west] at (0.7,4.35) {leaf gates};
  \node[figtext,anchor=west] at (0.12,3.55) {$(A,0,1)$};
  \node[chip] at (2.1,3.55) {$\w{a},\,1$};
  \node[figtext,anchor=west] at (0.12,2.8) {$(B,1,2)$};
  \node[chip] at (2.1,2.8) {$\w{a},\,1$};
  \node[chip] at (3.05,2.8) {$\w{b},\,1$};
  \node[figtext,anchor=west] at (0.12,2.05) {$(B,0,1)$};
  \node[chip] at (2.1,2.05) {$\w{a},\,1$};
  \node[chip] at (3.05,2.05) {$\w{b},\,1$};
  \node[figtext,anchor=west] at (0.12,1.3) {$(A,1,2)$};
  \node[chip] at (2.1,1.3) {$\w{a},\,1$};
  \node[figtext,text=ink] at (1.8,0.4) {line 5, each mass is $1$};
\end{scope}
\begin{scope}[shift={(3.9,3.85)}]
  \node[panel,minimum width=4.2cm,minimum height=4.8cm,anchor=south west] at (0,0) {};
  \node[stepno] at (0.42,4.35) {2};
  \node[figtext,anchor=west] at (0.7,4.35) {$K=2$ draws for $\pi_1$};
  \node[figtext,anchor=west] at (0.15,3.55) {line 7, $W_{\pi_1}=1\cdot2=2$};
  \node[figtext,anchor=west] at (0.15,2.8) {draw $\w{a}$ and $\w{a}$};
  \node[chipShared] at (3.55,2.8) {$\w{aa}$};
  \node[figtext,anchor=west] at (0.15,2.25) {mass $2/(2\cdot2)=1/2$};
  \node[figtext,anchor=west] at (0.15,1.5) {draw $\w{a}$ and $\w{b}$};
  \node[chipA] at (3.55,1.5) {$\w{ab}$};
  \node[figtext,anchor=west] at (0.15,0.95) {mass $2/(2\cdot1)=1$};
  \node[figtext,text=ink] at (2.1,0.4) {lines 8 to 11, twice};
\end{scope}
\begin{scope}[shift={(8.4,3.85)}]
  \node[panel,minimum width=4.2cm,minimum height=4.8cm,anchor=south west] at (0,0) {};
  \node[stepno] at (0.42,4.35) {3};
  \node[figtext,anchor=west] at (0.7,4.35) {$K=2$ draws for $\pi_2$};
  \node[figtext,anchor=west] at (0.15,3.55) {line 7, $W_{\pi_2}=2\cdot1=2$};
  \node[figtext,anchor=west] at (0.15,2.8) {draw $\w{b}$ and $\w{a}$};
  \node[chipB] at (3.55,2.8) {$\w{ba}$};
  \node[figtext,anchor=west] at (0.15,2.25) {mass $2/(2\cdot1)=1$};
  \node[figtext,anchor=west] at (0.15,1.5) {draw $\w{a}$ and $\w{a}$};
  \node[chipShared] at (3.55,1.5) {$\w{aa}$};
  \node[figtext,anchor=west] at (0.15,0.95) {mass $2/(2\cdot2)=1/2$};
  \node[figtext,text=ink] at (2.1,0.4) {lines 8 to 11, twice};
\end{scope}
\begin{scope}[shift={(12.9,3.85)}]
  \node[panel,minimum width=3.45cm,minimum height=4.8cm,anchor=south west] at (0,0) {};
  \node[stepno] at (0.42,4.35) {4};
  \node[figtext,anchor=west] at (0.7,4.35) {list of the root};
  \node[chipShared] at (1.05,3.55) {$\w{aa}$}; \node[figtext,anchor=west] at (1.8,3.55) {$1/2$};
  \node[chipA] at (1.05,2.9) {$\w{ab}$};      \node[figtext,anchor=west] at (1.8,2.9) {$1$};
  \node[chipB] at (1.05,2.25) {$\w{ba}$};     \node[figtext,anchor=west] at (1.8,2.25) {$1$};
  \node[chipShared] at (1.05,1.6) {$\w{aa}$}; \node[figtext,anchor=west] at (1.8,1.6) {$1/2$};
  \draw[ink!35,line width=0.5pt] (0.35,1.15) -- (3.1,1.15);
  \node[chipOut,minimum width=2.5cm] at (1.725,0.6) {line 12, $\Zh=3$};
\end{scope}
\draw[flow] (3.62,6.25) -- (3.88,6.25);
\draw[flow] (8.12,6.25) -- (8.38,6.25);
\draw[flow] (12.62,6.25) -- (12.88,6.25);
\end{tikzpicture}
\caption{One run of Algorithm~\ref{alg-list} on the program of Figure~\ref{fig-example} with $K=2$, step by step, with the line numbers of the algorithm. The masses of the two copies of the shared word $\w{aa}$ (orange, double border) are halved, and the output is $3$.}\label{fig-run}
\end{figure}

Figure~\ref{fig-run} follows Algorithm~\ref{alg-list} on the program of the worked example with $K=2$. Every word of a leaf gate has multiplicity $1$, so the list of a gate of $A$ consists of the entry $(\w{a},1)$, and the list of a gate of $B$ consists of the entries $(\w{a},1)$ and $(\w{b},1)$. Hence $W_{\pi_1}=W_{\pi_2}=2$. A draw for $\pi_1$ returns $\w{aa}$ or $\w{ab}$ with probability $1/2$ each. It adds the entry $(\w{aa},1/K)$ in the first case, because $\w{aa}$ has multiplicity $2$ at the root, and the entry $(\w{ab},2/K)$ in the second case. The draws for $\pi_2$ behave in the same way with $\w{ba}$ in place of $\w{ab}$.

On every program the output is right on average, and its spread is bounded in terms of $s$ alone.

\begin{theorem}\label{thm-list}
Let $P$ be a program, let $Z$ be the number of words of its root, and let $s$ be the largest number of sampled gates on a derivation tree at the root. For every $K\ge1$, the output $\Zh$ of Algorithm~\ref{alg-list} satisfies
\[
  \E[\Zh]=Z\qquad\text{and}\qquad\E[\Zh^2]\le\Bigl(1+\frac1K\Bigr)^{s}Z^2 .
\]
\end{theorem}

Section~\ref{sec-analysis} proves the theorem. The second claim says that the variance of $\Zh/Z$ is at most $(1+1/K)^s-1$, which is at most $2s/K$ when $K\ge s$. The bound depends on the program only through $s$. It does not depend on the number of gates, on the number of pieces of a gate, or on the depth of the program. In particular the theorem places no condition on the lists of the inner gates. The scheme of Meel and de Colnet, in contrast, needs an accurate estimate at every node (Section~\ref{sec-compare}). The next example compares the two claims with the exact values in the worked example.

\begin{figure}[t]
\centering
\begin{tikzpicture}[x=1cm,y=1cm]
\node[panel,minimum width=9.3cm,minimum height=3.55cm,anchor=south west] at (0,0) {};
\node[figtext,anchor=west] at (0.2,3.15) {two other runs with $K=2$};
\node[figtext,anchor=west,text=ink] at (0.2,2.5) {draws for $\pi_1$};
\node[figtext,anchor=west,text=ink] at (2.85,2.5) {draws for $\pi_2$};
\node[figtext,anchor=west,text=ink] at (5.5,2.5) {masses};
\node[figtext,anchor=west,text=ink] at (7.75,2.5) {output};
\draw[ink!60,line width=0.5pt] (0.2,2.25) -- (9.1,2.25);
\node[chipShared] at (0.8,1.65) {$\w{aa}$}; \node[chipShared] at (1.85,1.65) {$\w{aa}$};
\node[chipShared] at (3.45,1.65) {$\w{aa}$}; \node[chipShared] at (4.5,1.65) {$\w{aa}$};
\node[figtext,anchor=west] at (5.5,1.65) {$4\times1/2$};
\node[chipOut] at (8.35,1.65) {$\Zh=2$};
\node[chipA] at (0.8,0.75) {$\w{ab}$}; \node[chipA] at (1.85,0.75) {$\w{ab}$};
\node[chipB] at (3.45,0.75) {$\w{ba}$}; \node[chipB] at (4.5,0.75) {$\w{ba}$};
\node[figtext,anchor=west] at (5.5,0.75) {$4\times1$};
\node[chipOut] at (8.35,0.75) {$\Zh=4$};
\begin{scope}[shift={(9.6,0)}]
  \node[panel,minimum width=6.75cm,minimum height=3.55cm,anchor=south west] at (0,0) {};
  \node[figtext,anchor=west] at (0.2,3.15) {probability of each output, $K=2$};
  \begin{scope}[shift={(0.95,0.72)}]
    \draw[ink,line width=0.6pt] (-0.5,0) -- (5.4,0);
    \foreach \i/\v/\p/\h in {0/2/{1/16}/0.2, 1/2.5/{4/16}/0.8, 2/3/{6/16}/1.2, 3/3.5/{4/16}/0.8, 4/4/{1/16}/0.2} {
      \fill[tEmerald,draw=cEmerald,line width=0.9pt,rounded corners=1.5pt] (\i*1.22-0.32,0) rectangle (\i*1.22+0.32,\h);
      \node[figtext,anchor=north] at (\i*1.22,-0.05) {$\v$};
      \node[figtext,anchor=south] at (\i*1.22,\h) {$\p$};
    }
  \end{scope}
\end{scope}
\end{tikzpicture}
\caption{The output of Algorithm~\ref{alg-list} on the worked example with $K=2$ varies from run to run. Left, the two runs with the smallest and the largest output. Right, the probability of each output. The output is $4-N/2$, where $N$ is the number of the four draws that return $\w{aa}$, and its mean is the exact count $3$.}\label{fig-runs}
\end{figure}
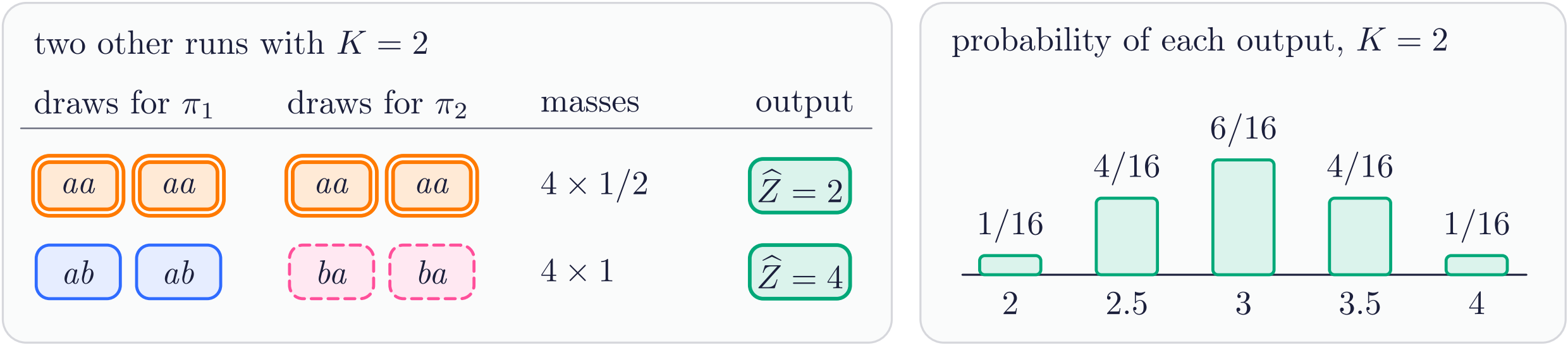

\begin{example}\label{ex-run}
In the program of Figure~\ref{fig-example} we have $Z=3$ and $s=1$. The invariant of Section~\ref{sec-overview} can be checked by hand. The word $\w{aa}$ is returned by each of the $2K$ draws with probability $1/2$ and then gets the mass $1/K$, which gives the expected total mass $2K\cdot\frac12\cdot\frac1K=1$ in the list of the root. The word $\w{ab}$ is returned by each of the $K$ draws for $\pi_1$ with probability $1/2$ and gets the mass $2/K$, which gives $K\cdot\frac12\cdot\frac2K=1$ as well.

The output is too small when the shared word $\w{aa}$ is drawn often and too large when it is drawn rarely (Figure~\ref{fig-runs}). If $N$ of the $2K$ draws return $\w{aa}$, then
\[
  \Zh=\frac{N+2\,(2K-N)}{K}=4-\frac{N}{K} .
\]
The number $N$ has the binomial distribution with $2K$ trials and success probability $1/2$. Its mean is $K$ and its variance is $K/2$. Therefore $\E[\Zh]=3$, the variance of $\Zh$ is $\frac{1}{2K}$, and
\[
  \E[\Zh^2]=9+\frac{1}{2K}\ \le\ 9\,\Bigl(1+\frac1K\Bigr),
\]
where the right-hand side is the bound of Theorem~\ref{thm-list}. The relative variance of $\Zh$ is $\frac{1}{18K}$, and the theorem bounds it by $\frac1K$.
\end{example}

\paragraph{From the theorem to an approximation scheme.} Let $s\ge1$ and $K=\lceil32s/\eps^2\rceil$. Then $(1+1/K)^s\le e^{s/K}\le e^{\eps^2/32}\le1+\eps^2/16$. By the median argument of Section~\ref{sec-prelim}, the median of $\lceil3\ln(1/\delta)\rceil$ runs of Algorithm~\ref{alg-list} is within a factor $1\pm\eps$ of $Z$ with probability at least $1-\delta$. One run makes $K$ draws for each piece that is not a leaf piece, and it computes one multiplicity per draw. On a program $P$ the scheme therefore makes $O(s\,|P|\,\eps^{-2}\log(1/\delta))$ draws. If $s=0$ the program has no sampled gate, and one run with $K=1$ returns $Z$.

\subsection{Bit Length of the Masses and Draws with Fair Coins}\label{sec-bits}

Theorem~\ref{thm-list} is a statement about exact rational masses and exact draws. To count bit operations, we bound the length of the masses and make the draws with fair coins. Two numbers of the program enter the bounds. For a gate $g$, let $e(g)$ be the largest number of gates of a derivation tree at $g$, over all words of $L_g$ and all their derivation trees, and let $e$ be the largest $e(g)$ over all gates $g$. The gates of a derivation tree are distinct (Section~\ref{sec-prelim}), and a program has at most $|P|$ gates, so $e\le|P|$. Let $p$ be the largest number of pieces of a gate, and let $L$ be the least common multiple of the integers $1,\dots,p$. A multiplicity $\mult_g(x)$ counts pieces of $g$, so it is at most $p$ and divides $L$. In the worked example $e=3$, because a derivation tree at the root consists of the root and two gates with one position each, and $p=L=2$.

\begin{lemma}[Denominators]\label{lem-denom}
In every run of Algorithm~\ref{alg-list}, for every gate $g$ and every entry of $\Lambda_g$ with mass $\mu$, the number $(KL)^{e(g)}\mu$ is a positive integer. In particular $(KL)^{e(g)}|\Lambda_g|$ is a positive integer.
\end{lemma}

The mass of an entry is built from the factors $1/K$ and $1/\mult_g(x)$ and from the total masses of the lists of the gates below. All these denominators divide powers of the one number $KL$, so a sum of masses has a denominator of the same form. The exponent grows by one at every gate of a derivation tree, and this is why $e(g)$ appears.

\begin{lemma}[Size]\label{lem-size}
In every run of Algorithm~\ref{alg-list}, $|\Lambda_g|\le p^{e(g)}$ for every gate $g$.
\end{lemma}

A leaf piece adds a mass of at most $1$. The $K$ draws of another piece $\pi$ add at most $W_\pi$ in total, because every drawn word has multiplicity at least $1$. A gate has at most $p$ pieces, so its total mass is at most $p$ times the largest of these amounts.

By the two lemmas, every mass, every total mass and every product $W_\pi$ in a run equals $N/(KL)^e$ for an integer $N$ with $1\le N\le(KLp)^e$ (Appendix~\ref{app-bits}). The integer $N$ has at most
\[
  b=e\,\lceil\log_2(KLp)\rceil+1
\]
bits. Hanson~\cite{Han72} showed that $L<3^p$, so $b=O(e\,(\log K+p))$. We store every mass as its integer $N$. The arithmetic of Algorithm~\ref{alg-list} then becomes integer arithmetic in which every division is exact, and the alias method works on these integers as well. A draw needs one uniformly random integer below a given integer $M$, and we draw it by rejection.

\begin{lemma}[Draws with fair coins]\label{lem-coins}
Let $M\ge1$ and $c\ge1$ be integers, and let $k$ be the least integer with $M\le2^k$. Repeat the following at most $c$ times. Flip $k$ fair coins, read them as the binary digits of an integer $r$ with $0\le r<2^k$, and stop with $r$ if $r<M$. If no attempt stops, the procedure fails. It fails with probability at most $2^{-c}$, and given that it does not fail, $r$ is uniformly distributed on $\{0,\dots,M-1\}$. It flips at most $ck$ coins.
\end{lemma}

Each attempt succeeds with probability $M/2^k$, which is more than $1/2$ unless $M=1$, and then the first attempt succeeds. A run with a failed draw is counted as a failed run. The next theorem puts the pieces together. Appendix~\ref{app-bits} proves it and the three lemmas.

\begin{theorem}[Bit operations]\label{thm-bits}
Let $P$ be a program with $s\ge1$, let $K=\lceil32s/\eps^2\rceil$ and $J=\lceil3\ln(1/\delta)\rceil$, and suppose that one run of Algorithm~\ref{alg-list} makes at most $T$ arithmetic operations and at most $D$ draws from lists. Let $\beta\ge b$ be an upper bound on the number of bits of the letters, references and counters of a run. Run the scheme of Section~\ref{sec-alg} with integer masses, make every draw with the alias method from one random integer of Lemma~\ref{lem-coins} with $c=\lceil\log_2(16D)\rceil$, and let a run in which a draw fails return $0$. Then the median of the $J$ outputs is within a factor $1\pm\eps$ of $Z$ with probability at least $1-\delta$, and the scheme makes $O(J\,T\beta^2)$ bit operations, including its coin flips.
\end{theorem}

The theorem multiplies the number of arithmetic operations by the square of the bit length. The cap of $c$ attempts makes the number of coin flips of a run bounded in the worst case. It costs a failure probability of at most $1/16$ per run, and the median of the same number $J$ of runs absorbs it. The corollaries below bound $e$, $p$ and $\beta$ for their programs.

\subsection{Schemes for \texorpdfstring{$\CFG$}{CFG}, \texorpdfstring{$\DNNF$}{DNNF} and \texorpdfstring{$\NFA$}{NFA}}\label{sec-schemes}

Each of the following corollaries is obtained from Theorem~\ref{thm-list} in the same way. We take the program of the input, bound its parameter $s$, and count the cost of a draw. This gives the number of arithmetic operations. We then bound the numbers $e$ and $p$ and the bit length $\beta$ of Section~\ref{sec-bits}, and Theorem~\ref{thm-bits} gives the number of bit operations. Section~\ref{sec-cost} defines both cost models.

\begin{corollary}[$\CFG$]\label{cor-cfg}
There is an FPRAS for $\CFG$ that makes $O(n^4|R|\,\eps^{-2}\log(1/\delta))$ draws, each followed by one run of the Cocke--Younger--Kasami algorithm on a word of length at most $n$. It makes $O(n^7|R|^2\eps^{-2}\log(1/\delta))$ arithmetic operations and $O(n^9|R|^2\,(|R|^2n^2+\log^2(n/\eps))\,\eps^{-2}\log(1/\delta))$ bit operations.
\end{corollary}

\begin{proof}
The program of $G$ at length $n$ has $O(|R|\,n^3)$ pieces and $s=n-1$ (Section~\ref{sec-prelim}), so $K=O(n\,\eps^{-2})$. One run makes at most $K$ draws for each piece, which is $O(n^4|R|\,\eps^{-2})$ draws, and the median argument uses $O(\log(1/\delta))$ runs. This gives the number of draws. A draw itself takes a constant number of operations after the lists are prepared, and combining two words takes $O(n)$ operations. The multiplicity of the drawn word costs $O(|R|\,n^3)$ operations (Section~\ref{sec-prelim}), which dominates. The product of the number of draws and the cost per draw is the number of operations.

For the bit operations, a derivation tree at a gate $(A,i,j)$ is a parse tree with $j-i$ leaves and $j-i-1$ inner nodes, so $e\le2n-1$. A gate has at most one piece for each rule and each split point, so $p\le|R|\,n$. With $L<3^p$ this gives $b=O(n\,(\log(n/\eps)+|R|\,n))$. The letters, references and counters of a run have $O(\log(|R|\,n/\eps))$ bits, so $\beta=O(|R|\,n^2+n\log(n/\eps))$. Theorem~\ref{thm-bits} multiplies the number of operations by $\beta^2=O(n^2(|R|^2n^2+\log^2(n/\eps)))$.
\end{proof}

The running time of the scheme of Meel and de Colnet~\cite{MdC26} on the same program is of order $n^{57}|R|^{14}\eps^{-4}\log(1/\delta)$ (Section~\ref{sec-intro}). Their analysis counts a step on a number as one step, as our count of arithmetic operations does, so this bound compares with our $O(n^7|R|^2\eps^{-2}\log(1/\delta))$. Their paper gives no bound in bit operations (Section~\ref{sec-related-mdc}). The number of operations in Corollary~\ref{cor-cfg} is dominated by the membership tests. Each of the $O(n^4|R|\,\eps^{-2})$ draws of a run parses one word from scratch.

\begin{corollary}[$\DNNF$]\label{cor-dnnf}
There is an FPRAS for $\DNNF$ on smooth circuits in which every $\wedge$ gate has two inputs and no $\vee$ gate is an input of an $\vee$ gate. On a circuit with $n$ variables and $|\varphi|$ wires it makes $O(n\,|\varphi|^2\eps^{-2}\log(1/\delta))$ arithmetic operations and $O(n^3|\varphi|^2\,(|\varphi|^2+\log^2(n/\eps))\,\eps^{-2}\log(1/\delta))$ bit operations.
\end{corollary}

\begin{proof}
Such a circuit is a program with $s\le3n$ (Section~\ref{sec-prelim}), so $K=O(n\,\eps^{-2})$ suffices. One run makes at most $K|\varphi|$ draws. A draw at a gate that comes from an $\wedge$ gate needs no multiplicity, because this gate has one piece. A draw at a gate that comes from an $\vee$ gate needs one evaluation of the circuit, which takes $O(|\varphi|)$ operations. Hence one run takes $O(n\,|\varphi|^2\eps^{-2})$ operations, and the median argument uses $O(\log(1/\delta))$ runs.

For the bit operations, a derivation tree at any gate has at most $n$ input gates, $n-1$ gates from $\wedge$ gates and $2n-1$ gates from $\vee$ gates (Section~\ref{sec-prelim}), so $e\le4n$. A gate that comes from an $\vee$ gate has one piece for each input of the $\vee$ gate, and every other gate has one piece, so $p\le|\varphi|$. This gives $b=O(n\,(\log(n/\eps)+|\varphi|))$, and the letters, references and counters of a run have $O(\log(n|\varphi|/\eps))$ bits. Theorem~\ref{thm-bits} multiplies the number of operations by $\beta^2=O(n^2(|\varphi|^2+\log^2(n/\eps)))$.
\end{proof}

For comparison, the scheme of Meel and de Colnet~\cite{MdC26} takes time $O(n^{15}|P|^{14}\eps^{-4}\log(1/\delta))$ on a program $P$, counted in the same way as our arithmetic operations. The corollary assumes a circuit of a special form. An $\wedge$ gate with more inputs can be replaced by a chain of $\wedge$ gates with two inputs, an $\vee$ gate that is an input of an $\vee$ gate can be merged into that gate, and smoothing takes polynomial time~\cite{Dar01}. The bound is in the size of the circuit after these steps.

\begin{corollary}[$\NFA$]\label{cor-nfa}
There is an FPRAS for the number of words of length $n$ that a nondeterministic finite automaton accepts. For an automaton with $m$ states over the alphabet $\Sigma$, it makes $O(n^2m^3|\Sigma|\,\eps^{-2}\log(1/\delta))$ arithmetic operations and $O(n^4m^3|\Sigma|\,(m^2|\Sigma|^2+\log^2(n/\eps))\,\eps^{-2}\log(1/\delta))$ bit operations.
\end{corollary}

\begin{figure}[t]
\centering
\begin{tikzpicture}[x=1cm,y=1cm]
\node[gate] (q) at (0,0) {$(q,\ell)$\\ words of length $\ell$ that reach $q$};
\node[gate] (pa) at (-3.6,-1.9) {$(p,a,\ell)$};
\node[gate] (pb) at (3.6,-1.9) {$(p',a',\ell)$};
\node[gate] (p) at (-5.6,-3.8) {$(p,\ell-1)$};
\node[gate] (a) at (-1.6,-3.8) {$(a,\ell)$\\ leaf piece $a$};
\draw[flow] (q) -- node[figtext,above left,pos=0.55] {piece for $p\xrightarrow{\,a\,}q$} (pa);
\draw[flow] (q) -- node[figtext,above right,pos=0.55] {piece for $p'\xrightarrow{\,a'\,}q$} (pb);
\node[circle,draw=ink,line width=0.7pt,fill=white,inner sep=1.6pt,font=\small,text=ink] (pair) at (-3.6,-2.9) {$\cdot$};
\draw[ink,line width=0.7pt] (pa) -- (pair);
\draw[flow] (pair) -- (p);
\draw[flow] (pair) -- (a);
\node[figtext,anchor=west,text=ink!75] at (-3.2,-2.85) {one piece, a pair};
\node[figtext,text=ink!75] at (-5.6,-4.55) {positions $1,\dots,\ell-1$};
\node[figtext,text=ink!75] at (-1.6,-4.75) {position $\ell$};
\node[figtext,text=ink!75] at (3.6,-2.65) {built in the same way};
\end{tikzpicture}
\caption{The gates of the program of an automaton at one length $\ell\ge2$. The gate $(q,\ell)$ has one piece for every transition into $q$. The gate $(p,a,\ell)$ has a single piece, which pairs the words of length $\ell-1$ that reach $p$ with the letter $a$ at position $\ell$.}\label{fig-nfa}
\end{figure}
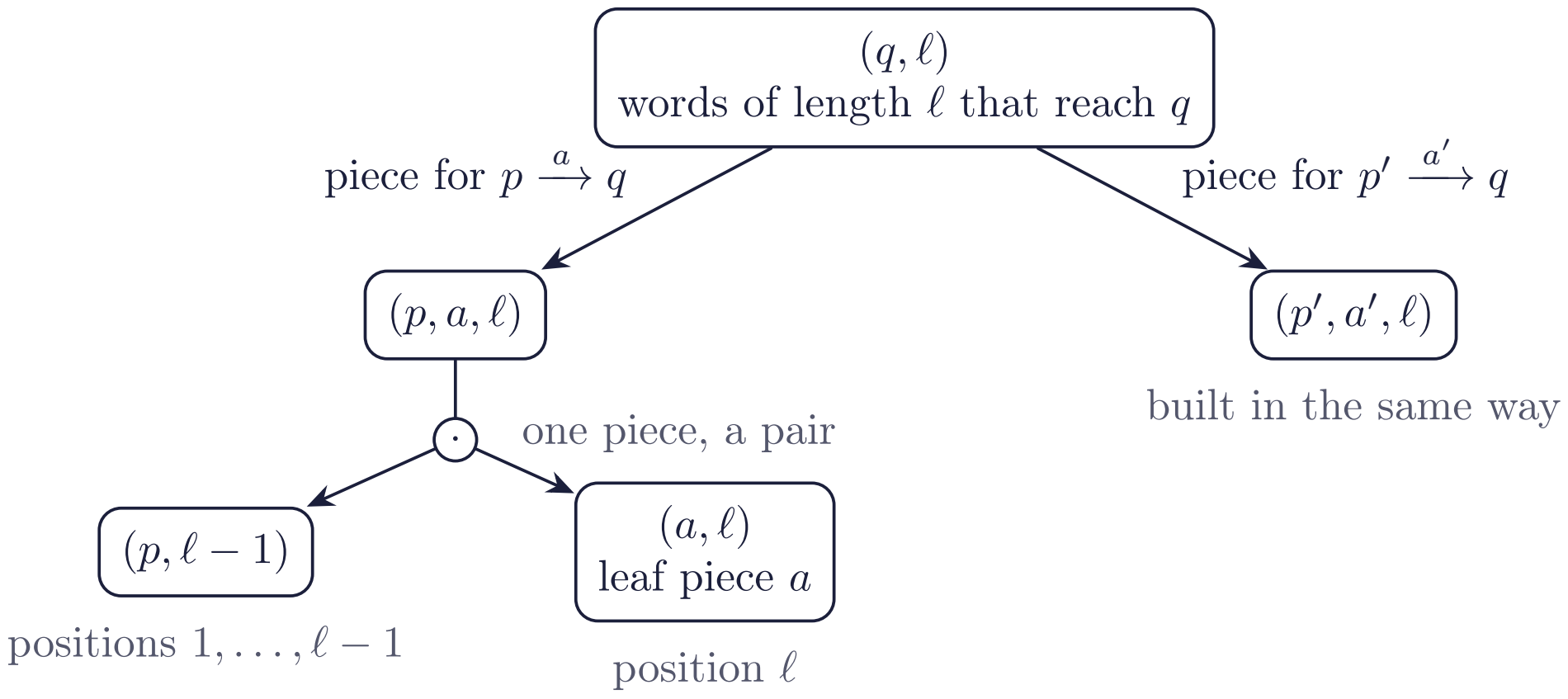

\begin{proof}
We describe the program, then its parameter $s$, then the cost of a run. Figure~\ref{fig-nfa} shows the gates of one length.

\emph{The program.} We say that a word \emph{reaches} a state $q$ if the automaton has a run on this word from an initial state to $q$. The program has the following gates, for $1\le\ell\le n$. We keep only the gates with a nonempty language and the pieces whose gates are kept.
\begin{itemize}
\item For a letter $a$, the gate $(a,\ell)$ has the position $\ell$ and the single leaf piece $a$.
\item For a state $p$ and a letter $a$, the language of the gate $(p,a,\ell)$ consists of the words of length $\ell$ that end with $a$ and whose prefix of length $\ell-1$ reaches $p$. For $\ell\ge2$ this gate has the single piece $((p,\ell-1),(a,\ell))$. For $\ell=1$ and an initial state $p$ it has the single leaf piece $a$.
\item For a state $q$, the language of the gate $(q,\ell)$ consists of the words of length $\ell$ that reach $q$. Its pieces are the gates $(p,a,\ell)$ such that the automaton has a transition from $p$ to $q$ on $a$.
\item The root has one piece for every accepting state $q$, namely the gate $(q,n)$.
\end{itemize}
The language of the root is the set of accepted words of length $n$.

\emph{The parameter.} A derivation tree at the root contains the root, one gate $(q,\ell)$ for every $\ell$ and one gate $(p,a,\ell)$ for every $\ell$, and its other gates have leaf pieces. The sampled gates are the root, the $n$ gates $(q,\ell)$ and the $n-1$ gates $(p,a,\ell)$ with $\ell\ge2$. The gate $(p,a,1)$ has a leaf piece and is not sampled. Hence $s\le2n$, and $K=O(n\,\eps^{-2})$.

\emph{The cost.} Entries store references in place of words. An entry of a gate $(p,a,\ell)$ stores a reference to the entry of $(p,\ell-1)$ that it extends, and an entry of a gate $(q,\ell)$ or of the root stores a reference to the entry that it was drawn from. In this way no word is copied, and a draw takes a constant number of operations after the lists are prepared (Section~\ref{sec-cost}). With every entry we store the set of states that its word reaches. An entry shares this set with the entry that it was drawn from. For an entry of a gate $(p,a,\ell)$ the set is computed from the set of the entry that it extends, with $O(m^2)$ operations, and there are $O(Knm|\Sigma|)$ such entries. The multiplicity of a word at a gate $(q,\ell)$ is the number of states $p$ in the stored set of its prefix that have a transition to $q$ on its last letter. It takes $O(m)$ operations for each of the $O(Knm^2|\Sigma|)$ draws at these gates. The multiplicity of a word at the root is the number of accepting states in its stored set. Both main terms are $O(Knm^3|\Sigma|)$, which is $O(n^2m^3|\Sigma|\,\eps^{-2})$ for one run.

\emph{The bit operations.} A derivation tree at the root has $3n$ gates, namely the root, $n$ gates $(q,\ell)$, $n$ gates $(p,a,\ell)$ and $n-1$ gates $(a,\ell)$, and a derivation tree at another gate has fewer. Hence $e\le3n$. A gate $(q,\ell)$ has at most one piece for each transition into $q$, and the root has at most $m$ pieces. The largest number of pieces of a gate is therefore at most $m|\Sigma|$, which plays the role of $p$ in Section~\ref{sec-bits}. This gives $b=O(n\,(\log(n/\eps)+m|\Sigma|))$, and the letters, references and counters of a run have $O(\log(nm|\Sigma|/\eps))$ bits. Theorem~\ref{thm-bits} multiplies the number of operations by $\beta^2=O(n^2(m^2|\Sigma|^2+\log^2(n/\eps)))$.
\end{proof}

For a fixed alphabet, the bound of Corollary~\ref{cor-nfa} is the bound $O(n^2m^3\log(nm)\,\eps^{-2}\log(1/\delta))$ of Meel and de Colnet~\cite{MdC25} without the factor $\log(nm)$. Section~\ref{sec-related} lists the earlier bounds for $\NFA$.

\subsection{Sampling and Exactness}\label{sec-sampling}

\paragraph{Sampling.} Algorithm~\ref{alg-list} also gives an almost uniform sampler. After a run, draw one word from the list of the root.

\begin{theorem}\label{thm-sampler}
Let $y\in L_{\rt}$. The word that is drawn from $\Lambda_{\rt}$ after a run of Algorithm~\ref{alg-list} equals $y$ with probability at least $(1+1/K)^{-s}/Z$. Consequently the distribution of the drawn word is within total variation distance $s/K$ of the uniform distribution on $L_{\rt}$.
\end{theorem}

Section~\ref{sec-proofs} proves the theorem. It follows that $K=\lceil s/\rho\rceil$ draws per piece suffice for a sample within total variation distance $\rho$ of uniform. The sampler of Meel and de Colnet~\cite{MdC26} has a guarantee of a different form. It can fail, and when it does not fail it returns every word with a probability within a factor $1\pm\eps$ of uniform. Our sampler never fails and bounds every probability from below. This gives closeness in total variation distance, and it gives no upper bound on the probability of a single word.

\paragraph{Exactness.} On some inputs the estimator makes no error at all.

\begin{proposition}\label{prop-exact}
Suppose that all words of a piece have the same multiplicity, that is, for every gate $g$ and every piece $\pi$ of $g$ there is a number $m_\pi$ with $\mult_g(x)=m_\pi$ for all words $x$ in the language of $\pi$. Then $\Zh=Z$ with probability $1$, for every $K\ge1$.
\end{proposition}

\begin{proof}
We show $|\Lambda_g|=n_g$ for every gate $g$ by induction, children first. A leaf piece $\pi$ adds the mass $1/m_\pi$. Another piece $\pi$ adds $K$ entries of mass $W_\pi/(K\,m_\pi)$ each, which is $W_\pi/m_\pi$ in total, and by induction $W_\pi=n_\pi$. Hence
\[
  |\Lambda_g|=\sum_\pi\frac{n_\pi}{m_\pi}=\sum_\pi\ \sum_{x\in L(\pi)}\frac{1}{\mult_g(x)},
\]
where the sums are over all pieces $\pi$ of $g$ and $L(\pi)$ is the language of $\pi$. A word $x\in L_g$ occurs in the double sum once for each of the $\mult_g(x)$ pieces that contain it, so the double sum equals $n_g$.
\end{proof}

The proposition covers unambiguous grammars and deterministic circuits, in which no word lies in two pieces of a gate and every multiplicity is $1$. It also covers some ambiguous inputs. For the grammar $S\to SS$, $S\to\w{a}$, $S\to\w{b}$ of all words, every word of length $\ell$ lies in all $\ell-1$ pieces of a gate of length $\ell$, and the estimate is exact although every word has many parse trees.

\subsection{Weights and Fewer Draws}\label{sec-ext}

Theorem~\ref{thm-list} holds for two variants of Algorithm~\ref{alg-list}. Section~\ref{sec-extproofs} states what changes in the proof.

\paragraph{Weights.} Let every position $v$ carry a positive rational weight $\omega_v(a)$ for every letter $a$. The \emph{weight} of a word $x$ over a set $V$ of positions is $\omega(x)=\prod_{v\in V}\omega_v(x_v)$, where $x_v$ is the letter of $x$ at the position $v$. The weighted count is $Z_\omega=\sum_{x\in L_{\rt}}\omega(x)$. The \emph{weighted list estimator} is Algorithm~\ref{alg-list} with one change. In line~\ref{line-leaf}, the entry of a leaf piece with the word $x$ gets the mass $\omega(x)/\mult_g(x)$.

\begin{proposition}\label{prop-weights}
The output $\Zh$ of the weighted list estimator satisfies $\E[\Zh]=Z_\omega$ and $\E[\Zh^2]\le(1+1/K)^{s}Z_\omega^2$.
\end{proposition}

This covers weighted model counting for DNNF circuits, and it covers the probability that a random word belongs to the language of a grammar when the letters of the word are drawn independently. Weights that are $0$ can be removed in advance. Delete every leaf piece whose word has weight $0$, and then delete every piece and every gate whose language has become empty. The words that remain in the language of the root are the words of positive weight, so $Z_\omega$ does not change.

\paragraph{Fewer draws.} A piece with few words needs fewer draws than a piece with many. Let every piece $\pi$ of a gate $g$ that is not a leaf piece make $K_\pi$ draws in place of $K$, and let its entries get the mass $W_\pi/(K_\pi\mult_g(x))$.

\begin{proposition}\label{prop-draws}
Let $K\ge1$, and suppose that every $K_\pi$ is an integer with $K_\pi\ge1$ and $K_\pi\ge K\,n_\pi/n_g$. Then the output $\Zh$ of this variant satisfies $\E[\Zh]=Z$ and $\E[\Zh^2]\le(1+1/K)^{s}Z^2$.
\end{proposition}

With $K_\pi=\lceil K\,n_\pi/n_g\rceil$ a gate $g$ makes at most $K\sum_\pi n_\pi/n_g$ draws plus one draw per piece. The sum $\sum_\pi n_\pi/n_g$ is the average multiplicity of the words of $g$, and it can be far below the number of pieces. The ratios $n_\pi/n_g$ are not known in advance. Our implementation estimates them from a first run, which we call a pilot run. Proposition~\ref{prop-draws} needs the inequality for the exact ratios, so it does not cover an allocation from estimated ratios, and we have no bound for it.

\section{Analysis of the List Estimator}\label{sec-analysis}

This section proves Theorem~\ref{thm-list}, and then Theorem~\ref{thm-sampler} and Propositions~\ref{prop-weights} and~\ref{prop-draws}. The proof of Theorem~\ref{thm-list} goes through the following lemmas.
\begin{itemize}
\item Lemma~\ref{lem-unbiased} proves the invariant of Section~\ref{sec-overview}. Every word of a gate has expected total mass $1$ in the list of the gate. This gives $\E[\Zh]=Z$.
\item Lemma~\ref{lem-plant} writes the second moment $\E[\Zh^2]$ as an average of first moments. Each of them is the expected output of an experiment in which one word is put into the lists along one of its derivation trees.
\item Lemma~\ref{lem-first} shows that every word that is put into a list raises the expected output by at most the factor $1+1/K$. A derivation tree has at most $s$ sampled gates, which gives the factor $(1+1/K)^s$.
\end{itemize}
We follow each lemma on the worked example. Table~\ref{tab-notation} collects the notation.

\begin{table}[!ht]
\centering\small
\begin{tabular}{@{}lll@{}}
\toprule
Symbol & Meaning & Defined in \\
\midrule
$V_g$, $L_g$, $n_g$ & positions, language and number of words of a gate $g$ & Section~\ref{sec-prelim} \\
$n_\pi$ & number of words in the language of a piece $\pi$ & Section~\ref{sec-prelim} \\
$Z$ & the number $n_{\rt}$ that is estimated & Section~\ref{sec-prelim} \\
$\mult_g(x)$ & number of pieces of $g$ whose language contains $x$ & Section~\ref{sec-prelim} \\
$s$ & largest number of sampled gates on a derivation tree at the root & Section~\ref{sec-prelim} \\
$K$ & number of draws per piece & Section~\ref{sec-alg} \\
$\Lambda_g$, $\Lambda_g\{x\}$, $|\Lambda_g|$ & list of $g$, total mass of $x$ in it, total mass of the list & Section~\ref{sec-alg} \\
$W_\pi$ & product of the total masses of the lists of the gates of $\pi$ & Algorithm~\ref{alg-list} \\
$\Zh$ & the output $|\Lambda_{\rt}|$ & Algorithm~\ref{alg-list} \\
$D(g)$ & gates that can be reached from $g$, including $g$ & Section~\ref{sec-analysis} \\
$\pi\ni y$ & the language of the piece $\pi$ contains the word $y$ & Section~\ref{sec-analysis} \\
$\Phi_x(\tau)$ & flow of a derivation tree $\tau$ of a word $x$ & Section~\ref{sec-planting} \\
$\E_{x,\tau}$, $\E_T$ & expectation in a planted experiment & Sections~\ref{sec-planting}, \ref{sec-first} \\
$M_g\{y\}$, $B_g\{y\}$ & expected mass of $y$ under plants, and its bound from~\eqref{eq-rec} & Section~\ref{sec-first} \\
$|M_g|$, $|B_g|$ & the sums of $M_g\{y\}$ and of $B_g\{y\}$ over $y\in L_g$ & Section~\ref{sec-first} \\
$L'_g$, $n'_g$, $\mult'_g$ & the same as $L_g$, $n_g$, $\mult_g$ in the program through a gate & Section~\ref{sec-first} \\
\bottomrule
\end{tabular}
\caption{The notation of Sections~\ref{sec-prelim} to~\ref{sec-analysis}.}\label{tab-notation}
\end{table}

We fix a program and the parameter $K$. For a gate $g$ and a word $y$ over $V_g$, we write $\pi\ni y$ to say that $\pi$ is a piece of $g$ whose language contains $y$. For a word $y$ over $V_g$ and a gate $c$ with $V_c\subseteq V_g$, we abbreviate $y|_{V_c}$ to $y_c$. A product over $c\in\pi$ runs over the gates of the piece $\pi$, and it is $1$ if $\pi$ is a leaf piece.

\paragraph{Independence.} For a gate $g$, let $D(g)$ be the set of gates that can be reached from $g$ by going to children, including $g$ itself. The list $\Lambda_g$ is computed from the draws that are made at the gates of $D(g)$. Every gate of $D(g)$ has its positions inside $V_g$, and sets of positions are nonempty. If $V_{g_1}$ and $V_{g_2}$ are disjoint, then $D(g_1)$ and $D(g_2)$ are therefore disjoint, and the lists $\Lambda_{g_1}$ and $\Lambda_{g_2}$ are independent. In particular the lists of the two gates of a pair are independent. The order of the entries of a list plays no role. A draw depends on a list only through the masses of its words.

\subsection{Unbiasedness}

\begin{lemma}\label{lem-unbiased}
For every gate $g$ and every word $x\in L_g$ we have $\E[\Lambda_g\{x\}]=1$. In particular $\E[\Zh]=Z$.
\end{lemma}

\begin{proof}
The proof is by induction, children first. Fix $g$ and $x\in L_g$. Exactly $\mult_g(x)$ pieces of $g$ have $x$ in their language, and only these pieces can add entries with the word $x$. We show that each of them adds the mass $1/\mult_g(x)$ in expectation.

A leaf piece with the word $x$ adds exactly $1/\mult_g(x)$. Let $\pi=(c_1,c_2)$ be a pair whose language contains $x$, and condition on the lists of $c_1$ and $c_2$. One draw for $\pi$ returns $x$ if the draw from $\Lambda_{c_1}$ returns $x_{c_1}$ and the draw from $\Lambda_{c_2}$ returns $x_{c_2}$, which has probability
\[
  \frac{\Lambda_{c_1}\{x_{c_1}\}}{|\Lambda_{c_1}|}\cdot\frac{\Lambda_{c_2}\{x_{c_2}\}}{|\Lambda_{c_2}|}=\frac{\Lambda_{c_1}\{x_{c_1}\}\,\Lambda_{c_2}\{x_{c_2}\}}{W_\pi} .
\]
The draw then adds the mass $W_\pi/(K\mult_g(x))$. The factor $W_\pi$ cancels, so the $K$ draws for $\pi$ add $\Lambda_{c_1}\{x_{c_1}\}\,\Lambda_{c_2}\{x_{c_2}\}/\mult_g(x)$ in conditional expectation. The two lists are independent, and by induction each of the two masses has expectation $1$. The expectation is therefore $1/\mult_g(x)$. For a piece that is a single gate the same computation applies with one factor.

Summing over the $\mult_g(x)$ pieces gives $\E[\Lambda_g\{x\}]=1$. Every word in the list of the root belongs to $L_{\rt}$, so $\Zh=\sum_{x\in L_{\rt}}\Lambda_{\rt}\{x\}$ and $\E[\Zh]=n_{\rt}=Z$.
\end{proof}

\subsection{The Planting Identity}\label{sec-planting}

The square $\Zh^2$ is the sum, over the words $x$ of the root, of $\Lambda_{\rt}\{x\}\cdot\Zh$. We therefore fix a word $x$ and study the output in the runs in which $x$ enters the list of the root, weighted by its mass. A word $x$ enters the list of the root because the algorithm drew it there for some piece. For this, it had to draw the parts of $x$ at the gates of that piece, and so on down a derivation tree of $x$. If we condition on these draws, we obtain an experiment in which they are fixed and all other draws are made as before. We now define this experiment.

Let $x\in L_{\rt}$ and let $\tau$ be a derivation tree of $x$ at the root. For a gate $g$ of $\tau$, let $\pi_g$ be the piece that $\tau$ chooses at $g$. The \emph{flow} of $\tau$ is
\[
  \Phi_x(\tau)=\prod_{g\in\tau}\frac{1}{\mult_g(x_g)} ,
\]
where the product is over the gates of $\tau$. The flow is the probability that $\tau$ is obtained by the following random process. Start at the root, choose a piece uniformly at random among the pieces whose language contains the current word, and continue in the same way at the gates of the chosen piece. Hence the flows of the derivation trees of $x$ add up to $1$.

The \emph{planted experiment} for $(x,\tau)$ is Algorithm~\ref{alg-list} with one change. At every sampled gate $g$ of $\tau$, the first of the $K$ draws for the piece $\pi_g$ is not made. The word $x_g$ is used in its place, and its entry gets the usual mass $W_{\pi_g}/(K\mult_g(x_g))$. We say that $x_g$ is \emph{planted} at $g$. We write $\E_{x,\tau}$ for expectations in this experiment.

\begin{lemma}[Planting]\label{lem-plant}
\[
  \E[\Zh^2]=\sum_{x\in L_{\rt}}\ \sum_{\tau}\Phi_x(\tau)\ \E_{x,\tau}[\Zh],
\]
where the inner sum is over the derivation trees $\tau$ of $x$ at the root.
\end{lemma}

\begin{figure}[t]
\centering
\begin{tikzpicture}[x=1cm,y=1cm]
\newcommand{\plantcard}[7]{%
  \begin{scope}[shift={(#1,0)}]
    \node[panel,minimum width=3.85cm,minimum height=5.1cm,anchor=south west] at (0,0) {};
    \node[figtext,anchor=west] at (0.15,4.62) {#2};
    \node[figtext,anchor=east] at (3.7,4.62) {flow $#3$};
    \draw[ink!25,line width=0.5pt] (0.15,4.32) -- (3.7,4.32);
    \node[figtext,anchor=west,text=cBlue!75!ink] at (0.15,3.9) {draws for $\pi_1$};
    \node[figtext,anchor=west,text=cRose!75!ink] at (0.15,2.5) {draws for $\pi_2$};
    \ifnum#4=1
      \node[chipPlant] at (0.65,3.3) {$\w{#5}$};
      \node[chipA] at (1.65,3.3) {?};
      \node[figtext] at (2.35,3.3) {$\cdots$};
      \node[chipA] at (3.05,3.3) {?};
      \node[chipB] at (0.65,1.9) {?};
      \node[chipB] at (1.65,1.9) {?};
      \node[figtext] at (2.35,1.9) {$\cdots$};
      \node[chipB] at (3.05,1.9) {?};
    \else
      \node[chipA] at (0.65,3.3) {?};
      \node[chipA] at (1.65,3.3) {?};
      \node[figtext] at (2.35,3.3) {$\cdots$};
      \node[chipA] at (3.05,3.3) {?};
      \node[chipPlant] at (0.65,1.9) {$\w{#5}$};
      \node[chipB] at (1.65,1.9) {?};
      \node[figtext] at (2.35,1.9) {$\cdots$};
      \node[chipB] at (3.05,1.9) {?};
    \fi
    \draw[ink!25,line width=0.5pt] (0.15,1.4) -- (3.7,1.4);
    \node[figtext,anchor=west] at (0.15,1.05) {planted mass $#6$};
    \node[figtext,anchor=west] at (0.15,0.45) {$\E_{x,\tau}[\Zh]=#7$};
  \end{scope}}
\plantcard{0}{$x=\w{aa}$, $\tau_1$}{1/2}{1}{aa}{1/K}{3-\frac{1}{2K}}
\plantcard{4.17}{$x=\w{aa}$, $\tau_2$}{1/2}{2}{aa}{1/K}{3-\frac{1}{2K}}
\plantcard{8.34}{$x=\w{ab}$}{1}{1}{ab}{2/K}{3+\frac{1}{2K}}
\plantcard{12.51}{$x=\w{ba}$}{1}{2}{ba}{2/K}{3+\frac{1}{2K}}
\node[chipOut,minimum width=16.36cm,minimum height=1.25cm,anchor=north west] at (0,-0.3)
  {$\displaystyle\E[\Zh^2]\;=\;\frac12\Bigl(3-\frac{1}{2K}\Bigr)+\frac12\Bigl(3-\frac{1}{2K}\Bigr)+\Bigl(3+\frac{1}{2K}\Bigr)+\Bigl(3+\frac{1}{2K}\Bigr)\;=\;9+\frac{1}{2K}$};
\end{tikzpicture}
\caption{The planting identity (Lemma~\ref{lem-plant}) on the worked example. Each card is one planted experiment. The first draw of one piece is replaced by the planted word (lemon), and the draws marked with a question mark are made as in Algorithm~\ref{alg-list}. The word $\w{aa}$ has two derivation trees with flow $1/2$ each, and $\w{ab}$ and $\w{ba}$ have one each. The flows times the expected outputs add up to the second moment $9+\frac{1}{2K}$ of Example~\ref{ex-run}.}\label{fig-plant}
\end{figure}
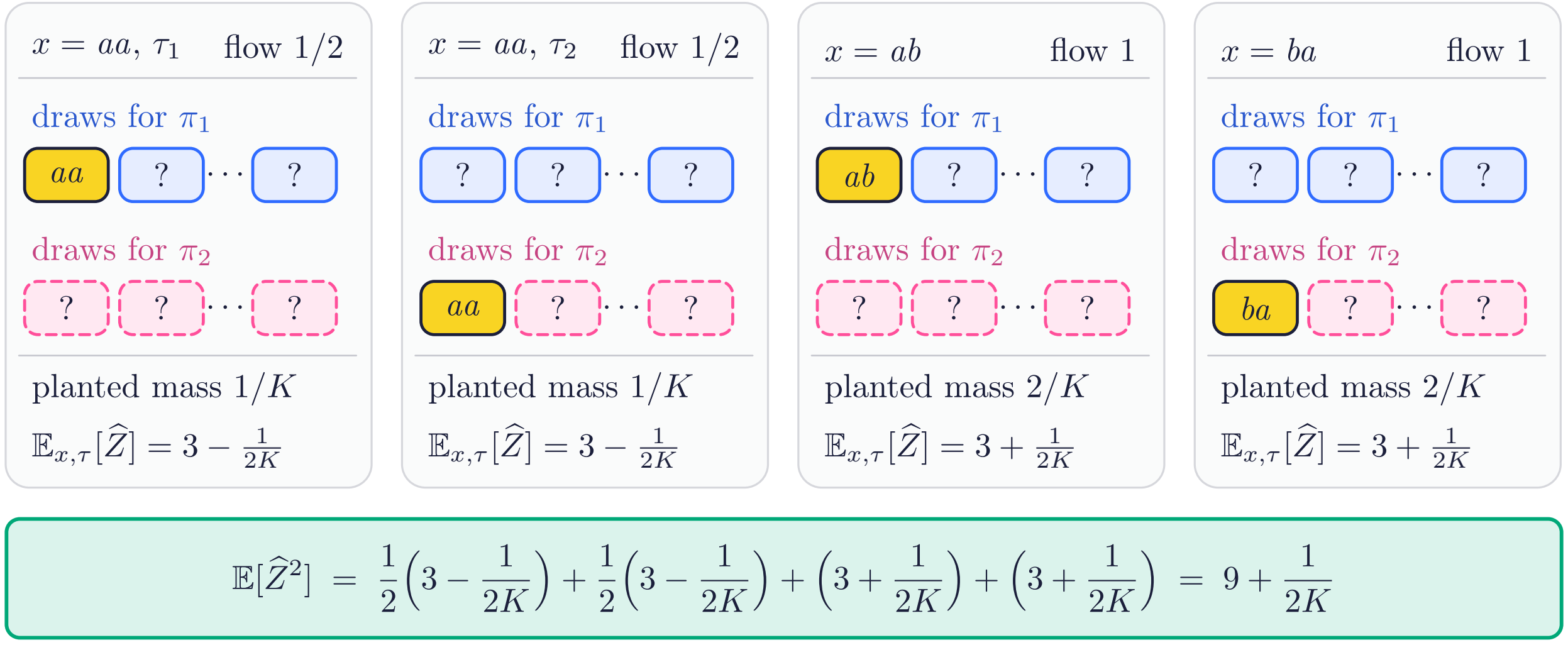

The lemma turns the second moment into a weighted sum of first moments. The weights $\Phi_x(\tau)$ add up to $1$ for every $x$, so the right-hand side is a sum over the $Z$ words of the root of an average of expected outputs. If planting did not change the expected output, the right-hand side would be $Z\cdot Z$. The excess of $\E[\Zh^2]$ over $Z^2$ thus comes from the planted words only. Figure~\ref{fig-plant} shows the lemma on the worked example.

\begin{proof}
The proof plants one gate at a time. We first state the step for one gate.

\emph{One gate.} Consider Algorithm~\ref{alg-list}, possibly with words already planted at some gates. Let $g$ be a gate without a planted word and let $u\in L_g$. Let $\Xi\ge0$ be a random variable that depends on the draws made at $g$ only through the list $\Lambda_g$. We claim that
\begin{equation}\label{eq-plant}
  \E\bigl[\Lambda_g\{u\}\,\Xi\bigr]=\sum_{\pi\ni u}\frac{1}{\mult_g(u)}\ \E^{+\pi}\Bigl[\,\prod_{c\in\pi}\Lambda_{c}\{u_c\}\cdot\Xi\Bigr],
\end{equation}
where $\E^{+\pi}$ is the expectation in the experiment in which, in addition, $u$ is planted at $g$ for the piece $\pi$. For a leaf piece nothing is planted. The identity says that the mass of $u$ at $g$ can be traded for the masses of the parts of $u$ at the gates of a piece, if in exchange $u$ is planted at $g$.

To see~\eqref{eq-plant}, write $\Lambda_g\{u\}$ as the sum of the contributions of the pieces $\pi\ni u$. A leaf piece with the word $u$ contributes the constant $1/\mult_g(u)$, which is its term in~\eqref{eq-plant}. For another piece $\pi$, let $y_1,\dots,y_K$ be the words that its $K$ draws return. Its contribution is
\[
  \sum_{j=1}^{K}\ind{y_j=u}\,\frac{W_\pi}{K\mult_g(u)} .
\]
Condition on the lists of the children of $g$ and on the random choices of all draws other than the $K$ draws for $\pi$ at $g$. Then the words $y_1,\dots,y_K$ are independent and identically distributed, and $\Xi$ does not change when they are permuted, because the list $\Lambda_g$ does not. Hence all $K$ terms of the sum have the same expectation when multiplied by $\Xi$, and
\[
  \E\Bigl[\sum_{j=1}^{K}\ind{y_j=u}\frac{W_\pi}{K\mult_g(u)}\,\Xi\Bigr]=\E\Bigl[\ind{y_1=u}\,\frac{W_\pi}{\mult_g(u)}\,\Xi\Bigr].
\]
Under the same conditioning the event $y_1=u$ has probability $\prod_{c\in\pi}\Lambda_{c}\{u_c\}/W_\pi$, as in the proof of Lemma~\ref{lem-unbiased}. Given this event, the remaining draws are made as in the experiment with $u$ planted at $g$ for $\pi$. The factor $W_\pi$ cancels, which gives the term of $\pi$ in~\eqref{eq-plant}.

\emph{A derivation tree, gate by gate.} We have $\E[\Zh^2]=\sum_{x\in L_{\rt}}\E[\Lambda_{\rt}\{x\}\,\Zh]$, and we fix $x$. We apply~\eqref{eq-plant} along a derivation tree of $x$ that is built from the root, one gate at a time. A \emph{partial derivation tree} $\gamma$ of $x$ starts with the root as its only \emph{open} gate. To \emph{resolve} an open gate $g$ is to choose a piece of $g$ whose language contains $x_g$. The gate $g$ is then no longer open, and the gates of the chosen piece become open. The open gates have pairwise disjoint sets of positions, because the two gates of a pair have disjoint sets of positions. Let $\Phi_x(\gamma)$ be the product of the numbers $1/\mult_g(x_g)$ over the resolved gates $g$. Let $\E_\gamma$ be the expectation in the experiment in which $x_g$ is planted at every resolved gate $g$ for its chosen piece, where nothing is planted for a leaf piece. Let
\[
  R(\gamma)=\Phi_x(\gamma)\ \E_\gamma\Bigl[\ \prod_{d\text{ open}}\Lambda_d\{x_d\}\cdot\Zh\Bigr] .
\]
If only the root is open, then $R(\gamma)=\E[\Lambda_{\rt}\{x\}\,\Zh]$.

Let $g$ be an open gate of $\gamma$. We apply~\eqref{eq-plant} to $g$ and $u=x_g$, and we take for $\Xi$ the output $\Zh$ times the factors $\Lambda_d\{x_d\}$ of the other open gates $d$. Both conditions of~\eqref{eq-plant} hold. First, the gate $g$ has no planted word. Words are planted at resolved gates only, and the gates of a derivation tree are distinct. Second, $\Xi$ depends on the draws at $g$ only through $\Lambda_g$. The lists of the other open gates do not depend on the draws at $g$ at all, since their sets of positions are disjoint from $V_g$, and the output $\Zh$ depends on these draws only through $\Lambda_g$. The identity~\eqref{eq-plant} then reads
\[
  R(\gamma)=\sum_{\pi\ni x_g}R(\gamma+\pi),
\]
where $\gamma+\pi$ is $\gamma$ with $g$ resolved by the piece $\pi$.

We start with the tree in which only the root is open, and we apply this identity as long as some gate is open, always to the open gate that Algorithm~\ref{alg-list} processes last. The identity holds for every open gate, so any fixed rule for choosing the gate would do. A fixed rule makes the sequence of resolved gates a function of the pieces chosen so far, so that every derivation tree of $x$ arises from exactly one sequence of choices. A tree without open gates is a derivation tree $\tau$ of $x$, and every derivation tree of $x$ is reached exactly once. For such a tree the product over the open gates is empty, so $R(\tau)=\Phi_x(\tau)\,\E_{x,\tau}[\Zh]$. Hence $\E[\Lambda_{\rt}\{x\}\,\Zh]=\sum_\tau\Phi_x(\tau)\,\E_{x,\tau}[\Zh]$, and the sum over $x$ is the lemma.
\end{proof}

\paragraph{The worked example.} The word $\w{aa}$ has two derivation trees, $\tau_1$ through $\pi_1$ and $\tau_2$ through $\pi_2$. Since $\mult_{\rt}(\w{aa})=2$ and all other multiplicities are $1$, both trees have flow $1/2$. The words $\w{ab}$ and $\w{ba}$ have one derivation tree each, with flow $1$. The planted experiment for $(\w{aa},\tau_1)$ replaces the first draw for $\pi_1$ by $\w{aa}$, which gives the entry $(\w{aa},1/K)$. Each of the other $2K-1$ draws adds the mass $1/K$ or $2/K$ with probability $1/2$ each, which is $\frac{3}{2K}$ in expectation. Hence
\[
  \E_{\w{aa},\tau_1}[\Zh]=\frac1K+(2K-1)\,\frac{3}{2K}=3-\frac{1}{2K},
\]
and the same holds for $\tau_2$. The planted experiment for $\w{ab}$ replaces the first draw for $\pi_1$ by $\w{ab}$, with the mass $2/K$. Its expected output is $\frac2K+(2K-1)\frac{3}{2K}=3+\frac{1}{2K}$, and likewise for $\w{ba}$. The right-hand side of Lemma~\ref{lem-plant} is therefore
\[
  \Bigl(\frac12+\frac12\Bigr)\Bigl(3-\frac{1}{2K}\Bigr)+2\,\Bigl(3+\frac{1}{2K}\Bigr)=9+\frac{1}{2K},
\]
which is the value of $\E[\Zh^2]$ from Example~\ref{ex-run}. Planting the shared word $\w{aa}$ lowers the expected output, and planting a word of one piece raises it. No planted experiment has an expected output above $3+\frac{1}{2K}$. The next lemma gives the bound $3\,(1+1/K)$ for this program.

\subsection{The First Moment of a Planted Experiment}\label{sec-first}

It remains to bound the expected output of a planted experiment. For the proof it is convenient to allow plants that do not lie on one derivation tree. A \emph{plant} at a gate $g$ is a piece $\pi_g$ of $g$ that is not a leaf piece, together with a word $x_g$ in the language of $\pi_g$. Let $T$ be a set of gates with a plant at each of them. The \emph{planted experiment for $T$} is Algorithm~\ref{alg-list} in which, for every $g\in T$, the first of the $K$ draws for $\pi_g$ is not made, and the word $x_g$ is used in its place with the usual mass. We write $\E_T$ for expectations in this experiment. The planted experiment for $(x,\tau)$ is the case in which $T$ is the set $I(\tau)$ of sampled gates of $\tau$, with the pieces that $\tau$ chooses and the words $x_g$.

\begin{lemma}[First moment]\label{lem-first}
For every set $T$ of gates with plants,
\[
  \E_T[\Zh]\le\Bigl(1+\frac1K\Bigr)^{|T|}Z .
\]
In particular $\E_{x,\tau}[\Zh]\le(1+1/K)^{|I(\tau)|}Z$ for every derivation tree $\tau$ of a word $x\in L_{\rt}$.
\end{lemma}

The lemma says that each plant costs at most a factor $1+1/K$ in the expected output, wherever the plants are. The proof uses the condition that $x_g$ belongs to the language of $\pi_g$ in three places. It gives $\mult_g(x_g)\ge1$, so the planted entry has mass at most $W_{\pi_g}/K$. It keeps every word of a list inside the language of its gate. It also gives $x_g\in L_g$, which the program through a gate below requires of its word.

\paragraph{The case of one plant.} We first explain the factor $1+1/K$ for a single plant, at a gate $t$ with the word $x_t$. The planted entry has the mass $W_{\pi_t}/(K\mult_t(x_t))$, and its expectation is at most $n_t/K$, because $W_{\pi_t}$ has expectation $n_{\pi_t}\le n_t$. This mass can reach the list of the root only inside words that carry $x_t$ on the positions of $t$ and that have a derivation through $t$. Let $n'$ be the number of these words. Each of them can be combined with every word of $L_t$ in place of $x_t$, and the results are distinct words of the root. Hence $n'\cdot n_t\le Z$. The plant therefore adds at most $n'\cdot n_t/K\le Z/K$ to the expected output. The proof makes this precise and treats several plants one at a time. It has two parts. The first part bounds the expected masses by the solution of a recursion, and the second part bounds this solution by counting words.

\paragraph{A recursion for the expected masses.} All expectations in this part are in the planted experiment for $T$. The lists of gates with disjoint sets of positions are still independent, and every word in the list of a gate $g$ belongs to $L_g$, because the planted words do. For a gate $g$ and $y\in L_g$, let $M_g\{y\}=\E_T[\Lambda_g\{y\}]$ be the expected mass of $y$, and let $|M_g|=\sum_{y\in L_g}M_g\{y\}=\E_T|\Lambda_g|$ be the expected total mass.

The mass of $y$ in $\Lambda_g$ has two sources. The first source is the entries that are not planted. They contribute to $M_g\{y\}$ at most what they contribute without a plant at $g$, since a planted piece only loses one draw. By the computation in the proof of Lemma~\ref{lem-unbiased}, this is at most $\frac{1}{\mult_g(y)}\sum_{\pi\ni y}\prod_{c\in\pi}M_c\{y_c\}$. The second source exists only if $g\in T$ and $y=x_g$. It is the planted entry, whose mass is at most $W_{\pi_g}/K$ and so has expectation at most $\frac1K\prod_{c\in\pi_g}|M_c|$. We define numbers $B_g\{y\}$, for all gates $g$ and all $y\in L_g$, by turning these two bounds into a recursion,
\begin{equation}\label{eq-rec}
  B_g\{y\}=\frac{1}{\mult_g(y)}\sum_{\pi\ni y}\ \prod_{c\in\pi}B_c\{y_c\}\ +\ \ind{g\in T}\,\ind{y=x_g}\,\frac1K\prod_{c\in\pi_g}|B_c|,
\end{equation}
where $|B_c|=\sum_{z\in L_c}B_c\{z\}$. By induction, children first, $M_g\{y\}\le B_g\{y\}$. Hence
\[
  \E_T[\Zh]=|M_{\rt}|\le |B_{\rt}| .
\]
The numbers $B_g\{y\}$ are deterministic. They depend on the program and on the plants, and the value $B_g\{y\}$ depends only on the plants at the gates of $D(g)$. We write $B^T$ for $B$ when the set of plants has to be shown. Without plants the recursion gives $B_g\{y\}=1$ for every $y\in L_g$, since $y$ lies in the languages of exactly $\mult_g(y)$ pieces.

\begin{figure}[t]
\centering
\begin{tikzpicture}[x=1cm,y=1cm,
  gone/.style={draw=ink!62,text=ink!72,dashed,dash pattern=on 2.4pt off 1.6pt,line width=0.8pt}]
\node[gate,line width=1pt] (root) at (0,0) {root gate $(S,0,2)$\\ $\{\w{ab}\}$};
\node[pieceA] (p1) at (-3.1,-1.55) {$\pi_1$};
\node[pieceB,gone,fill=white] (p2) at (3.1,-1.55) {$\pi_2$};
\node[gate] (a01) at (-4.9,-3.25) {$(A,0,1)$\\ $\{\w{a}\}$};
\node[gate,fill=tLemon,line width=1.1pt] (b12) at (-1.6,-3.25) {$t=(B,1,2)$\\ $\{\w{b}\}$};
\node[gate,gone] (b01) at (1.6,-3.25) {$(B,0,1)$\\ $\{\w{a},\w{b}\}$};
\node[gate,gone] (a12) at (4.9,-3.25) {$(A,1,2)$\\ $\{\w{a}\}$};
\draw[cBlue,line width=1pt] (root) -- (p1);
\draw[gone] (root) -- (p2);
\draw[flow,draw=cBlue] (p1) -- (a01);
\draw[flow,draw=cBlue] (p1) -- (b12);
\draw[gone,-{Stealth[length=2.2mm,width=1.8mm]}] (p2) -- (b01);
\draw[gone,-{Stealth[length=2.2mm,width=1.8mm]}] (p2) -- (a12);
\node[figtext,anchor=east,text=cBlue!75!ink] at (-3.55,-1.55) {$\{\w{ab}\}$};
\node[figtext,text=ink,anchor=north] at (-1.6,-3.85) {keeps the single word $\w{b}$};
\node[figtext,text=ink!80,anchor=north] at (3.6,-3.85) {no longer reachable from the root};
\end{tikzpicture}
\caption{The program through the gate $t=(B,1,2)$ with the word $\w{b}$, for the program of Figure~\ref{fig-example}. The gate $t$ (lemon) keeps only the word $\w{b}$. The root keeps the piece $\pi_1$ through $t$ and loses the piece $\pi_2$. The grey dashed part is no longer reachable from the root.}\label{fig-through}
\end{figure}
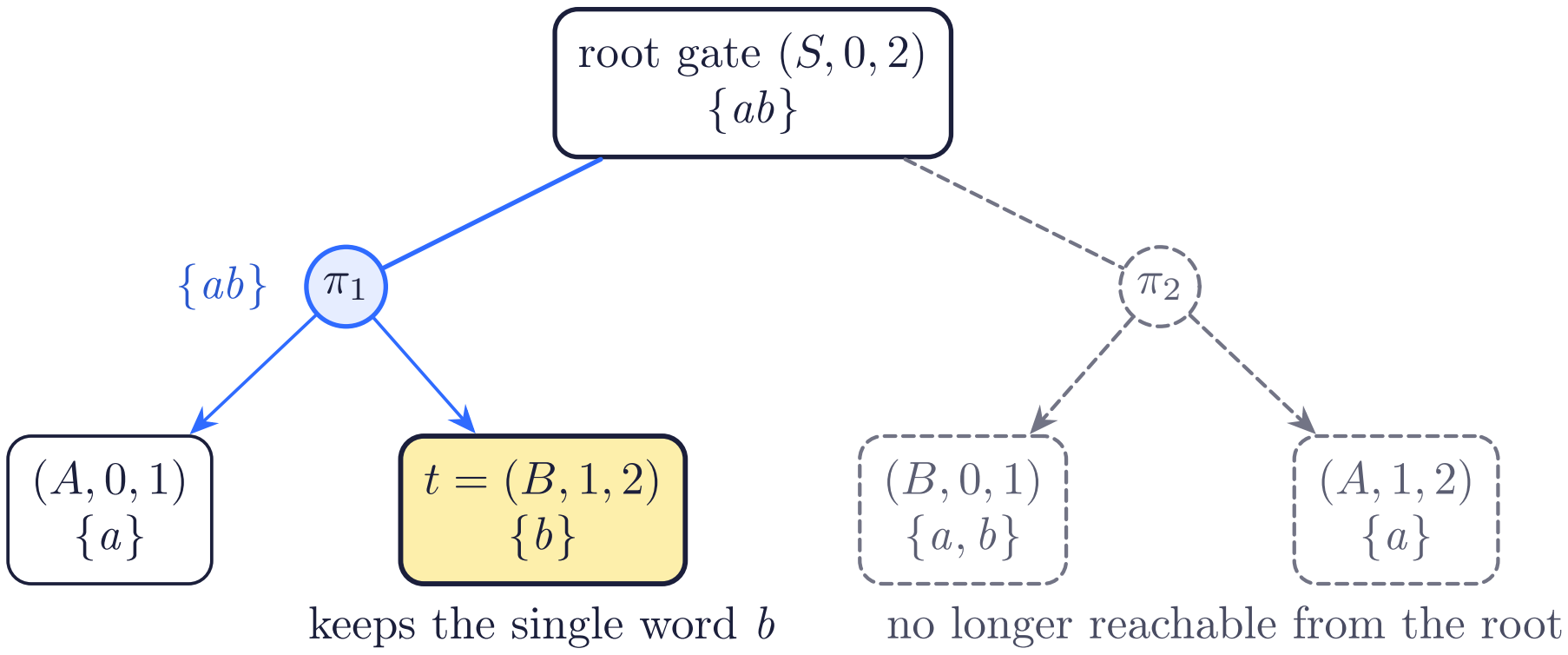

\paragraph{The program through a gate.} The counting part compares the given program with a smaller one, which contains only the derivations that pass through one gate with one fixed word. Let $t$ be a gate and let $x\in L_t$. The \emph{program through $t$ with the word $x$} is obtained from the given program as follows.
\begin{itemize}
\item The gate $t$ gets the single leaf piece $x$.
\item Every other gate $g$ with $t\in D(g)$ keeps exactly those of its pieces that contain a gate $c$ with $t\in D(c)$.
\item All other gates are unchanged.
\end{itemize}
We write $L'_g$, $n'_g$, $\mult'_g$ and $D'(g)$ for the languages, their sizes, the multiplicities and the sets of reachable gates of this program. Figure~\ref{fig-through} shows it for the worked example, with $t=(B,1,2)$ and $x=\w{b}$. The gate $t$ keeps only the word $\w{b}$. The root keeps the piece $\pi_1$, which contains $t$, and loses $\pi_2$, which leaves $L'_{\rt}=\{\w{ab}\}$.

The program through $t$ has the following properties.
\begin{itemize}
\item[(a)] For every gate $g$ and every $y\in L'_g$ we have $L'_g\subseteq L_g$ and $\mult'_g(y)\le\mult_g(y)$, because pieces are only removed and languages only shrink. A gate $g$ with $t\notin D(g)$ is unchanged, together with all gates of $D(g)$.
\item[(b)] A piece that is a pair has at most one gate $c$ with $t\in D(c)$, since the sets $D(c_1)$ and $D(c_2)$ of its two gates are disjoint. If $t\in D(g)$, then every gate $d\in D'(g)$ satisfies $t\in D(d)$, or its set of positions is disjoint from $V_t$. In particular $D'(g)$ contains no gate of $D(t)$ other than $t$, because such a gate has its positions inside $V_t$ and does not reach $t$.
\item[(c)] If $t\in D(g)$, then $n'_g\cdot n_t\le n_g$.
\end{itemize}
Property (c) is the injection lemma of Meel and de Colnet~\cite{MdC26}, for one gate. We include its proof. Every word $y\in L'_g$ agrees with $x$ on $V_t$, and it has a derivation tree at $g$ in the given program that contains $t$ and derives $x$ there. Take any word $z\in L_t$, and replace the subtree at $t$ by a derivation tree of $z$. This gives a derivation tree of the word that equals $z$ on $V_t$ and $y$ elsewhere, so this word belongs to $L_g$. The map from the pair $(y,z)$ to this word is injective, because $z$ and $y$ can be read off from it. The $n'_g\cdot n_t$ pairs thus give distinct words of $L_g$. In the example, property (c) for the root reads $n'_{\rt}\cdot n_t=1\cdot2\le3=n_{\rt}$, and the injection maps the pairs $(\w{ab},\w{a})$ and $(\w{ab},\w{b})$ to the words $\w{aa}$ and $\w{ab}$.

\paragraph{Counting.} We show that
\begin{equation}\label{eq-claim}
  |B^T_r|\le\Bigl(1+\frac1K\Bigr)^{|T\cap D(r)|}n_r\qquad\text{for every gate }r .
\end{equation}
For the root this gives $|B^T_{\rt}|\le(1+1/K)^{|T|}Z$, which is the lemma. We prove~\eqref{eq-claim} for all programs and all sets of plants by induction on the number $|T|$ of plants.

If $T$ is empty, then $B_g\{y\}=1$ for every $y\in L_g$, so $|B_r|=n_r$. Otherwise let $t$ be the gate of $T$ that Algorithm~\ref{alg-list} processes last, and let $\Tm=T\sm\{t\}$ be the set of the other plants. No gate of $\Tm$ reaches $t$, that is, $t\notin D(g)$ for every $g\in\Tm$. Hence $t$ is the only gate with a plant among the gates $g$ with $t\in D(g)$. If $t\notin D(r)$, then $B^T_r=B^{\Tm}_r$ and~\eqref{eq-claim} follows from the induction hypothesis. We now assume $t\in D(r)$.

Consider the program through $t$ with the word $x_t$, and let $B'_g\{y\}$ be the solution of the recursion~\eqref{eq-rec} for this program and the set of plants $\Tm$. The plants of $\Tm$ are plants of this program, since the gates of $\Tm$ and the gates that they reach are unchanged by (a). We put $B'_g\{y\}=0$ for $y\notin L'_g$. Let
\[
  \beta=\frac1K\prod_{c\in\pi_t}|B^{\Tm}_c| .
\]
The number $\beta$ bounds the expected mass of the planted entry at $t$.
\begin{claim}
For every gate $g$ and every $y\in L_g$,
\begin{equation}\label{eq-sens}
  B^T_g\{y\}\le B^{\Tm}_g\{y\}+\beta\,B'_g\{y\} .
\end{equation}
\end{claim}
The claim says that the plant at $t$ raises the bound at a gate $g$ by at most $\beta$ times the bound in the program through $t$, in which every word of $g$ carries $x_t$ at $t$.

\emph{Proof of the claim.} The proof is by induction, children first, in three cases.

If $t\notin D(g)$, then $B^T_g=B^{\Tm}_g$, because the value at $g$ depends only on the plants in $D(g)$.

If $g=t$, the gates of the pieces of $t$ do not reach $t$, so the first term of~\eqref{eq-rec} is the same for $T$ and $\Tm$, and it equals $B^{\Tm}_t\{y\}$. The second term is $\ind{y=x_t}\,\beta$. In the program through $t$ the gate $t$ has the single leaf piece $x_t$ and no plant, so $B'_t\{y\}=\ind{y=x_t}$. Hence~\eqref{eq-sens} holds with equality.

Now let $t\in D(g)$ and $g\neq t$. Then $g$ has no plant, and $B^T_g\{y\}$ is the first term of~\eqref{eq-rec}. Let $\pi$ be a piece of $g$ whose language contains $y$. If no gate of $\pi$ reaches $t$, the product for $\pi$ in~\eqref{eq-rec} is the same for $T$ and $\Tm$. Otherwise exactly one gate $c$ of $\pi$ reaches $t$ by (b). The other gate $c'$ of $\pi$, if there is one, does not reach $t$, so $B^T_{c'}=B^{\Tm}_{c'}=B'_{c'}$ by (a). With the induction hypothesis for $c$ this gives
\[
  \prod_{d\in\pi}B^T_d\{y_d\}\le\prod_{d\in\pi}B^{\Tm}_d\{y_d\}+\beta\prod_{d\in\pi}B'_d\{y_d\} .
\]
We sum over the pieces $\pi\ni y$ and divide by $\mult_g(y)$. The first products add up to $\mult_g(y)\,B^{\Tm}_g\{y\}$. The pieces with a gate that reaches $t$ are the pieces of $g$ in the program through $t$, and a product $\prod_{d\in\pi}B'_d\{y_d\}$ is $0$ unless $y$ lies in the language of $\pi$ in that program. The second products therefore add up to $\beta\,\mult'_g(y)\,B'_g\{y\}$ if $y\in L'_g$, and to $0$ otherwise. Since $\mult'_g(y)\le\mult_g(y)$, this gives~\eqref{eq-sens} and proves the claim.

Summing~\eqref{eq-sens} over $y\in L_r$ gives $|B^T_r|\le |B^{\Tm}_r|+\beta\,|B'_r|$. We bound the right-hand side with the induction hypothesis, which we apply three times, each time with the $|T|-1$ plants of $\Tm$.
\begin{itemize}
\item[(i)] $|B^{\Tm}_r|\le(1+1/K)^{|\Tm\cap D(r)|}n_r$.
\item[(ii)] Every gate $c$ of $\pi_t$ satisfies $|B^{\Tm}_c|\le(1+1/K)^{|\Tm\cap D(c)|}n_c$. Moreover $\prod_{c\in\pi_t}n_c=n_{\pi_t}\le n_t$, because the language of $\pi_t$ is contained in $L_t$.
\item[(iii)] $|B'_r|\le(1+1/K)^{|\Tm\cap D'(r)|}n'_r$ in the program through $t$.
\end{itemize}
The sets $D(c)$ for the gates $c$ of $\pi_t$ are disjoint, they are disjoint from $D'(r)$ by (b), and all of these sets are contained in $D(r)$. The exponents of (ii) and (iii) therefore add up to at most $e=|\Tm\cap D(r)|$, and
\begin{align*}
  |B^T_r|&\le |B^{\Tm}_r|+\beta\,|B'_r|&&\text{by~\eqref{eq-sens}}\\
  &\le\Bigl(1+\frac1K\Bigr)^{e}n_r+\frac1K\Bigl(1+\frac1K\Bigr)^{e}n_t\,n'_r&&\text{by (i), (ii) and (iii)}\\
  &\le\Bigl(1+\frac1K\Bigr)^{e}n_r+\frac1K\Bigl(1+\frac1K\Bigr)^{e}n_r&&\text{by property (c)}\\
  &=\Bigl(1+\frac1K\Bigr)^{e+1}n_r .
\end{align*}
Since $t\in T\cap D(r)$, we have $e+1=|T\cap D(r)|$. This proves~\eqref{eq-claim} and Lemma~\ref{lem-first}.

\subsection{Proofs of Theorems~\ref{thm-list} and~\ref{thm-sampler}}\label{sec-proofs}

\begin{proof}[Proof of Theorem~\ref{thm-list}]
The first claim is Lemma~\ref{lem-unbiased}. For the second claim, every derivation tree $\tau$ at the root has at most $s$ sampled gates, so $\E_{x,\tau}[\Zh]\le(1+1/K)^sZ$ by Lemma~\ref{lem-first}. The flows of the derivation trees of a word add up to $1$, and the root has $Z$ words. With Lemma~\ref{lem-plant},
\[
  \E[\Zh^2]\le\sum_{x\in L_{\rt}}\ \sum_\tau\Phi_x(\tau)\Bigl(1+\frac1K\Bigr)^{s}Z=\Bigl(1+\frac1K\Bigr)^{s}Z^2 . \qedhere
\]
\end{proof}

The proof shows why no gate has to be accurate. The second moment of the output is a sum of first moments of planted experiments. A first moment is linear in the masses, so it is determined by the expected masses of the lists, and the errors of different gates never multiply. The planted words account for the entire excess over $Z^2$. Each planted word multiplies the bound by $1+1/K$, and a derivation tree has at most $s$ of them.

\begin{proof}[Proof of Theorem~\ref{thm-sampler}]
Given the list of the root, the probability that the drawn word equals $y$ is $\Lambda_{\rt}\{y\}/\Zh$. The steps of the proof of Lemma~\ref{lem-plant} hold for every variable $\Xi\ge0$ that depends on the draws only through the lists. With $1/\Zh$ in place of $\Zh$ they give
\[
  \E\Bigl[\frac{\Lambda_{\rt}\{y\}}{\Zh}\Bigr]=\sum_\tau\Phi_y(\tau)\,\E_{y,\tau}\Bigl[\frac{1}{\Zh}\Bigr]\ \ge\ \sum_\tau\frac{\Phi_y(\tau)}{\E_{y,\tau}[\Zh]}\ \ge\ \frac{(1+1/K)^{-s}}{Z} .
\]
The first inequality is Jensen's inequality for the convex function $z\mapsto1/z$, and the second is Lemma~\ref{lem-first}. This is the first claim. The total variation distance to the uniform distribution is the sum, over the words $y$ whose probability is below $1/Z$, of the amounts by which it is below. By the first claim each amount is at most $(1-(1+1/K)^{-s})/Z$, and there are at most $Z$ words. The distance is therefore at most $1-(1+1/K)^{-s}\le s/K$.
\end{proof}

\subsection{Proofs of Propositions~\ref{prop-weights} and~\ref{prop-draws}}\label{sec-extproofs}

Both proofs follow the proof of Theorem~\ref{thm-list}. We state the changes.

\paragraph{Weights.} Let $n_g=\sum_{y\in L_g}\omega(y)$ now denote the weighted size of a language, and likewise $n_\pi$ and $n'_g$. Lemma~\ref{lem-unbiased} becomes $\E[\Lambda_g\{x\}]=\omega(x)$, with the same proof. In the identity~\eqref{eq-plant} a leaf piece with the word $u$ contributes $\omega(u)/\mult_g(u)$. Along a derivation tree of $x$ the weights of its leaf pieces multiply to $\omega(x)$, so Lemma~\ref{lem-plant} becomes $\E[\Zh^2]=\sum_x\omega(x)\sum_\tau\Phi_x(\tau)\,\E_{x,\tau}[\Zh]$. In the proof of Lemma~\ref{lem-first}, the recursion~\eqref{eq-rec} gets the factor $\omega(y)$ in the term of a leaf piece, and without plants its solution is $B_g\{y\}=\omega(y)$. In the program through $t$, the gate $t$ is the leaf piece $x_t$ of weight $\omega(x_t)$, so $B'_t\{y\}=\ind{y=x_t}\,\omega(x_t)$ and~\eqref{eq-sens} holds with $\beta/\omega(x_t)$ in place of $\beta$. Property (c) becomes $n'_g\cdot n_t\le\omega(x_t)\,n_g$, because the word that the injection assigns to $(y,z)$ has the weight $\omega(y)\,\omega(z)/\omega(x_t)$. The two factors $\omega(x_t)$ cancel in the last display of the proof, and~\eqref{eq-claim} holds as stated. Then $\E[\Zh^2]\le\sum_x\omega(x)\,(1+1/K)^sZ_\omega=(1+1/K)^sZ_\omega^2$.

\paragraph{Fewer draws.} Lemmas~\ref{lem-unbiased} and~\ref{lem-plant} hold with the same proofs, because they use only that the draws of one piece are exchangeable and that each of them has the mass $W_\pi$ divided by the number of draws of the piece. In the proof of Lemma~\ref{lem-first}, the planted entry at a gate $g$ has mass at most $W_{\pi_g}/K_{\pi_g}$, so the recursion~\eqref{eq-rec} has $1/K_{\pi_g}$ in place of $1/K$, and $\beta=\frac{1}{K_{\pi_t}}\prod_{c\in\pi_t}|B^{\Tm}_c|$. We prove~\eqref{eq-claim} for all programs and all sets $T$ of plants such that $K_{\pi_g}\ge K\,n_{\pi_g}/n_g$ holds for every $g\in T$. This condition carries over to the program through $t$, in which the gates of $\Tm$ and the gates that they reach are unchanged. In the last display, (ii) gives $\beta\le\frac{1}{K_{\pi_t}}(1+1/K)^{a}n_{\pi_t}$, where $a$ is the sum of the exponents in (ii), and the condition at $t$ gives $n_{\pi_t}/K_{\pi_t}\le n_t/K$. The rest is unchanged.

\section{Formal Verification}\label{sec-formal}

The statements of Section~\ref{sec-estimator} about probabilities are checked in the proof assistant Lean~4~\cite{MU21} with the library Mathlib~\cite{Mat20}. A proof assistant accepts a theorem only if every step of its proof follows from the definitions, so a checked statement does not rest on the correctness of the argument in Section~\ref{sec-analysis}. The formal proofs are complete, that is, no step is left as an unproved assumption, and they use only the standard axioms of Lean. Lean checks the two claims of Theorem~\ref{thm-list}, the median argument, Theorem~\ref{thm-sampler}, Proposition~\ref{prop-exact} for multiplicity $1$, Propositions~\ref{prop-weights} and~\ref{prop-draws}, and, for the three corollaries, the program of the input, the language of its root and the bound on $s$. It does not check numbers of draws, of operations or of bit operations, the bit length of the masses (Section~\ref{sec-bits}), or the translation of a circuit into a program. Table~\ref{tab-lean} lists for every result what is checked and what is not. The Lean development is available as ancillary files with the arXiv version of this paper.

\begin{table}[t]
\centering\small
\begin{tabular}{@{}L{0.2\textwidth}L{0.46\textwidth}L{0.26\textwidth}@{}}
\toprule
Result & Checked in Lean & Proved on paper only \\
\midrule
Theorem~\ref{thm-list} & both claims, for every program and every $K\ge1$ & \\ \addlinespace[3pt]
Median argument, Section~\ref{sec-prelim} & the failure probability $\delta$ for $K\ge32s/\eps^2$ draws and $\lceil3\ln(1/\delta)\rceil$ runs & \\ \addlinespace[3pt]
Corollary~\ref{cor-cfg} & the program of a grammar, the language of its root, $s\le n-1$, the two bounds and the scheme & number of draws, of operations and of bit operations \\ \addlinespace[3pt]
Corollary~\ref{cor-dnnf} & $s\le3n$ for a program in the form of Section~\ref{sec-prelim}, the two bounds and the scheme & translation of a circuit into a program, number of operations and of bit operations \\ \addlinespace[3pt]
Corollary~\ref{cor-nfa} & the program of an automaton, the language of its root, $s\le2n+1$, the two bounds and the scheme & $s\le2n$, number of operations and of bit operations \\ \addlinespace[3pt]
Lemmas~\ref{lem-denom} to~\ref{lem-coins}, Theorem~\ref{thm-bits} & & all claims \\ \addlinespace[3pt]
Theorem~\ref{thm-sampler} & both claims & \\ \addlinespace[3pt]
Proposition~\ref{prop-exact} & the case in which every multiplicity is $1$ & multiplicities above $1$ \\ \addlinespace[3pt]
Proposition~\ref{prop-weights} & as stated, for positive weights & removal of weights $0$ \\ \addlinespace[3pt]
Proposition~\ref{prop-draws} & as stated & \\
\bottomrule
\end{tabular}
\caption{What is checked in Lean~4. The formal model has no notion of running time, so no running time and no count of operations is checked.}\label{tab-lean}
\end{table}

\paragraph{The formal model.} In Lean the gates of a program are numbered so that the gates of a piece come before the gate. A word is a function on all positions, and a gate looks only at its own positions. The randomness of the algorithm is a nested finite sum over its draws with rational probabilities, so expectations are exact rational numbers and no measure theory is involved. Independent runs are nested expectations of the same kind. Appendix~\ref{app-lean} prints the Lean definitions of Algorithm~\ref{alg-list} and the formal statement of Theorem~\ref{thm-list}, so that they can be compared with the algorithm line by line. That the formal model is Algorithm~\ref{alg-list} cannot itself be a theorem. As a check, the worked example was evaluated in the formal model. It gives the count $3$, the mean $3$ and the second moments $19/2$, $37/4$ and $73/8$ for $K=1,2,4$, which are the values $9+\frac{1}{2K}$ of Example~\ref{ex-run}.

\paragraph{Differences between the formal statements and the paper.} The exponent in the formal statement of Theorem~\ref{thm-list} is the largest number of pieces that are not leaf pieces along a tree of pieces below the root. This number equals $s$ when no gate has an empty language, as we assume, and it is never smaller than $s$. The formal program of a grammar keeps the gates with an empty language, whose lists have total mass $0$, and the median argument is checked for $Z=0$ as well. In the formal program of an automaton the bound on the exponent is $2n+1$, one more than the count in the proof of Corollary~\ref{cor-nfa}. Both give $K=O(n\,\eps^{-2})$.

\paragraph{Differences between the formal proof and Section~\ref{sec-analysis}.} The formal proof has the same steps, namely unbiasedness, the planting identity for one gate, the first-moment bound by induction on the number of plants, and the injection lemma for the program through a gate. Where Section~\ref{sec-analysis} uses the independence of lists, the formal proof shows the corresponding statements for products of masses over gates with pairwise disjoint sets of positions. The formal proof resolves one open gate at a time, as the proof of Lemma~\ref{lem-plant} does, and it carries the bound of Lemma~\ref{lem-first} along with the set of open gates. It therefore proves the bound of Theorem~\ref{thm-list} without stating Lemma~\ref{lem-plant} as a separate identity.

\section{Experiments}\label{sec-experiments}

We implemented the list estimator and ran it on inputs whose exact count is known. The experiments test the two claims of Theorem~\ref{thm-list}. Section~\ref{sec-exp-mean} compares the mean of the output with the exact count, and Section~\ref{sec-exp-var} compares its variance with the bound of the theorem. Section~\ref{sec-exp-formats} runs a variant of the estimator on ambiguous grammars of arithmetic expressions, conditional statements and a data format.

\subsection{Setup}\label{sec-exp-setup}

\paragraph{Implementation.} The estimator is implemented in C++. Words are stored explicitly, masses are double-precision floating-point numbers, and a draw is a binary search in the prefix sums of the masses. Every run uses one core of a cluster node. All times are per run.

\paragraph{Inputs.} Table~\ref{tab-exp} lists the four groups of inputs.

\begin{table}[t]
\centering\small
\begin{tabular}{@{}L{0.2\textwidth}L{0.3\textwidth}L{0.17\textwidth}L{0.24\textwidth}@{}}
\toprule
Inputs & Algorithm & Number of inputs & Exact count from \\
\midrule
Grammars with known counts & Algorithm~\ref{alg-list} & $7$ families, $63$ settings & formulas and recurrences \\ \addlinespace[3pt]
Circuits & Algorithm~\ref{alg-list} & $29$ circuits & enumeration of all assignments \\ \addlinespace[3pt]
Random grammars & Algorithm~\ref{alg-list} and two accept-reject variants & $900$ grammars & enumeration of all words \\ \addlinespace[3pt]
Expressions, conditionals, data format & a variant of Algorithm~\ref{alg-list}, Section~\ref{sec-exp-formats} & $3$ grammars, $25$ settings & an unambiguous grammar for the same language \\
\bottomrule
\end{tabular}
\caption{The inputs of the experiments. A setting is an input together with a length $n$ and a value of $K$.}\label{tab-exp}
\end{table}

The \emph{grammars with known counts} are seven ambiguous grammars over two or four letters, among them grammars of Dyck words, of the words whose two halves differ, and of the words that contain the factor $\w{aaaa}$. They are run at the lengths $n=16,32,48,64$ with $K$ between $n/4$ and $4n$. A \emph{setting} is an input together with a length $n$ and a value of $K$. The \emph{circuits} are $21$ random DNNF circuits and $8$ formulas in disjunctive normal form, with $14$ to $22$ variables and $1788$ to $43{,}001$ gates, and they are run with $K=8$, $32$ or $128$. The \emph{random grammars} have between $2$ and $5$ nonterminals and lengths between $4$ and $8$. Each is run $10^5$ times with $K=1$ or $K=2$, and for each of them one of three variants of the estimator is chosen at random. The first variant is Algorithm~\ref{alg-list}. The other two correct for overlaps by an accept-reject step in place of the division, as in the union estimators of Karp, Luby and Madras~\cite{KLM89}. A drawn word is kept or discarded, and a kept word gets the mass $W_\pi/K$. These two variants test whether this other form of the correction behaves in the same way. Theorem~\ref{thm-list} is not stated for them. For the random grammars we report only the largest deviation and the largest variance in each batch of $300$ grammars, so these numbers are maxima over all three variants. Appendix~\ref{app-exp} gives the details of these three groups, including the settings that did not finish within the time limit. Section~\ref{sec-exp-formats} describes the last group.

\paragraph{What is measured.} For an input with the exact count $Z$ we make independent runs and report two numbers. The \emph{deviation of the mean} is the mean of $\Zh/Z$ over the runs minus $1$, divided by the standard error of this mean. Values near $0$ are better. The \emph{relative variance} is the sample variance of $\Zh/Z$ over the runs. Lower is better, and Theorem~\ref{thm-list} bounds it by $(1+1/K)^s-1$. For a grammar $s=n-1$, and for a circuit we compute $s$ from the circuit.

\subsection{The Mean of the Estimate}\label{sec-exp-mean}

\begin{figure}[t]
\centering
\begin{tikzpicture}
\begin{axis}[width=0.62\textwidth,height=5.9cm,
  ybar stacked,bar width=0.42cm,
  xmin=-3.2,xmax=3.2,ymin=0,ymax=22,
  xtick={-3,-2,-1,0,1,2,3},
  xlabel={deviation of the mean of $\Zh/Z$ from $1$, in standard errors},
  ylabel={number of settings},
  axis line style={draw=ink,line width=0.6pt},
  tick style={draw=ink,line width=0.5pt},
  tick label style={font=\small,text=ink},
  label style={font=\small,text=ink},
  title style={font=\small,text=ink,text height=1.6ex,text depth=0.4ex},
  legend style={font=\small,text=ink,draw=ink!25,line width=0.5pt,rounded corners=3pt,fill=white,
    /tikz/every even column/.append style={column sep=7pt}},
  legend cell align=left,
  grid=major, grid style={draw=ink!10,line width=0.4pt},
  xmajorgrids=false,
  legend style={at={(1.04,0.98)},anchor=north west},
  ]
\addplot[draw=cEmerald,fill=cEmerald!30,line width=0.8pt] coordinates {(-2.75,0) (-2.25,1) (-1.75,1) (-1.25,3) (-0.75,6) (-0.25,13) (0.25,9) (0.75,5) (1.25,10) (1.75,5) (2.25,1) (2.75,0)};
\addlegendentry{grammars ($54$ settings)}
\addplot[draw=cEmerald,fill=cEmerald!55,line width=0.8pt,postaction={pattern=north east lines,pattern color=white}] coordinates {(-2.75,0) (-2.25,0) (-1.75,1) (-1.25,1) (-0.75,5) (-0.25,7) (0.25,7) (0.75,0) (1.25,2) (1.75,5) (2.25,1) (2.75,0)};
\addlegendentry{circuits ($29$)}
\addplot[ink,line width=1pt,mark=*,mark size=1.7pt,sharp plot,stack plots=false] coordinates {(-2.75,0.403) (-2.25,1.373) (-1.75,3.657) (-1.25,7.623) (-0.75,12.440) (-0.25,15.891) (0.25,15.891) (0.75,12.440) (1.25,7.623) (1.75,3.657) (2.25,1.373) (2.75,0.403)};
\addlegendentry{standard normal, for reference}
\end{axis}
\end{tikzpicture}
\caption{The deviation of the mean of $\Zh/Z$ from $1$, in standard errors, for the $83$ settings with positive variance. The bars count the settings in intervals of width $0.5$, for grammars (light) and circuits (hatched). For reference, the dots show the numbers expected if the $83$ deviations were independent standard normal variables. The deviations are not independent (Section~\ref{sec-exp-mean}).}\label{fig-mean}
\end{figure}
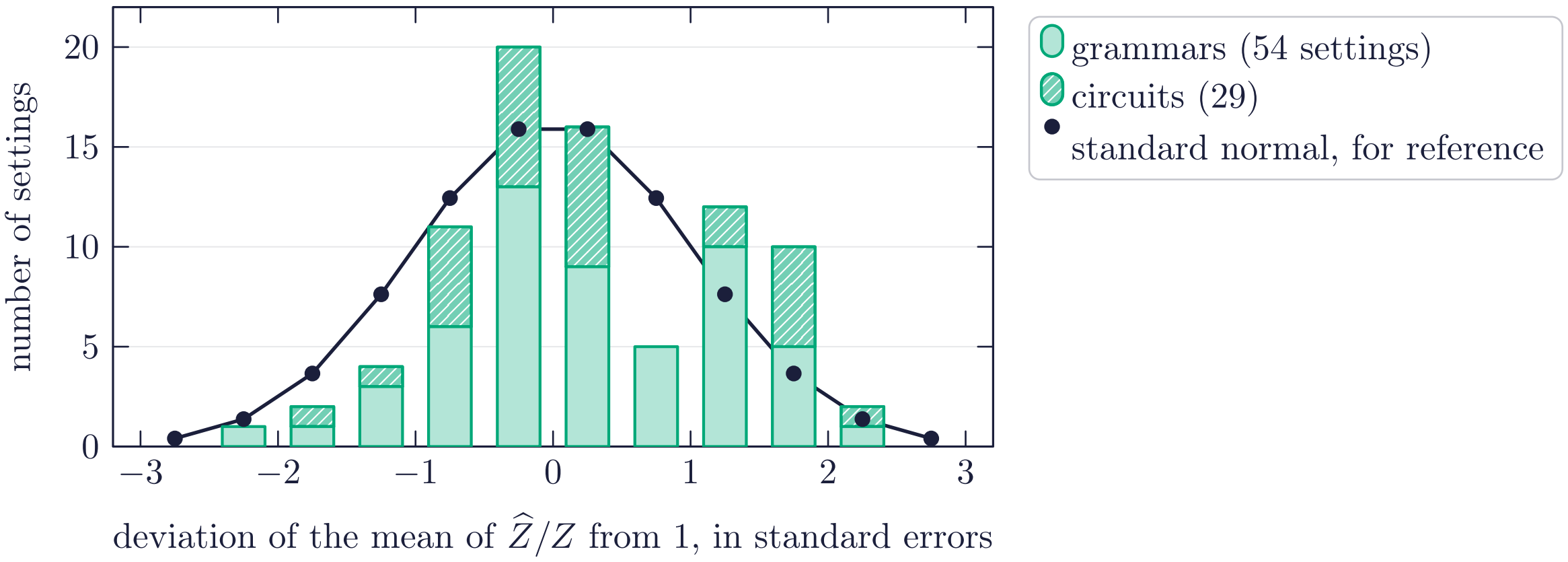

Figure~\ref{fig-mean} shows the deviation of the mean for the $83$ settings of grammars with known counts and of circuits that have a positive variance. The other nine settings belong to the grammar of all words, on which the estimate is exact in every run, as Proposition~\ref{prop-exact} predicts. The largest deviation is $2.12$ standard errors in absolute value for the grammars and $2.39$ for the circuits. For the $900$ random grammars, which include the two variants, the largest deviation is $2.83$ standard errors.

The $83$ deviations have mean $0.26$ and standard deviation $1.01$. A mean of $0.26$ says that on average an estimate was a quarter of a standard error above the exact count. The grammar settings with the same $n$ and $K$ were run with the same random seed, so the $83$ deviations are not independent, and their mean is not an independent test of unbiasedness.

\subsection{The Variance against the Bound}\label{sec-exp-var}

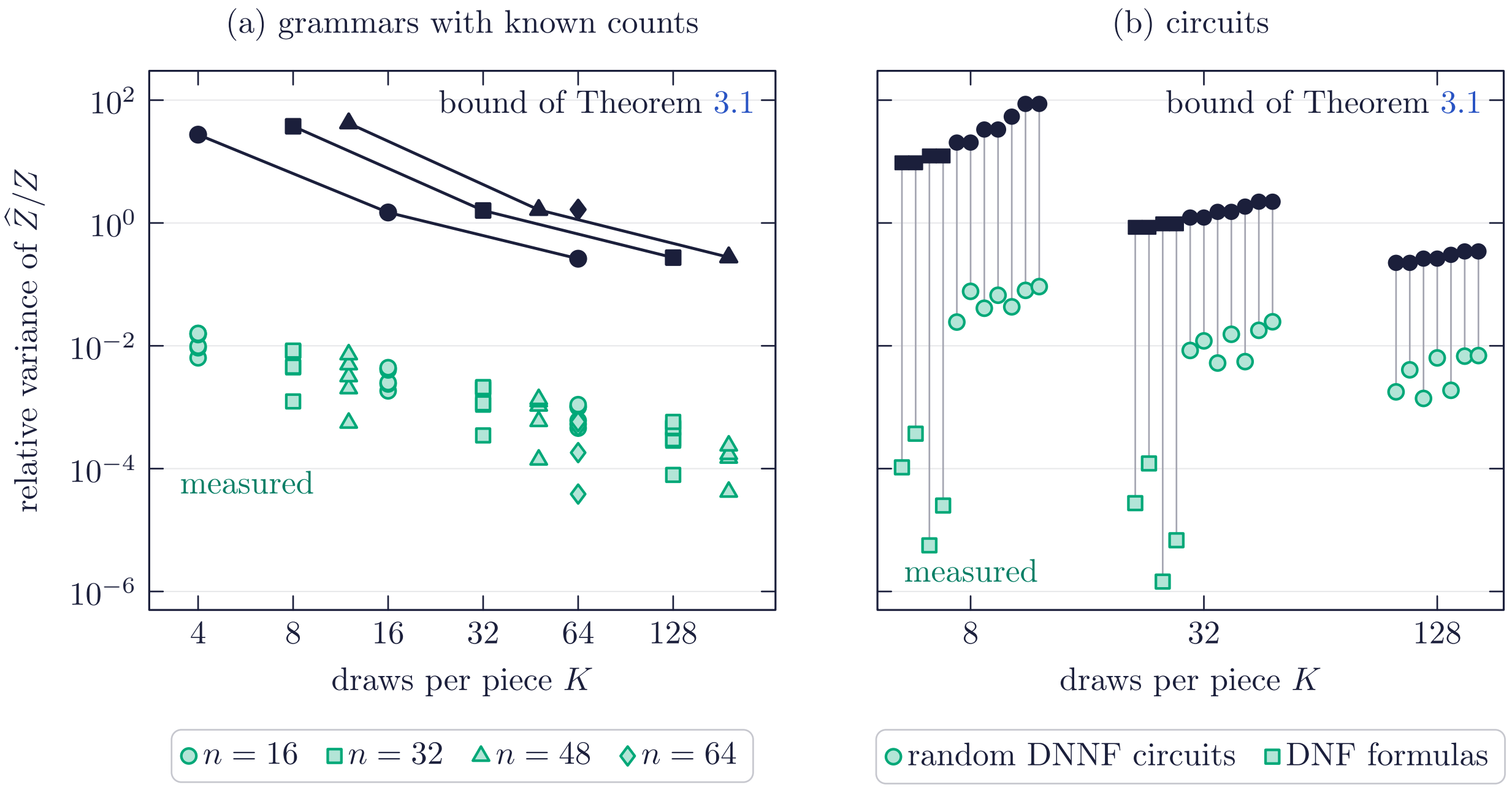
\begin{figure}[t]
\centering
\begin{tikzpicture}
\begin{groupplot}[group style={group size=2 by 1,horizontal sep=1.1cm,yticklabels at=edge left},
  width=0.505\textwidth,height=7.4cm,
  xmode=log,ymode=log,log basis x=2,ymin=5e-7,ymax=300,
  xlabel={draws per piece $K$},
  axis line style={draw=ink,line width=0.6pt},
  tick style={draw=ink,line width=0.5pt},
  tick label style={font=\small,text=ink},
  label style={font=\small,text=ink},
  title style={font=\small,text=ink,text height=1.6ex,text depth=0.4ex},
  legend style={font=\small,text=ink,draw=ink!25,line width=0.5pt,rounded corners=3pt,fill=white,
    /tikz/every even column/.append style={column sep=7pt}},
  legend cell align=left,
  grid=major, grid style={draw=ink!10,line width=0.4pt},
  xmajorgrids=false,
  ]
\nextgroupplot[title={(a) grammars with known counts},ylabel={relative variance of $\Zh/Z$},
  xmin=2.8,xmax=270,xtick={4,8,16,32,64,128},xticklabels={4,8,16,32,64,128},
  legend to name=legvarA,legend columns=4]
\addplot[ink,line width=0.9pt,mark=*,mark size=2.3pt,mark options={fill=ink,draw=ink},forget plot] coordinates {(4,27.422) (16,1.4828) (64,0.26183)};
\addplot[only marks,mark=*,mark size=2.3pt,draw=cEmerald,fill=cEmerald!30,line width=0.8pt] coordinates {(4,0.0063683) (4,0.0093023) (4,0.0098428) (4,0.015238) (4,0.015832) (4,0.015922) (16,0.0018453) (16,0.0023911) (16,0.0025181) (16,0.004048) (16,0.0042515) (16,0.0044076) (64,0.0004566) (64,0.00053054) (64,0.00060584) (64,0.0010007) (64,0.0010277) (64,0.0011011)};
\addlegendentry{$n=16$}
\addplot[ink,line width=0.9pt,mark=square*,mark size=2.1pt,mark options={fill=ink,draw=ink},forget plot] coordinates {(8,37.524) (32,1.5959) (128,0.27283)};
\addplot[only marks,mark=square*,mark size=2.1pt,draw=cEmerald,fill=cEmerald!30,line width=0.8pt] coordinates {(8,0.0012429) (8,0.0044562) (8,0.0045741) (8,0.0082058) (8,0.0082252) (8,0.0083509) (32,0.00034756) (32,0.0011009) (32,0.001157) (32,0.0019748) (32,0.0021063) (32,0.0021209) (128,7.907e-05) (128,0.00028529) (128,0.00030202) (128,0.00045419) (128,0.00047472) (128,0.00057676)};
\addlegendentry{$n=32$}
\addplot[ink,line width=0.9pt,mark=triangle*,mark size=2.9pt,mark options={fill=ink,draw=ink},forget plot] coordinates {(12,42.035) (48,1.6356) (192,0.27654)};
\addplot[only marks,mark=triangle*,mark size=2.9pt,draw=cEmerald,fill=cEmerald!30,line width=0.8pt] coordinates {(12,0.00055652) (12,0.0020213) (12,0.003174) (12,0.0049685) (12,0.0072335) (48,0.00013973) (48,0.00059163) (48,0.001055) (48,0.0012405) (48,0.0013527) (192,4.1882e-05) (192,0.00014969) (192,0.00017242) (192,0.00023682)};
\addlegendentry{$n=48$}
\addplot[ink,line width=0.9pt,mark=diamond*,mark size=2.9pt,mark options={fill=ink,draw=ink},forget plot] coordinates {(64,1.6558)};
\addplot[only marks,mark=diamond*,mark size=2.9pt,draw=cEmerald,fill=cEmerald!30,line width=0.8pt] coordinates {(64,3.8537e-05) (64,0.00018225) (64,0.00049144) (64,0.00058163)};
\addlegendentry{$n=64$}
\node[font=\small,text=ink,anchor=north east] at (axis cs:255,230) {bound of Theorem~\ref{thm-list}};
\node[font=\small,text=cEmerald!70!ink,anchor=west] at (axis cs:3.2,0.00006) {measured};
\nextgroupplot[title={(b) circuits},
  xmin=4.6,xmax=190,xtick={8,32,128},xticklabels={8,32,128},
  legend to name=legvarB,legend columns=2]
\draw[ink!40,line width=0.5pt] (axis cs:5.3204,0.00010499) -- (axis cs:5.3204,9.5451);
\draw[ink!40,line width=0.5pt] (axis cs:5.7726,0.00037056) -- (axis cs:5.7726,9.5451);
\draw[ink!40,line width=0.5pt] (axis cs:6.2633,5.6347e-06) -- (axis cs:6.2633,12.346);
\draw[ink!40,line width=0.5pt] (axis cs:6.7956,2.5073e-05) -- (axis cs:6.7956,12.346);
\draw[ink!40,line width=0.5pt] (axis cs:7.3733,0.024349) -- (axis cs:7.3733,20.378);
\draw[ink!40,line width=0.5pt] (axis cs:8,0.077026) -- (axis cs:8,20.378);
\draw[ink!40,line width=0.5pt] (axis cs:8.68,0.040897) -- (axis cs:8.68,33.243);
\draw[ink!40,line width=0.5pt] (axis cs:9.4178,0.066551) -- (axis cs:9.4178,33.243);
\draw[ink!40,line width=0.5pt] (axis cs:10.218,0.043114) -- (axis cs:10.218,53.851);
\draw[ink!40,line width=0.5pt] (axis cs:11.087,0.079926) -- (axis cs:11.087,86.861);
\draw[ink!40,line width=0.5pt] (axis cs:12.029,0.092032) -- (axis cs:12.029,86.861);
\draw[ink!40,line width=0.5pt] (axis cs:21.281,2.7427e-05) -- (axis cs:21.281,0.85046);
\draw[ink!40,line width=0.5pt] (axis cs:23.09,0.00012154) -- (axis cs:23.09,0.85046);
\draw[ink!40,line width=0.5pt] (axis cs:25.053,1.4476e-06) -- (axis cs:25.053,0.96792);
\draw[ink!40,line width=0.5pt] (axis cs:27.183,6.8237e-06) -- (axis cs:27.183,0.96792);
\draw[ink!40,line width=0.5pt] (axis cs:29.493,0.0084009) -- (axis cs:29.493,1.2257);
\draw[ink!40,line width=0.5pt] (axis cs:32,0.012017) -- (axis cs:32,1.2257);
\draw[ink!40,line width=0.5pt] (axis cs:34.72,0.0052392) -- (axis cs:34.72,1.5172);
\draw[ink!40,line width=0.5pt] (axis cs:37.671,0.015396) -- (axis cs:37.671,1.5172);
\draw[ink!40,line width=0.5pt] (axis cs:40.873,0.0055248) -- (axis cs:40.873,1.8469);
\draw[ink!40,line width=0.5pt] (axis cs:44.347,0.017868) -- (axis cs:44.347,2.2198);
\draw[ink!40,line width=0.5pt] (axis cs:48.117,0.024611) -- (axis cs:48.117,2.2198);
\draw[ink!40,line width=0.5pt] (axis cs:100.21,0.001779) -- (axis cs:100.21,0.22426);
\draw[ink!40,line width=0.5pt] (axis cs:108.73,0.0040614) -- (axis cs:108.73,0.22426);
\draw[ink!40,line width=0.5pt] (axis cs:117.97,0.0013902) -- (axis cs:117.97,0.26297);
\draw[ink!40,line width=0.5pt] (axis cs:128,0.0063497) -- (axis cs:128,0.26297);
\draw[ink!40,line width=0.5pt] (axis cs:138.88,0.0018856) -- (axis cs:138.88,0.3029);
\draw[ink!40,line width=0.5pt] (axis cs:150.68,0.0067836) -- (axis cs:150.68,0.3441);
\draw[ink!40,line width=0.5pt] (axis cs:163.49,0.0069352) -- (axis cs:163.49,0.3441);
\addplot[only marks,mark=*,mark size=2.3pt,mark options={fill=ink,draw=ink},forget plot] coordinates {(7.3733,20.378) (8,20.378) (8.68,33.243) (9.4178,33.243) (10.218,53.851) (11.087,86.861) (12.029,86.861) (29.493,1.2257) (32,1.2257) (34.72,1.5172) (37.671,1.5172) (40.873,1.8469) (44.347,2.2198) (48.117,2.2198) (100.21,0.22426) (108.73,0.22426) (117.97,0.26297) (128,0.26297) (138.88,0.3029) (150.68,0.3441) (163.49,0.3441)};
\addplot[only marks,mark=square*,mark size=2.1pt,mark options={fill=ink,draw=ink},forget plot] coordinates {(5.3204,9.5451) (5.7726,9.5451) (6.2633,12.346) (6.7956,12.346) (21.281,0.85046) (23.09,0.85046) (25.053,0.96792) (27.183,0.96792)};
\addplot[only marks,mark=*,mark size=2.3pt,draw=cEmerald,fill=cEmerald!30,line width=0.8pt] coordinates {(7.3733,0.024349) (8,0.077026) (8.68,0.040897) (9.4178,0.066551) (10.218,0.043114) (11.087,0.079926) (12.029,0.092032) (29.493,0.0084009) (32,0.012017) (34.72,0.0052392) (37.671,0.015396) (40.873,0.0055248) (44.347,0.017868) (48.117,0.024611) (100.21,0.001779) (108.73,0.0040614) (117.97,0.0013902) (128,0.0063497) (138.88,0.0018856) (150.68,0.0067836) (163.49,0.0069352)};
\addlegendentry{random DNNF circuits}
\addplot[only marks,mark=square*,mark size=2.1pt,draw=cEmerald,fill=cEmerald!30,line width=0.8pt] coordinates {(5.3204,0.00010499) (5.7726,0.00037056) (6.2633,5.6347e-06) (6.7956,2.5073e-05) (21.281,2.7427e-05) (23.09,0.00012154) (25.053,1.4476e-06) (27.183,6.8237e-06)};
\addlegendentry{DNF formulas}
\node[font=\small,text=ink,anchor=north east] at (axis cs:180,230) {bound of Theorem~\ref{thm-list}};
\node[font=\small,text=cEmerald!70!ink,anchor=west] at (axis cs:5,0.0000022) {measured};
\end{groupplot}
\node[anchor=north] at ($(group c1r1.south)+(0,-1.15cm)$) {\pgfplotslegendfromname{legvarA}};
\node[anchor=north] at ($(group c2r1.south)+(0,-1.15cm)$) {\pgfplotslegendfromname{legvarB}};
\end{tikzpicture}
\caption{The measured relative variance of $\Zh/Z$ (emerald, open marks) and the bound $(1+1/K)^s-1$ of Theorem~\ref{thm-list} (dark, filled marks), on logarithmic axes. Lower is better. (a) The $54$ settings of grammars with known counts and positive variance. The bound depends on $n$ and $K$ only, and the bounds of one length are joined. (b) The $29$ circuits. A thin line joins the measured value of a circuit to its bound, and circuits with the same $K$ are spread out horizontally. Every measured value is at least a factor $238$ below its bound in (a) and at least a factor $41$ in (b).}\label{fig-variance}
\end{figure}

Figure~\ref{fig-variance} shows the relative variance of every setting next to the bound of Theorem~\ref{thm-list}, and Table~\ref{tab-families} gives the largest values per family. For the grammars with known counts, every measured relative variance is below $0.5$ percent of its bound. The smallest gap is a factor $238$. For the circuits the relative variance is at most $2.4$ percent of the bound, and the smallest gap is a factor $41$. For the $900$ random grammars, which were run with $K=1$ and $K=2$ and include the two variants, no relative variance exceeded the bound, and the largest was $0.37$ times the bound.

\begin{table}[t]
\centering\small
\begin{tabular}{@{}lrrr@{}}
\toprule
Family & Settings & Largest deviation of the mean & Largest variance / bound \\
\midrule
all words & $9$ & $0$ & $0$ \\
Dyck words, one pair of brackets & $10$ & $1.23$ & $0.0023$ \\
Dyck words, two pairs of brackets & $10$ & $2.04$ & $0.0020$ \\
words whose two halves differ & $10$ & $1.82$ & $0.0017$ \\
words with the factor $\w{aaaa}$ & $10$ & $1.74$ & $0.0042$ \\
Dyck words or words with $\w{aaaa}$ & $8$ & $1.23$ & $0.0038$ \\
palindromes or words with $\w{aaaa}$ & $6$ & $2.12$ & $0.0039$ \\
\bottomrule
\end{tabular}
\caption{The list estimator on the grammars with known counts. The third column is the largest absolute deviation of the mean over the settings of the family, in standard errors. The fourth column is the largest relative variance divided by the bound of Theorem~\ref{thm-list}. In both columns lower is better. At $n=64$ the factor is $\w{aaaaa}$ in place of $\w{aaaa}$.}\label{tab-families}
\end{table}

The gap narrows as $K$ grows. In Figure~\ref{fig-variance}(a) the measured variance falls roughly in proportion to $1/K$, while the bound falls faster for small $K$, where $(1+1/K)^{n-1}$ is large. One run takes between $0.0005$ seconds, at $n=16$ and $K=4$, and $88$ seconds, for the words with the factor at $n=64$ and $K=64$.

\subsection{Grammars of Expressions, Conditionals and a Data Format}\label{sec-exp-formats}

This experiment runs a variant of Algorithm~\ref{alg-list}. The variant differs in two ways. First, it uses the allocation of draws of Proposition~\ref{prop-draws}, with the ratios $n_\pi/n_g$ estimated from one pilot run with $8$ draws per piece. Proposition~\ref{prop-draws} needs the exact ratios, so it does not cover this allocation. Second, as an implementation shortcut, a piece whose two lists have at most $K_\pi$ pairs of entries makes no draws. It takes every pair once, with the product of the two masses divided by the multiplicity. Given the lists of the two gates, this adds exactly the expected mass of the $K_\pi$ draws, so Lemma~\ref{lem-unbiased} holds unchanged. The guarantee of Theorem~\ref{thm-list} is not proved here for the variant. Each setting has nine runs after the pilot run.

The three grammars are ambiguous. The first is the grammar $E\to E+E$, $E\to E*E$, $E\to(E)$, $E\to\w{a}$, $E\to\w{b}$ of arithmetic expressions. The second is the grammar of conditional statements with an optional else branch from Section~\ref{sec-intro}. The third is a grammar of a nested data format with objects and arrays, in which blanks around a value can be derived in several ways. For each grammar we wrote an unambiguous grammar for the same language. On an unambiguous grammar the estimator is exact (Proposition~\ref{prop-exact}), which gives the exact number of words.

\begin{figure}[t]
\centering
\begin{tikzpicture}
\begin{groupplot}[group style={group size=3 by 1,horizontal sep=0.55cm,yticklabels at=edge left},
  width=0.375\textwidth,height=5.6cm,
  ymin=0.8,ymax=1.25,ytick={0.8,0.9,1,1.1,1.2},
  xlabel={length $n$},
  axis line style={draw=ink,line width=0.6pt},
  tick style={draw=ink,line width=0.5pt},
  tick label style={font=\small,text=ink},
  label style={font=\small,text=ink},
  title style={font=\small,text=ink,text height=1.6ex,text depth=0.4ex},
  legend style={font=\small,text=ink,draw=ink!25,line width=0.5pt,rounded corners=3pt,fill=white,
    /tikz/every even column/.append style={column sep=7pt}},
  legend cell align=left,
  grid=major, grid style={draw=ink!10,line width=0.4pt},
  xmajorgrids=false,
  ]
\nextgroupplot[title={expressions},ylabel={estimate / number of words},xmin=14,xmax=68,xtick={21,31,41,51,61},
  legend to name=legtool,legend columns=2]
\addplot[ink,line width=0.9pt,domain=0:100,samples=2,forget plot] {1};
\addplot[only marks,mark=triangle*,mark size=2.9pt,draw=cEmerald,fill=white,line width=0.9pt,
  error bars/.cd,y dir=both,y explicit,error bar style={draw=cEmerald,line width=0.7pt},error mark options={draw=cEmerald,rotate=90,mark size=2pt,line width=0.7pt}]
  coordinates {(20.1,1.0417) +- (0,0.0640) (30.1,1.0294) +- (0,0.0735) (40.1,1.0197) +- (0,0.1185) (50.1,1.0436) +- (0,0.0895) (60.1,0.9512) +- (0,0.1010)};
\addlegendentry{$K=16$}
\addplot[only marks,mark=*,mark size=2.3pt,draw=cEmerald!80!ink,fill=cEmerald,line width=0.9pt,
  error bars/.cd,y dir=both,y explicit,error bar style={draw=cEmerald!80!ink,line width=0.9pt},error mark options={draw=cEmerald!80!ink,rotate=90,mark size=2pt}]
  coordinates {(21.9,0.9731) +- (0,0.0313) (31.9,0.9828) +- (0,0.0617) (41.9,1.0255) +- (0,0.0535) (51.9,1.0128) +- (0,0.0375) (61.9,1.0077) +- (0,0.0429)};
\addlegendentry{$K=64$}
\nextgroupplot[title={conditionals},xmin=14,xmax=88,xtick={21,41,61,81}]
\addplot[ink,line width=0.9pt,domain=0:100,samples=2,forget plot] {1};
\addplot[only marks,mark=triangle*,mark size=2.9pt,draw=cEmerald,fill=white,line width=0.9pt,
  error bars/.cd,y dir=both,y explicit,error bar style={draw=cEmerald,line width=0.7pt},error mark options={draw=cEmerald,rotate=90,mark size=2pt,line width=0.7pt}]
  coordinates {(20.1,1.0266) +- (0,0.1070) (40.1,0.9699) +- (0,0.0755) (60.1,0.9894) +- (0,0.1603) (80.1,1.0480) +- (0,0.1503)};
\addplot[only marks,mark=*,mark size=2.3pt,draw=cEmerald!80!ink,fill=cEmerald,line width=0.9pt,
  error bars/.cd,y dir=both,y explicit,error bar style={draw=cEmerald!80!ink,line width=0.9pt},error mark options={draw=cEmerald!80!ink,rotate=90,mark size=2pt}]
  coordinates {(21.9,1.0405) +- (0,0.0422) (41.9,0.9991) +- (0,0.0378) (61.9,0.9848) +- (0,0.0555)};
\nextgroupplot[title={data format},xmin=11,xmax=45,xtick={16,24,32,40}]
\addplot[ink,line width=0.9pt,domain=0:100,samples=2,forget plot] {1};
\addplot[only marks,mark=triangle*,mark size=2.9pt,draw=cEmerald,fill=white,line width=0.9pt,
  error bars/.cd,y dir=both,y explicit,error bar style={draw=cEmerald,line width=0.7pt},error mark options={draw=cEmerald,rotate=90,mark size=2pt,line width=0.7pt}]
  coordinates {(15.3,1.0000) +- (0,0.0000) (23.3,1.0000) +- (0,0.0000) (31.3,1.0000) +- (0,0.0000) (39.3,1.0000) +- (0,0.0000)};
\addplot[only marks,mark=*,mark size=2.3pt,draw=cEmerald!80!ink,fill=cEmerald,line width=0.9pt,
  error bars/.cd,y dir=both,y explicit,error bar style={draw=cEmerald!80!ink,line width=0.9pt},error mark options={draw=cEmerald!80!ink,rotate=90,mark size=2pt}]
  coordinates {(16.7,1.0000) +- (0,0.0000) (24.7,1.0000) +- (0,0.0000) (32.7,1.0000) +- (0,0.0000) (40.7,1.0000) +- (0,0.0000)};
\end{groupplot}
\node[anchor=north] at ($(group c2r1.south)+(0,-1.1cm)$) {\pgfplotslegendfromname{legtool}};
\end{tikzpicture}
\caption{The mean of nine runs divided by the exact number of words, for the three grammars of Section~\ref{sec-exp-formats}. The bars reach two standard errors to each side, and the line at $1$ is the exact count. Open triangles are settings with $K=16$ and filled circles are settings with $K=64$. On the data format the nine runs agree to four digits, so no bar is visible.}\label{fig-formats}
\end{figure}
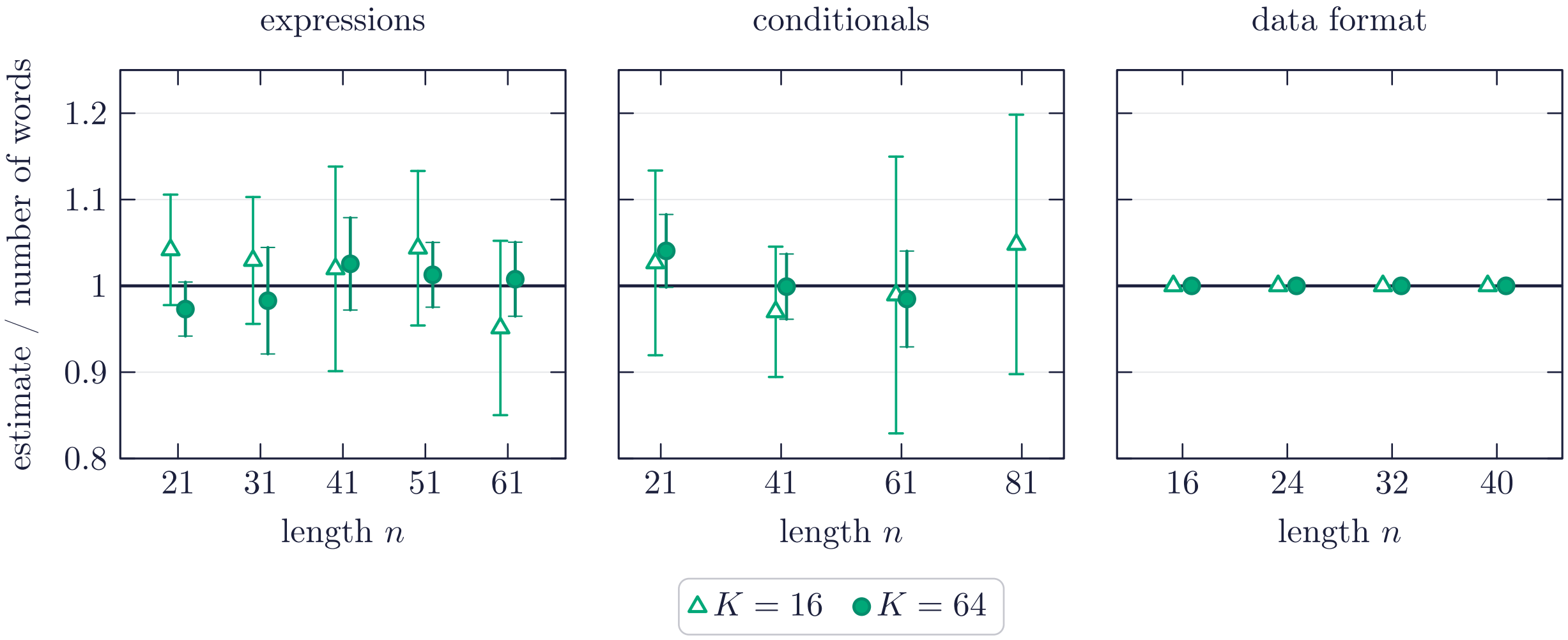

Figure~\ref{fig-formats} shows the mean estimate divided by the exact number of words for $25$ settings, and Table~\ref{tab-tool} gives five of them in detail. One further setting, the conditionals at $n=81$ and $K=64$, did not finish within the time limit of the job, which was at most $8$ hours per setting, and is not shown. All $25$ means are within $2$ standard errors of the exact count. In the settings of Table~\ref{tab-tool} the number of derivation trees exceeds the number of words by a factor between $3.5\cdot10^{3}$ and $2.4\cdot10^{8}$, so the number of derivation trees is no substitute for the number of words. On the data format the relative standard deviation of the nine runs is $0.0000$ in every setting, and the mean agrees with the exact count to six significant digits. This is consistent with Proposition~\ref{prop-exact}. We have not checked that this grammar meets the hypothesis of the proposition.

\begin{table}[t]
\centering\small
\begin{tabular}{@{}lrrrrrr@{}}
\toprule
Grammar & $n$ & Derivation trees & Words & Estimate / words & Standard error & Seconds per run \\
\midrule
expressions & $31$ & $1.30\cdot10^{17}$ & $1.61\cdot10^{13}$ & $0.983$ & $3.1\%$ & $0.65$ \\
expressions & $61$ & $3.07\cdot10^{35}$ & $1.27\cdot10^{27}$ & $1.008$ & $2.1\%$ & $18$ \\
conditionals & $41$ & $2.89\cdot10^{12}$ & $6.59\cdot10^{7}$ & $0.999$ & $1.9\%$ & $3.5$ \\
conditionals & $61$ & $3.16\cdot10^{19}$ & $9.74\cdot10^{11}$ & $0.985$ & $2.8\%$ & $31$ \\
data format & $40$ & $5.62\cdot10^{23}$ & $1.589\cdot10^{20}$ & $1.000$ & $0$ & $25$ \\
\bottomrule
\end{tabular}
\caption{Five settings of Figure~\ref{fig-formats} with $K=64$. The estimate is the mean of nine runs, and the standard error is that of this mean, relative to the mean. The numbers of derivation trees and of words are exact, and the derivation trees are those of the grammar after its conversion to Chomsky normal form.}\label{tab-tool}
\end{table}

\subsection{Scope of the Experiments}\label{sec-exp-limits}

All inputs need an exact count. The circuits therefore have at most $22$ variables, the random grammars have length at most $8$, and the longer grammars come from families with a known count or with an unambiguous grammar for the same language. The parameter $K$ is far below the value that the theorem prescribes. For $n=64$ and $\eps=0.1$ the scheme of Section~\ref{sec-alg} asks for $K=201{,}600$, and we ran $K=64$. The observed variance is far below the bound, so the experiments say little about how tight the bound is on worst-case inputs. We did not compare with the algorithm of Meel and de Colnet~\cite{MdC26}, for which we know of no implementation.

\section{Related Work}\label{sec-related}

\paragraph{Schemes for automata, grammars and circuits.} Gore et al.~\cite{GJKSM97} gave a scheme for context-free languages whose running time is quasi-polynomial. The first FPRAS for $\NFA$ is due to Arenas, Croquevielle, Jayaram and Riveros~\cite{ACJR21}. It relies on the interreducibility of counting and sampling, and it keeps for every state and every length a set of $O(m^7n^7/\eps^7)$ uniform samples of the words that reach the state. Meel, Chakraborty and Mathur~\cite{MCM24} lowered this to $\Ot(n^4/\eps^2)$ samples per state, and Meel and de Colnet~\cite{MdC25} lowered the running time further. Table~\ref{tab-nfa} lists the bounds. For a fixed alphabet, our scheme for $\NFA$ has the bound of Meel and de Colnet without its logarithmic factor. It keeps $K=O(n/\eps^2)$ entries for every piece, and the words of a list need not be uniform samples.

\begin{table}[t]
\centering\small
\begin{tabular}{@{}ll@{}}
\toprule
Scheme for $\NFA$ & Bound \\
\midrule
Arenas, Croquevielle, Jayaram and Riveros~\cite{ACJR21} & $\Ot(n^{17}m^{17}\eps^{-14}\log(1/\delta))$ \\
Meel, Chakraborty and Mathur~\cite{MCM24} & $\Ot((n^{10}m^2+n^6m^3)\,\eps^{-4}\log^2(1/\delta))$ \\
Meel and de Colnet~\cite{MdC25} & $O(n^2m^3\log(nm)\,\eps^{-2}\log(1/\delta))$ \\
Corollary~\ref{cor-nfa} & $O(n^2m^3|\Sigma|\,\eps^{-2}\log(1/\delta))$ \\
\bottomrule
\end{tabular}
\caption{Bounds of the schemes for $\NFA$ on an automaton with $m$ states and words of length $n$. Lower is better. The first three bounds are running times, quoted from the abstracts of Meel, Chakraborty and Mathur~\cite{MCM24} and of Meel and de Colnet~\cite{MdC25}. The bound of Corollary~\ref{cor-nfa} is a number of arithmetic operations (Section~\ref{sec-cost}).}\label{tab-nfa}
\end{table}

Arenas et al.~\cite{ACJR21b} gave an FPRAS for tree automata, and Meel and de Colnet~\cite{MdC25b} gave one for nondeterministic read-once branching programs.

\begin{table}[t]
\centering\small
\begin{tabular}{@{}L{0.18\textwidth}L{0.38\textwidth}L{0.36\textwidth}@{}}
\toprule
 & Meel and de Colnet~\cite{MdC26} & This paper \\
\midrule
Bound for $\CFG$ & running time of order $n^{57}|R|^{14}\eps^{-4}\log(1/\delta)$, by our count from the next row & $O(n^{7}|R|^{2}\eps^{-2}\log(1/\delta))$ arithmetic operations, $O(n^9|R|^2(|R|^2n^2+\log^2(n/\eps))\,\eps^{-2}\log(1/\delta))$ bit operations \\ \addlinespace[3pt]
Bound on a program $P$ & running time $O(n^{15}|P|^{14}\eps^{-4}\log(1/\delta))$ & $O(s\,|P|\,\eps^{-2}\log(1/\delta))$ draws \\ \addlinespace[3pt]
Depth of the program & first reduced to at most $3\lceil\log n\rceil$ & arbitrary \\ \addlinespace[3pt]
Samples & $\lceil12/\kappa^2\rceil\cdot8n|P|$ sets of samples per node, with $\kappa=\eps/(4n^3)$ & one list per gate, $K=\lceil32s/\eps^2\rceil$ draws per piece \\ \addlinespace[3pt]
Estimates inside the program & accurate at every node, with high probability & none needed \\ \addlinespace[3pt]
Analysis & through a separately defined random process & second moment as an average of first moments of planted runs \\ \addlinespace[3pt]
Sampler & probability of every word within a factor $1\pm\eps$ of uniform, may fail & total variation distance at most $s/K$ from uniform, never fails \\
\bottomrule
\end{tabular}
\caption{The FPRAS of Meel and de Colnet~\cite{MdC26} and the list estimator. Their bounds are running times, as their paper states them, and their analysis counts a step on a number as one step. They compare with our numbers of arithmetic operations (Section~\ref{sec-cost}) or of draws. Their paper gives no bound in bit operations. On a general program we state our cost in draws, because the cost of one draw depends on how the multiplicity of a word is computed. The number $s$ is $n-1$ for grammars.}\label{tab-compare}
\end{table}

\paragraph{The scheme of Meel and de Colnet.}\label{sec-related-mdc} The first FPRAS for $\CFG$ and $\DNNF$ is that of Meel and de Colnet~\cite{MdC26}, and Table~\ref{tab-compare} places it next to the list estimator. For every node $q$ of the program, their algorithm computes a number $p(q)\le1$ and sets of samples in which every word of the node is meant to be present with probability $p(q)$. The number $p(q)$ estimates $16n/|L_q|$, where $L_q$ is the set of words of the node, and it is cut off at $1$, because $16n/|L_q|$ exceeds $1$ when $|L_q|<16n$. With high probability $p(q)$ lies between $e^{-\kappa2^{i}}\cdot16n/|L_q|$ and $e^{\kappa2^{i}}\cdot16n/|L_q|$, again cut off at $1$, where $i$ is the height of $q$ and $\kappa=\eps/(4n^3)$. At a union, $p(q)$ is computed as a median of means over $\lceil12/\kappa^2\rceil\cdot8n|P|$ sets of samples. The interval for $p(q)$ widens with every level. Their algorithm therefore first reduces the depth of the program to at most $3\lceil\log n\rceil$, which turns a program $P$ into a program $P'$ of size $O(|P|^2)$. One estimate on $P'$ takes time $O(n^{15}|P'|^{7}\eps^{-4})$, and $|P'|^7=O(|P|^{14})$ is the source of the exponent $14$. Their paper does not fix a model of computation. Its probabilities $p(q)$ take values such as $16n\,e^{\pm\kappa2^{i}}/\ell$ for integers $\ell$, and its analysis of the running time counts the decision whether a sample is kept with such a probability as one step. Its bound is therefore a count of the same kind as our count of arithmetic operations, and it has no counterpart to our count of bit operations. In the list estimator the errors of the gates are not controlled one by one, and the depth of the program plays no role. We use the framework of programs of Meel and de Colnet, and one statement of their paper, the injection lemma, in the form of property (c) in Section~\ref{sec-first}.

\paragraph{Unions.} The division by the multiplicity is the correction of Karp, Luby and Madras for the size of a union of sets~\cite{KLM89}. In our setting the sets that are united are the languages of the pieces of a gate, and neither these sets nor their sizes are available. The lists of the gates of a piece stand in for its language, and the product $W_\pi$ of their total masses stands in for its size. Lemma~\ref{lem-unbiased} shows that this substitution keeps the estimate unbiased, because the masses of a list are correct in expectation for every single word.

\paragraph{Particle methods.} As a sampling scheme, the list estimator is a particle method. A list is a population of weighted particles, a draw for a piece resamples from the populations of its gates and merges the results, and the total mass of the list of the root estimates a normalizing constant, which here is the count $Z$. Methods of this kind are well studied for chains and trees~\cite{CDG11,LJNSAB17}. The divide-and-conquer method of Lindsten et al.~\cite{LJNSAB17} works on a tree-structured decomposition of a model and keeps several independent populations of weighted particles, which are resampled, merged and propagated. Our setting differs from this work in the following points.
\begin{itemize}
\item A gate is a union of pieces whose languages overlap. This requires the correction by multiplicities, which does not arise for a product of factors.
\item The variance bound has a different source. C\'erou, Del Moral and Guyader~\cite{CDG11} give regularity conditions on the model under which the relative $L_2$ error of the particle estimate of an unnormalized Feynman--Kac model grows linearly with the time horizon. Theorem~\ref{thm-list} bounds the relative variance by $(1+1/K)^s-1$, which is at most $2s/K$ for $K\ge s$ and so also grows linearly, in the number $s$ of sampled gates on a derivation tree. It needs no regularity condition. The bound comes from the structure of the program, through the injection lemma.
\end{itemize}

\section{Conclusion}\label{sec-conclusion}

We presented the list estimator, an unbiased estimator for $\CFG$ and $\DNNF$ that keeps one weighted list of words per gate and corrects for overlaps by dividing by multiplicities. The bound on its second moment comes from planting words along their derivations, which turns the second moment into first moments. The estimator gives an FPRAS whose number of arithmetic operations has degree $7$ in the length $n$ for grammars, and is linear in $n$ and quadratic in the size for smooth circuits. The running time of the earlier scheme has degree $15$ in $n$ and degree $14$ in the size of the program. Its guarantee is checked in Lean~4.

\paragraph{Limitations.} Our bounds on bit operations use exact rational masses. Their length grows with the number of pieces of a gate through the least common multiple of the multiplicities, and for grammars it raises the degree from $7$ to $11$ in $n$ and from $2$ to $4$ in $|R|$. We give no rounding argument that would shorten the masses. Our implementation uses floating-point numbers. The bound for $\DNNF$ is in the size of a smooth circuit with binary $\wedge$ gates and without $\vee$ gates below $\vee$ gates, and bringing a circuit into this form can enlarge it. In every setting that we ran, the bound of Theorem~\ref{thm-list} is at least $41$ times above the measured variance, so on these inputs the scheme draws far more than needed. The allocation of draws that our implementation uses on the grammars of Section~\ref{sec-exp-formats} has no proof, because it estimates the ratios of Proposition~\ref{prop-draws} from a pilot run.

\paragraph{Further directions.} The number of operations for $\CFG$ is dominated by membership tests. Each draw runs a cubic parsing algorithm, although consecutive draws at a gate concern words that share most of their structure. Reusing parsing work between draws is a natural way to lower the exponent of $n$. A bound for the allocation of draws from a pilot run would remove a factor of the number of pieces per gate on inputs with small multiplicities. An analysis in terms of the multiplicities of the input, which are $1$ for unambiguous grammars, could explain why the observed variance is so far below the bound. The list estimator relies on the fact that different derivations of a word contribute with the same sign. For grammars with weights of both signs, we do not know how to count the words of nonzero weight.

\bibliographystyle{plainnat}
\bibliography{refs}

\appendix
\section{Bit Length of the Masses and Draws with Fair Coins}\label{app-bits}

This appendix proves Lemmas~\ref{lem-denom}, \ref{lem-size} and~\ref{lem-coins} and Theorem~\ref{thm-bits}. We use the notation of Section~\ref{sec-bits}, and we write $U=(KL)^e$.

\paragraph{The numbers $e(g)$.} We first show that every gate $g$ satisfies $e(g)\ge1$, and that
\begin{equation}\label{eq-e}
  e(g)\ \ge\ 1+\sum_{c\in\pi}e(c)\qquad\text{for every piece $\pi$ of $g$ that is not a leaf piece,}
\end{equation}
where the sum is over the gates of $\pi$. The language of $g$ is nonempty and every word of it has a derivation tree, so $e(g)\ge1$. Let $\pi=(c_1,c_2)$ be a pair. Choose a word $x_1\in L_{c_1}$ with a derivation tree $\tau_1$ at $c_1$ that has $e(c_1)$ gates, and a word $x_2\in L_{c_2}$ with a derivation tree $\tau_2$ at $c_2$ that has $e(c_2)$ gates. The combination $x_1x_2$ lies in the language of $\pi$. The tree that chooses $\pi$ at $g$ and continues with $\tau_1$ and $\tau_2$ is a derivation tree of $x_1x_2$ at $g$. Its gates are distinct (Section~\ref{sec-prelim}), so it has $1+e(c_1)+e(c_2)$ gates. For a piece that is a single gate the same argument works with one tree.

\paragraph{Proof of Lemma~\ref{lem-denom}.} The proof is by induction in the order of Algorithm~\ref{alg-list}, children first. By induction, every word in the list of a gate lies in the language of the gate, because a draw combines words of the lists of the gates of a piece. Let $g$ be a gate. An entry of a leaf piece with the word $x$ has the mass $1/\mult_g(x)$. The word $x$ lies in this piece, so $1\le\mult_g(x)\le p$, and $\mult_g(x)$ divides $L$. Hence
\[
  (KL)^{e(g)}\cdot\frac{1}{\mult_g(x)}=K^{e(g)}L^{e(g)-1}\cdot\frac{L}{\mult_g(x)}
\]
is a positive integer, because $e(g)\ge1$. An entry of a draw for a piece $\pi$ has the mass $W_\pi/(K\mult_g(x))$, where $x$ combines words of the lists of the gates of $\pi$. These words belong to the languages of these gates, so $x$ lies in the language of $\pi$, and again $1\le\mult_g(x)\le p$. We write
\[
  (KL)^{e(g)}\cdot\frac{W_\pi}{K\mult_g(x)}=(KL)^{e(g)-1-\sum_{c\in\pi}e(c)}\cdot\prod_{c\in\pi}\Bigl((KL)^{e(c)}\,|\Lambda_c|\Bigr)\cdot\frac{L}{\mult_g(x)} .
\]
The first factor is an integer by~\eqref{eq-e}. Each factor of the product is a positive integer by the induction hypothesis, since $|\Lambda_c|$ is the sum of the masses of the entries of $\Lambda_c$. The last factor is a positive integer. Hence $(KL)^{e(g)}\mu$ is a positive integer for every entry of $\Lambda_g$, and so is $(KL)^{e(g)}|\Lambda_g|$, because every gate adds at least one entry. \qed

\paragraph{Proof of Lemma~\ref{lem-size}.} The proof is by induction, children first. A leaf piece adds one entry, with the mass $1/\mult_g(x)\le1$. A piece $\pi$ that is not a leaf piece adds $K$ entries, each with mass $W_\pi/(K\mult_g(x))\le W_\pi/K$, because the drawn word has multiplicity at least $1$. By the induction hypothesis and~\eqref{eq-e}, these entries add at most
\[
  W_\pi=\prod_{c\in\pi}|\Lambda_c|\ \le\ \prod_{c\in\pi}p^{e(c)}\ \le\ p^{e(g)-1} .
\]
Since $p\ge1$ and $e(g)\ge1$, a leaf piece also adds at most $p^{e(g)-1}$. The gate $g$ has at most $p$ pieces, so $|\Lambda_g|\le p\cdot p^{e(g)-1}=p^{e(g)}$. \qed

\paragraph{The integers of a run.} Let $\mu$ be the mass of an entry of $\Lambda_g$. By Lemma~\ref{lem-denom} and $e\ge e(g)$, the number $U\mu=(KL)^{e-e(g)}\cdot(KL)^{e(g)}\mu$ is a positive integer, and so is $U|\Lambda_g|$. By Lemma~\ref{lem-size}, $\mu\le|\Lambda_g|\le p^{e}$. For a piece $\pi$ of $g$ that is not a leaf piece, the number $UW_\pi=(KL)^{e-\sum_{c\in\pi}e(c)}\prod_{c\in\pi}(KL)^{e(c)}|\Lambda_c|$ is a positive integer by Lemma~\ref{lem-denom} and~\eqref{eq-e}, and $W_\pi\le p^{e(g)-1}\le p^e$ as in the proof of Lemma~\ref{lem-size}. Each of these numbers is therefore $N/U$ for an integer $N$ with $1\le N\le(KLp)^e<2^b$.

The scheme computes $L$ in $p-1$ steps $L\gets L\cdot i/\gcd(L\bmod i,\,i)$ for $i=2,\dots,p$, and then $U$ with $e$ multiplications. A run stores the integer $U\mu$ for every mass $\mu$. Line~\ref{line-leaf} of Algorithm~\ref{alg-list} computes $U/\mult_g(x)$. Line~\ref{line-W} computes $UW_\pi$, which is $U|\Lambda_c|$ for a single gate $c$ and $(U|\Lambda_{c_1}|)(U|\Lambda_{c_2}|)/U$ for a pair. Line~\ref{line-mass} computes $UW_\pi/(K\mult_g(x))$. All these divisions are exact, because their results are integers by the previous paragraph. The totals are sums of integers. The output of a run is the integer $U\Zh$, and the median of several runs compares these integers, which share the denominator $U$. No integer in these steps has more than $2b$ bits.

\paragraph{Draws from a list of integers.} Let a list have $N$ entries with the integer masses $A_1,\dots,A_N$, and let $A=A_1+\dots+A_N$. A list has at most $Kp$ entries, so $N<2^b$ and $NA<2^{2b}$. The alias method in the form of Vose~\cite{Vos91} computes for every $i$ a threshold $t_i$ with $0\le t_i\le A$ and an alias $a_i$, using only additions, subtractions and comparisons. Every entry $i$ starts with the residual $r_i=NA_i$. The entries with $r_i<A$ form a list Small and the others a list Large. While both lists are nonempty, take $i$ from Small and $j$ from Large, set $t_i=r_i$ and $a_i=j$, replace $r_j$ by $r_j-(A-r_i)$, and move $j$ to Small if now $r_j<A$. Finally set $t_i=A$ for every entry that is left. Throughout, the sum of the residuals of the entries that are left is $A$ times their number. Hence the loop ends with Small empty and every residual that is left equal to $A$, and all numbers stay integers between $0$ and $NA$. A draw takes a uniformly random integer $r$ below $NA$, sets $i=\lfloor r/A\rfloor+1$, and returns entry $i$ if $r-(i-1)A<t_i$ and entry $a_i$ otherwise. The construction keeps the invariant that, for every entry $j$, the amount given to $j$ in the finished columns plus the residual of $j$, if $j$ is left, is $NA_j$. At the end entry $j$ therefore owns the amount $NA_j$ out of $NA$, and it is returned with probability exactly $A_j/A$.

\paragraph{Proof of Lemma~\ref{lem-coins}.} If $M=1$, then $k=0$, and the first attempt returns $r=0<M$. Let $M\ge2$. Then $k\ge1$ and $2^{k-1}<M\le2^k$ by the choice of $k$. One attempt gives a uniformly random $r$ with $0\le r<2^k$, and it stops with probability $M/2^k>1/2$. The attempts use different coins, so all $c$ of them fail with probability $(1-M/2^k)^c<2^{-c}$. Given that an attempt stops, its value $r$ is uniformly distributed on $\{0,\dots,M-1\}$, because each of these values has the probability $2^{-k}$. Hence the value is uniform given that the procedure does not fail. Each attempt flips $k$ coins. \qed

\paragraph{Proof of Theorem~\ref{thm-bits}.} Consider first the procedure of Lemma~\ref{lem-coins} without the cap, which repeats its attempts until one stops. It stops with probability $1$ and returns a uniformly random integer below $M$. With these integers a run computes Algorithm~\ref{alg-list} exactly, because the integer arithmetic is exact and each draw returns an entry with probability proportional to its mass. The output of such a run therefore satisfies Theorem~\ref{thm-list}. With $K=\lceil32s/\eps^2\rceil$, Chebyshev's inequality gives $|\Zh-Z|>\eps Z$ with probability at most $1/16$, as in the median argument of Section~\ref{sec-cost}.

Now let the run with the cap use the same coins. It differs from the run without the cap only if some draw needs more than $c$ attempts. Whatever happened before a draw, it needs more than $c$ attempts with probability at most $2^{-c}\le1/(16D)$. A run makes at most $D$ draws, so by the union bound the two runs differ with probability at most $1/16$. Hence a run with the cap returns a number outside $[(1-\eps)Z,(1+\eps)Z]$ with probability at most $1/16+1/16=1/8$. The $J$ runs are independent. As in the median argument, the median is outside this interval only if at least $J/2$ runs are, which has probability at most $2^J(1/8)^{J/2}=2^{-J/2}$. Since $J\ge3\ln(1/\delta)$,
\[
  2^{-J/2}\le e^{-\frac{3\ln2}{2}\ln(1/\delta)}=\delta^{\frac{3\ln2}{2}}\le\delta,
\]
because $\frac{3\ln2}{2}>1$ and $\delta<1$. This is the guarantee.

For the cost, the computation of $L$ and $U$ takes $p-1$ reductions of an integer of at most $b$ bits modulo an integer $i\le p$, the same number of greatest common divisors of two integers at most $p$, multiplications and exact divisions, and $e$ further multiplications. We have $p\le|P|$ and $e\le|P|$, and a run makes at least $|P|$ operations, one for each piece. So this part takes $O(T\beta^2)$ bit operations. Every arithmetic operation of a run acts on integers of at most $2b$ bits or on letters, references and counters of at most $\beta$ bits, and therefore takes $O(\beta^2)$ bit operations. This gives $O(T\beta^2)$ bit operations per run. A draw uses one integer below $NA<2^{2b}$, so it makes at most $c$ attempts with at most $2b$ coin flips and $O(b)$ bit operations each. A counter of the draws of a run has at most $\beta$ bits, so $c\le\log_2D+5\le\beta+5$. With $D\le T$, the draws of a run take $O(T\beta^2)$ coin flips and bit operations. Finally the median of the $J$ outputs is found with $O(J)$ comparisons~\cite{BFPRT73}. In total the scheme makes $O(J\,T\beta^2)$ bit operations. \qed

\section{The Formal Model}\label{app-lean}

This appendix prints the definitions of Algorithm~\ref{alg-list} in the Lean formalization and the formal statement of Theorem~\ref{thm-list}, as they appear in the Lean files. The following points help to read them.
\begin{itemize}
\item A word is a total function from positions to letters, and a gate looks only at its own set \verb|V| of positions.
\item A program is a sequence of gates. The three kinds of pieces are \verb|leaf|, \verb|one| and \verb|two|, and the condition \verb|WF| says that the program is well formed in the sense of Definition~\ref{def-program}.
\item The expression \verb|expect P K N F| is the expectation of \verb|F| over a run of Algorithm~\ref{alg-list} with \verb|K| draws per piece on the gates $0,\dots,N-1$.
\item The expression \verb|total (st r)| is the total mass of the list of the gate $r$, that is, $\Zh$ when $r$ is the root. The number \verb|count P r| is $n_r$, and \verb|sdepth P r| is the exponent $s$.
\end{itemize}

\begin{Verbatim}[fontsize=\footnotesize]
/-- A word assigns a letter to every position. -/
abbrev Word (ι σ : Type) := ι → σ

/-- A piece of a gate: a single word, one gate, or a pair of gates. -/
inductive Piece (ι σ : Type) where
  | leaf (w : Word ι σ)
  | one (c : ℕ)
  | two (c₁ c₂ : ℕ)

/-- A gate has a set of positions and a list of pieces. -/
structure Gate (ι σ : Type) where
  V : Finset ι
  pieces : List (Piece ι σ)

/-- A program is a sequence of gates. Gate `k` may only use gates with a smaller index. -/
abbrev Program (ι σ : Type) := ℕ → Gate ι σ

/-- Two words agree on a set of positions. -/
def Agree (V : Finset ι) (x y : Word ι σ) : Prop := ∀ i ∈ V, x i = y i

/-- The combination of two words: `y₁` on `V₁` and `y₂` elsewhere. -/
def comb (V₁ : Finset ι) (y₁ y₂ : Word ι σ) : Word ι σ := fun i => if i ∈ V₁ then y₁ i else y₂ i

/-- Membership of a word in the language of gate `k`. -/
def lang (P : Program ι σ) (k : ℕ) (x : Word ι σ) : Bool :=
  (P k).pieces.any fun π =>
    match π with
    | .leaf w => decide (Agree (P k).V w x)
    | .one c => if _h : c < k then lang P c x else false
    | .two c₁ c₂ =>
        if _h₁ : c₁ < k then (if _h₂ : c₂ < k then (lang P c₁ x && lang P c₂ x) else false)
        else false
termination_by k

/-- Membership of a word in the language of one piece of gate `k`. -/
def pieceLang (P : Program ι σ) (k : ℕ) (π : Piece ι σ) (x : Word ι σ) : Bool :=
  match π with
  | .leaf w => decide (Agree (P k).V w x)
  | .one c => decide (c < k) && lang P c x
  | .two c₁ c₂ => decide (c₁ < k) && decide (c₂ < k) && lang P c₁ x && lang P c₂ x

/-- The multiplicity of a word at gate `k`: the number of pieces whose language contains it. -/
def mult (P : Program ι σ) (k : ℕ) (x : Word ι σ) : ℕ :=
  (P k).pieces.countP fun π => pieceLang P k π x

/-- The multiplicity as a nonnegative rational, never below `1`. -/
def multQ (P : Program ι σ) (k : ℕ) (x : Word ι σ) : ℚ≥0 := max 1 (mult P k x : ℚ≥0)

/-- A list of the algorithm: a multiset of entries (word, mass). -/
abbrev MList (ι σ : Type) := Multiset (Word ι σ × ℚ≥0)

/-- The total mass of a list. -/
def total (Λ : MList ι σ) : ℚ≥0 := (Λ.map Prod.snd).sum

/-- The total mass of the entries of a list that agree with `x` on `V`. -/
def mass (V : Finset ι) (x : Word ι σ) (Λ : MList ι σ) : ℚ≥0 :=
  ((Λ.filter fun e => Agree V e.1 x).map Prod.snd).sum

/-- The expectation of `f` over one draw from a list. -/
def drawE (Λ : MList ι σ) (f : Word ι σ → ℚ≥0) : ℚ≥0 :=
  if total Λ = 0 then f (fun _ => default) else (Λ.map fun e => e.2 * f e.1).sum / total Λ

/-- The expectation of `f` over `K` independent draws from a distribution `D` on words. -/
def drawsE (D : (Word ι σ → ℚ≥0) → ℚ≥0) : ℕ → (Multiset (Word ι σ) → ℚ≥0) → ℚ≥0
  | 0, f => f 0
  | K + 1, f => D fun y => drawsE D K fun m => f (y ::ₘ m)

/-- The word that equals `y` on `V` and is `default` elsewhere. -/
def norm (V : Finset ι) (y : Word ι σ) : Word ι σ := fun i => if i ∈ V then y i else default

/-- The entries that a piece with weight `W` adds for the drawn words `m`. The stored word is
normalized: outside the positions of the gate it is `default`. -/
def entries (P : Program ι σ) (K k : ℕ) (W : ℚ≥0) (m : Multiset (Word ι σ)) : MList ι σ :=
  m.map fun y => (norm (P k).V y, W / (K * multQ P k y))

/-- The expectation of `f` over the entries that one piece of gate `k` adds. -/
def pieceE (P : Program ι σ) (K k : ℕ) (st : ℕ → MList ι σ) (π : Piece ι σ)
    (f : MList ι σ → ℚ≥0) : ℚ≥0 :=
  match π with
  | .leaf w => f {(w, 1 / multQ P k w)}
  | .one c => drawsE (drawE (st c)) K fun m => f (entries P K k (total (st c)) m)
  | .two c₁ c₂ =>
      drawsE (fun g => drawE (st c₁) fun y₁ => drawE (st c₂) fun y₂ => g (comb (P c₁).V y₁ y₂)) K
        fun m => f (entries P K k (total (st c₁) * total (st c₂)) m)

/-- The expectation of `f` over the entries that a list of pieces adds. -/
def piecesE (P : Program ι σ) (K k : ℕ) (st : ℕ → MList ι σ) :
    List (Piece ι σ) → (MList ι σ → ℚ≥0) → ℚ≥0
  | [], f => f 0
  | π :: ps, f => pieceE P K k st π fun Λ₁ => piecesE P K k st ps fun Λ₂ => f (Λ₁ + Λ₂)

/-- The expectation of `f` over the list of gate `k`, given the lists `st` of the earlier gates. -/
def gateE (P : Program ι σ) (K k : ℕ) (st : ℕ → MList ι σ) (f : MList ι σ → ℚ≥0) : ℚ≥0 :=
  piecesE P K k st (P k).pieces f

/-- Run the gates `k, k + 1, …, k + fuel - 1` in this order. -/
def runE (P : Program ι σ) (K : ℕ) :
    ℕ → ℕ → (ℕ → MList ι σ) → ((ℕ → MList ι σ) → ℚ≥0) → ℚ≥0
  | 0, _, st, F => F st
  | fuel + 1, k, st, F =>
      gateE P K k st fun Λ => runE P K fuel (k + 1) (Function.update st k Λ) F

/-- The expectation of `F` over a run of Algorithm 1 on the gates `0, …, N - 1`. -/
def expect (P : Program ι σ) (K N : ℕ) (F : (ℕ → MList ι σ) → ℚ≥0) : ℚ≥0 :=
  runE P K N 0 (fun _ => 0) F

/-- The number of words of gate `k`, counted on its own positions. -/
def count [Fintype ι] [Fintype σ] [Inhabited σ] (P : Program ι σ) (k : ℕ) : ℕ :=
  (Finset.univ.filter fun x : Word ι σ =>
    lang P k x = true ∧ ∀ i, i ∉ (P k).V → x i = default).card

structure WF (P : Program ι σ) (N : ℕ) : Prop where
  one : ∀ k, k < N → ∀ c, Piece.one c ∈ (P k).pieces → c < k ∧ (P c).V = (P k).V
  two : ∀ k, k < N → ∀ c₁ c₂, Piece.two c₁ c₂ ∈ (P k).pieces →
    c₁ < k ∧ c₂ < k ∧ Disjoint (P c₁).V (P c₂).V ∧ (P c₁).V ∪ (P c₂).V = (P k).V
  nonempty : ∀ k, k < N → (P k).V.Nonempty

/-- The number of sampled gates of a piece, from the numbers `S` of the earlier gates. -/
def pieceS (S : ℕ → ℕ) : Piece ι σ → ℕ
  | .leaf _ => 0
  | .one c => 1 + S c
  | .two c₁ c₂ => 1 + S c₁ + S c₂

/-- `sdepth`, computed for the gates below `n`. -/
def sdepthUpTo (P : Program ι σ) : ℕ → ℕ → ℕ
  | 0 => fun _ => 0
  | n + 1 => fun g =>
      if g = n then ((P n).pieces.map (pieceS (sdepthUpTo P n))).foldr max 0
      else sdepthUpTo P n g

/-- The largest number of sampled gates on a derivation tree at gate `g`. -/
def sdepth (P : Program ι σ) (g : ℕ) : ℕ := sdepthUpTo P (g + 1) g

theorem list_estimator {P : Program ι σ} {N : ℕ} (hwf : WF P N) {K : ℕ} (hK : 0 < K) {r : ℕ}
    (hr : r < N) :
    expect P K N (fun st => total (st r)) = count P r
      ∧ expect P K N (fun st => total (st r) ^ 2)
        ≤ (1 + (K : ℚ≥0)⁻¹) ^ sdepth P r * (count P r : ℚ≥0) ^ 2
\end{Verbatim}

\section{Details of the Experiments}\label{app-exp}

This appendix describes the first three groups of inputs of Section~\ref{sec-experiments} in detail.

\paragraph{Grammars with known counts.} We use seven families of grammars over the letters $\w{a}$ and $\w{b}$, or over four letters for two pairs of brackets. They are the grammar $S\to SS$, $S\to\w{a}$, $S\to\w{b}$ of all words, Dyck words with one pair of brackets, Dyck words with two pairs of brackets, words whose two halves differ, words that contain the factor $\w{aaaa}$, the union of the Dyck words and the words with this factor, and the union of the palindromes of even length and the words with this factor. All seven grammars are ambiguous. The exact counts come from closed formulas such as $2^n$ and the Catalan numbers, from recurrences over the positions, and for the palindromes from an enumeration of half words. For $n=16$ and two letters we also checked them by enumeration of all words.

Table~\ref{tab-settings} lists the settings. For every length the values of $K$ are $n/4$, $n$ and $4n$, except that $n=64$ was run with $K=64$ only. The family with palindromes was run for $n\le32$ only, and at $n=64$ four families were run, with the factor $\w{aaaaa}$ in place of $\w{aaaa}$. One further setting, the union of Dyck words and words with the factor at $n=48$ and $K=192$, did not finish within the time limit of the job, which was at most $8$ hours per setting.

\begin{table}[!ht]
\centering\small
\begin{tabular}{@{}rrrr@{}}
\toprule
Length $n$ & $K$ & Runs per setting & Families run \\
\midrule
$16$ & $4$ & $2000$ & $7$ \\
$16$ & $16$ & $2000$ & $7$ \\
$16$ & $64$ & $2000$ & $7$ \\ \addlinespace[2pt]
$32$ & $8$ & $300$ & $7$ \\
$32$ & $32$ & $300$ & $7$ \\
$32$ & $128$ & $300$ & $7$ \\ \addlinespace[2pt]
$48$ & $12$ & $40$ & $6$ \\
$48$ & $48$ & $40$ & $6$ \\
$48$ & $192$ & $40$ & $5$ \\ \addlinespace[2pt]
$64$ & $64$ & $10$ & $4$ \\
\bottomrule
\end{tabular}
\caption{The $63$ settings of the grammars with known counts. The last column gives the number of families that were run with the length $n$ and the value of $K$ of the row.}\label{tab-settings}
\end{table}

\paragraph{Circuits.} We use $29$ circuits with between $14$ and $22$ variables and between $1788$ and $43{,}001$ gates, so that the exact count is available by enumeration of all assignments. Of these, $21$ are random DNNF circuits. Such a circuit is generated from the root. The set of variables of an $\vee$ gate is split into two parts for each of its two or three inputs, at a random point of one of several fixed random orders of the variables, and the input is an $\wedge$ gate over one gate for each part. The other $8$ circuits are formulas in disjunctive normal form with $50$ to $1000$ terms. The values of $K$ are $8$, $32$ and $128$, with between $100$ and $2000$ runs per circuit.

\paragraph{Random grammars.} We drew $900$ random grammars in three batches of $300$. A grammar has between $2$ and $5$ nonterminals over two letters, and every possible rule is present with a probability that is drawn at random for the grammar. The length $n$ is between $4$ and $8$, the parameter $K$ is $1$ or $2$, and every grammar is run $10^5$ times. The exact count comes from an enumeration of all words, and grammars with fewer than two words are skipped. For every grammar one of three variants of the estimator is chosen at random. The first is Algorithm~\ref{alg-list}. The other two keep or discard a drawn word in place of dividing its mass. One keeps a drawn word $x$ with probability $1/\mult_g(x)$. The other keeps it only if it was drawn for the first piece of $g$ whose language contains $x$. Both give a kept word the mass $W_\pi/K$. For each batch we report only the largest deviation of the mean and the largest ratio of the relative variance to the bound.

\end{document}